\documentclass[11pt, letterpaper]{article}

\usepackage[utf8]{inputenc}
\usepackage[T1]{fontenc}
\usepackage[sc]{mathpazo}
\usepackage{microtype}
\usepackage[margin=1in]{geometry}
\usepackage{setspace}
\usepackage{amsmath, amssymb, amsthm, mathtools}
\usepackage[sc]{mathpazo}
\usepackage[round]{natbib}
\usepackage{hyperref}
\usepackage{enumitem}
\usepackage{tikz}
\usepackage{comment}
\usepackage{pdflscape}
\usepackage{mathrsfs}
\usepackage{algorithm}
\usepackage{algpseudocode}
\usepackage{graphicx}
\usepackage{subcaption}
\usepackage{tabularx}
\usepackage{float}
\usepackage{booktabs}
\usepackage{multirow}
\usepackage{caption}
\usepackage{makecell}
\usepackage{mathtools}
\newtheorem{theorem}{Theorem}
\newtheorem{proposition}{Proposition}

\newtheorem{lemma}{Lemma}
\newtheorem{remark}{Remark}
\newtheorem{definition}{Definition}
\newtheorem{assumption}{Assumption}

\newcommand{\cG}{\mathcal{G}}
\newcommand{\cL}{\mathcal{L}}
\newcommand{\cN}{\mathcal{N}}

\newcommand{\cS}{\mathcal{S}}

\newcommand{\E}{\mathbb{E}}
\newcommand{\R}{\mathbb{R}}

\newcommand{\Lag}{\mathscr{L}}

\usepackage[dvipsnames]{xcolor}
\definecolor{darkblue}{rgb}{0,0,0.5}
\hypersetup{colorlinks=true,linkcolor=black,citecolor=darkblue,urlcolor=darkblue}

\title{Markov Perturbed Utility Route Choice}
\author{
  Sam Dulin\thanks{Email: \href{mailto:samdulin2030@u.northwestern.edu}{samdulin2030@u.northwestern.edu}}\\ \text{Northwestern University}
  \and
  Mogens Fosgerau\thanks{Email: \href{mailto:mogens.fosgerau@econ.ku.dk}{mogens.fosgerau@econ.ku.dk}}\\ \text{University of Copenhagen}
  \and
  Marco Nie\thanks{Email: \href{mailto:y-nie@northwestern.edu}{y-nie@northwestern.edu}}\\ \text{Northwestern University}
  \and
  Thomas Kj{\ae}r Rasmussen\thanks{Email: \href{mailto:tkra@dtu.dk}{tkra@dtu.dk}}\\ \text{Technical University of Denmark}
  \and
  Lok Hang (Borison) Wong\thanks{Email: \href{mailto:lokwong2030@u.northwestern.edu}{lokwong2030@u.northwestern.edu}}\\ \text{Northwestern University}
  \and
  Rui Yao\thanks{Email: \href{mailto:rui.yao@technion.ac.il}{rui.yao@technion.ac.il}}\\ \text{Technion}
}

\date{\today}
\begin{document}

\maketitle

\begin{abstract}
The paper formulates a traveler's choice of network flow as a perturbed utility maximization problem. The problem has a Markovian representation that includes the recursive logit and the NGEV models as special cases. Other variants of the model accommodate endogenous sparsity, whereby less attractive links receive exactly zero flow, with no choice set specification required. Estimation minimizing a Fenchel--Young loss, available under sparsity, yields consistent and asymptotically normal estimates. The Markov structure makes both solution and estimation scalable to large networks. We demonstrate the model in examples and an empirical application.
\end{abstract}

\section{Introduction}

Route choice models play a fundamental role in
transportation planning and travel forecasting.
Grounded in observed travel behavior,
these models map travel demand onto transportation
networks to predict route- and link-level flows,
which in turn support the evaluation of system
performance, from origin--destination (OD)
travel times to vehicular emissions.
For reliable prediction, it is important to
estimate the behavioral preferences underlying
travelers' route choices from observed data.
This \emph{inverse} route choice problem is the focus of our study. 

A central challenge in route choice modeling is the astronomically large
number of routes available on networks of
practical size. Traditional path-based random utility models
typically manage this complexity by generating or
sampling a restricted set of routes
\citep{prato_route_2009,frejinger_sampling_2009}.
Other approaches, such as the probabilistic network
loading algorithm of \citet{dial_multipath_1971},
restrict the set of eligible links through externally
specified rules.
Beyond computational considerations,
such restrictions also reflect a behavioral concern:
commonly used random utility specifications could  assign
positive probabilities even to highly implausible routes.

Markovian (or recursive) route choice models offer
a different solution to the route enumeration problem
by representing route selection as a sequence of local
decisions over network links. Building on earlier
link-based assignment models, \citet{fosgerau_link_2013}
extended this approach to route choice estimation.
While the Markovian representation avoids explicit
route enumeration, they
retain the standard full-support assumption on random utility
shocks, assigning positive probabilities even to
circuitous routes involving repeated cycles. Thus, although recursion largely eliminates the
computational need for restricting route sets,
it does not resolve the inability to endogenously
exclude implausible routes.

The perturbed utility route choice (PURC) model
\citep{fosgerau_perturbed_2022} addresses this
limitation by formulating route choice as a convex
optimization problem over network flows, allowing
sufficiently unattractive links to receive exactly
zero flow. Consequently, the set of actively used
links, and hence the routes that can carry positive
flow, is determined endogenously without ad hoc
route restrictions. 
More generally, the perturbed utility framework
encompasses additive random utility models
\citep{Hofbauer2002, Sorensen2019}
while accommodating richer patterns of choice
behavior, including both substitution and
complementarity among alternatives.
More recently,
\citet{yao_PUME_2026} extended the perturbed utility
framework to Markovian route choice, focusing
primarily on the forward problem. The present study
addresses the corresponding inverse problem:
estimating a Markovian perturbed utility model
from observed route choices.

This inverse problem presents two challenges.
% First, route choices arise from sequences of
% interdependent decisions over network links, with
% model-implied choice probabilities at each node
% depending on value functions determined by a
% network-wide Bellman equation. Estimation must
% therefore account for the interdependence among
% local decisions. 
First, convexity of the perturbed utility does not generally carry over to likelihood-based estimation, where local link choice probabilities depend nonlinearly on utility parameters through network-wide Bellman equations.
Second, general convex perturbations
may assign zero probabilities to some alternatives.
While desirable from a behavioral modeling perspective,
this feature complicates conventional maximum likelihood
estimation, as the negative log-likelihood becomes
infinite whenever an observed choice is assigned
zero probability.   

We tackle these challenges by developing an estimator
based on the Fenchel--Young loss
\citep{blondel_learning_2020}, which is constructed
from a convex perturbation function and its conjugate.
Rather than applying this loss to individual link
choices separately, we formulate it at the network
level, exploiting the convex structure underlying
the Markovian perturbed utility model. The resulting
loss remains finite under zero choice probabilities.
Moreover, we show that the estimation problem remains
convex in linearly parameterized link utilities,
despite the nonlinear dependence of local choice
probabilities on network-wide value functions.
This study makes the following contributions.

   \begin{enumerate}
    \item \emph{A network-level Fenchel--Young
    formulation for inverse Markovian route choice.}
    We construct a network-level convex perturbation function from node-level perturbations using a perspective formulation, and
    establish its connection to the Markovian
    representation through Lagrangian duality.
    This construction enables us to formulate
    a Fenchel--Young loss directly at the network
    level, accounting for the interdependence
    among local link decisions. The resulting
    estimator accommodates zero choice
    probabilities and remains convex in linearly
    parameterized link utilities, despite the
    nonlinear dependence of predicted flows on
    network-wide value functions.

    \item \emph{Efficient estimation and statistical
    guarantees.}
    We develop a globally convergent Newton-type
    algorithm for minimizing the network-level
    Fenchel--Young loss. The algorithm confines
    network-wide computations to a nested
    fixed-point oracle, while the outer optimization
    operates in the low-dimensional parameter space.
    The Markovian structure further allows a single
    Bellman solution for a given destination to serve
    multiple origins. We establish consistency and
    asymptotic normality of the resulting estimator
    under appropriate regularity conditions.

    \item \emph{Numerical and empirical evaluation.}
    We illustrate how different convex perturbations
    produce distinct route choice patterns, including
    full-support and endogenously sparse network flows.
    Through Monte Carlo experiments, we examine
    parameter recovery, statistical performance, and computational scalability
    of the proposed estimator. We also apply M-PURC
    to a large transportation network and compare its
    estimation and predictive performance with
    recursive logit and the conventional PURC model.
\end{enumerate}

Our study builds on two closely related strands of
research: Markovian route choice models and perturbed
utility route choice (PURC) models. In the first
strand, \citet{Akamatsu_path_decomposition_1997}
established the decomposition of path-flow entropy
into node-level terms in logit-based stochastic
user equilibrium models.
\citet{baillon_markovian_2008} developed a
Markovian traffic equilibrium framework based on
sequential link choices, accommodating general
node-level additive random utility discrete choice models.
\citet{fosgerau_link_2013} extended the Markovian
approach to route choice estimation, with subsequent
developments in modeling and computation
\citep{mai2015nested, zimmermann_tutorial_2020, oyama_markovian_2022,
mai_undiscounted_2022}. In spatial economics, \citet{allen_welfare_2022} embed the recursive logit Bellman equation in multiplicative form.
The second strand builds on the general perturbed
utility framework \citep{fosgerau_theory_2012, fudenberg2015stochastic},
which has been applied and further developed
for route choice
\citep{fosgerau_perturbed_2022,
fosgerau_bikeability_2023, yao2024perturbed, tan_endogenously_2024, fosgerau_convex_2026}.
\citet{yao_PUME_2026} developed
the theoretical and computational foundations
of Markovian perturbed utility models, bringing
these two strands together. Our work extends
this development by focusing on the corresponding
inverse estimation problem.

From a dynamic decision-making perspective,
our model is related to regularized Markov decision
processes, studied by \citet{neu2017unifiedviewentropyregularizedmarkov} in the
average-reward setting and by \citet{geist2019theoryregularizedmarkovdecision}
in the discounted setting.
Markovian perturbed utility route choice model instead takes the form of an
undiscounted stochastic shortest path problem
\citep{bertsekas1991analysis, bertesekas1995dynamic},
with general convex node-level perturbations.
Moreover, these studies primarily address the forward optimization problem, while we focus on the inverse problem of recovering utility parameters from observed trajectories.

Our estimation approach also draws on the literature
on structural estimation of dynamic discrete choice
models, particularly the nested fixed-point approach
of \citet{rust_optimal_1987}, which combines
parameter estimation with repeated solutions of
a dynamic programming problem. 
Related work in inverse reinforcement learning
includes \citet{ziebart2008maximum}, who develop
a maximum-entropy approach to reward estimation,
and \citet{schlaginhaufen2023identifiability}, who study reward
identification and policy recovery in discounted regularized
Markov decision processes.
We exploit the network-flow structure of
undiscounted route choice to develop a scalable
convex estimator with statistical guarantees
under general convex perturbations.

More directly,
our approach builds on the Fenchel--Young loss
framework of \citet{blondel_learning_2020}.
% ,which exploits convex conjugacy to construct
% loss functions for regularized prediction models.
This loss corresponds to the suboptimality loss
in data-driven inverse optimization
\citep{mohajerin2018data}, a connection exploited by
\citet{li2025fenchel} to estimate parameters of
optimization models through regularized surrogates.
In our setting, however, the perturbation is an intrinsic
component of the behavioral model rather than
a regularization device for estimation.
In the context of choice modeling,
\citet{lin2026fenchelyoungestimatorsperturbedutility}
developed Fenchel--Young estimators for
perturbed utility discrete choice models,
while \citet{rosenblad_inverse_2026}
investigated inverse estimation of the PURC model.
We extend this line of research to Markovian
route choice through a network-level formulation.

The remainder of the paper is organized as follows. 
% \textcolor{red} 
{Section~\ref{sec:model} constructs the generalized entropy and the surplus function and establishes their conjugate relationship. Section~\ref{sec:recursive} derives the Markov decomposition via Lagrangian duality, recovers the optimal link flows, and presents the solution procedure. Section~\ref{sec:estimation} develops the Fenchel--Young estimator, the Newton-type estimation algorithm, and the asymptotic theory. Section~\ref{sec:separable} introduces the separable specification, the probability-recovery formula, and endogenous sparsity, and specializes to the $\alpha-$entmax perturbation. Section~\ref{sec:example} illustrates the model on a small network and reports a simulation study; Section~\ref{sec:large-example} applies the estimator on a large network; and Section~\ref{sec:discussion} concludes. The appendix contains an index of notation, the proof of Theorem \ref{thm:asymptotic}, and details on scalability.}

\section{Forward M-PURC Problem}
\label{sec:model}
We first formulate the forward M-PURC problem as a convex program over
feasible link flows, with a network-level perturbation constructed from
node-level choice probabilities (Section~\ref{sec:primal}).
Section~\ref{sec:recursive} presents the Markovian formulation and
recalls the Bellman well-posedness result of \citet{yao_PUME_2026}.
Section~\ref{sec:equivalence} identifies the network surplus function as the convex conjugate of the network perturbation and shows how it induces the optimal link flows for each destination.
% identifies the demand-weighted Bellman
% value with the convex conjugate of the network perturbation and shows
% how to recover the optimal link flows from a single Bellman solution
% per destination. 
These results give the value and gradient of the
Fenchel--Young objective used in Section~\ref{sec:estimation}.
Section~\ref{sec:smoothness} gives the local smoothness conditions used
in the convergence and asymptotic analyses, including when the optimal choice probabilities are zero on some links.
% Following \cite{yao_PUME_2026}, this section formulates the forward Markov perturbed utility route choice (M-PURC) problem and shows that it reduces to an equivalent Markovian structure. We begin with a network-level perturbed utility formulation (Section~\ref{sec:primal}), in which expected link flows solve a single convex program balancing expected payoffs against a generalized entropy built from node-level perspective functions. This formulation ensures the model describes rational behavior and provides the convexity needed for estimation in Section~\ref{sec:estimation}. We then introduce the associated Bellman equations (Section~\ref{sec:recursive}) and prove via Lagrangian duality (Section~\ref{sec:equivalence}) that the network-level problem reduces to this Markovian representation. The reduction then makes computation scalable: a single destination-specific Bellman solve determines the optimal policy and link flows for all origins simultaneously. Section~\ref{sec:smoothness} establishes the local smoothness properties needed for our convergence and asymptotic analyses.

\subsection{Network-level primal formulation}
\label{sec:primal}
% \paragraph{Network.}
Let $\cG = (\cN, \cL)$ be a directed network with a finite node set $\cN$ and a link set $\cL \subseteq \cN \times \cN$. Given a fixed destination node $d \in \cN$, define $\cL(i) = \{j \in \cN : (i,j) \in \cL\}$ as the set of successor nodes to every $i \in \cN \setminus \{d\}$. The destination node $d$ is absorbing: $\cL(d) = \emptyset$. The network may contain cycles but no self-loops $(i,i)$. 
Throughout this section, all quantities refer to this destination; Section~\ref{sec:estimation} introduces the subscript $d$ when several destinations are considered.

Each link $(i,j) \in \cL$ carries a \emph{utility} $v_{(i,j)} \in \R$.\footnote{Throughout Sections~\ref{sec:model} and~\ref{sec:separable}, $v \in \R^{|\cL|}$ is a free argument of the surplus function. We impose no parametric assumption. For the estimation problem in Section~\ref{sec:estimation}, link utilities are parameterized by observable link attributes.} 
Let $q \in \R_+^{|\cN|-1}$ be the demand vector, where $q_i$ is the travel demand originating at node $i$. The demand vector may aggregate travelers from several origins; Remark~\ref{rem:multiple-origins} shows that this is equivalent to treating each traveler separately.

The \emph{link flow} $y_{(i,j)} \geq 0$ represents the total expected usage of link $(i,j)$ by all travelers. A flow vector $y$ is feasible if it satisfies the flow conservation constraint
\begin{equation}\label{eq:flow_conservation}
    Ay = q,
\end{equation}
where $A \in \R^{(|\cN|-1) \times |\cL|}$ is the node-link incidence matrix. Its rows are indexed by the non-destination nodes, with entries $A_{i, (k,l)} = 1$ if link $(k,l)$ leaves node $i$, $-1$ if it enters node $i$, and $0$ otherwise. The set of feasible flows is $Y = \{y \in \R^{|\cL|}_+: Ay = q\}$. It is nonempty by the following assumption.
% and that a proper policy exists.

\begin{assumption}[Reachability]\label{ass:reach}
Every node $i\in\mathcal N\setminus \{d\}$ has a directed path to $d$.
\end{assumption}

Our model builds route choice from local decisions at each non-destination node $i$, where a traveler chooses a probability distribution $x_i = \big(x_{(i,j)}\big)_{j \in \cL(i)}$ over outgoing links in the probability simplex
\[
\Delta_i := \left\{(x_{(i,j)})_{j \in \cL(i)} \in \R_+^{|\cL(i)|} : \sum_{j \in \cL(i)} x_{(i,j)} = 1\right\}.
\]
Preferences over $x_i$ are governed by a \emph{node perturbation} $\Omega_i : \R^{|\cL(i)|} \to \R \cup \{+\infty\}$, which penalizes concentrated choice distributions so that travelers trade off link utility against the perturbation cost of concentrating probability on few links.

\begin{assumption}[Node perturbation]\label{ass:omega}
For each $i \in \cN \setminus \{d\}$, the node perturbation $\Omega_i$ is closed with $\mathrm{dom}\,\Omega_i = \Delta_i$, continuous and strictly convex on $\Delta_i$.
\end{assumption}

The leading example is the entropy $\Omega_i(x_i) = l_i \sum_{j \in \cL(i)} x_{(i,j)} \ln x_{(i,j)}$ with scale parameter $l_i > 0$, which yields multinomial logit choice at each node and the recursive logit (or nested recursive logit when $l_i$ varies across nodes) on the network~\citep{fosgerau_link_2013, mai2015nested}. 
Unlike classical additive random utility specifications~\citep{fosgerau_theory_2012, Sorensen2019} whose perturbations are essentially smooth~\citep[see e.g., Ch.~26]{rockafellar_convex_1970} and therefore rule out boundary choice distributions, Assumption~\ref{ass:omega} imposes no boundary steepness condition on $\Omega_i$, which admits general strictly convex perturbations, such as the quadratic sparsemax~\citep{martins2016softmaxsparsemaxsparsemodel} and $\alpha$-entmax~\citep{peters_sparse_2019} specifications, that allow corner solutions with zero choice probabilities on sufficiently unattractive links.

For each $i \neq d$, let $y_i = (y_{(i,j)})_{j \in \cL(i)}$ collect the link flows out of node $i$, and let $\mu_i = \sum_{j \in \cL(i)} y_{(i,j)}$ be the \emph{node outflow}, the expected number of visits to node $i$. Each visit incurs perturbation cost $\Omega_i$. When $\mu_i > 0$, the flow $y$ induces the conditional next-link choice probabilities
\begin{equation}\label{eq:cond-prob}
  x_i := \frac{y_i}{\mu_i} \in \Delta_i
\end{equation}
at node $i$.
Multiplying each node perturbation by its outflow, summing across nodes, and enforcing feasibility yields the \emph{generalized entropy}

\begin{equation}\label{eq:entropy}
  H(y) =\tilde{H} (y)+ \delta_Y(y),\quad \tilde{H} (y) = \sum_{i \in \cN \setminus \{d\}} \mu_i\, \Omega_i\!\left(\frac{y_i}{\mu_i}\right).
\end{equation}
where $\delta_Y$ is the convex indicator of the feasible set, equal to 0 on $Y$ and $+\infty$ elsewhere.
Each term in $\tilde{H}$ is the perspective of $\Omega_i$ evaluated at $(\mu_i, y_i)$, a linear function of $y$, with the convention in the footnote at $\mu_i \le 0$.\footnote{When $\mu_i \leq 0$, we set $\mu_i \Omega_i(y_i/\mu_i) := 0$ if $y_i = 0$, and $+\infty$ otherwise.} Since $\Omega_i$ is proper, closed and convex with compact domain $\Delta_i$, this perspective is proper, closed and convex~\citep[Prop.~2.3]{combettes2018perspective}, and so is $\tilde{H}$ as a sum of such terms composed with linear maps.

Given link utilities $v$ and demand $q$, the traveler's convex \emph{forward M-PURC problem} is to choose a feasible expected link flow $y$ that balances link utility against the generalized entropy cost:
\begin{equation}\label{eq:primal}
  \max_{y \in \R_+^{|\cL|}} \; v^\top y - {H}(y).
\end{equation}
The \emph{surplus function} is the optimal (supremal) value of the traveler's problem, viewed as a function of $v$; it is the convex conjugate of $H$:
\begin{equation}\label{eq:surplus}
  H^*(v) := \sup_{y \in \R^{|\cL|}} \left\{v^\top y - H(y)\right\} = \sup_{y \in Y} \left\{v^\top y - \tilde{H}(y)\right\}.
\end{equation}
As the conjugate of a proper, closed, convex function, $H^*$ is proper, closed, and convex~\citep[Theorem~12.2]{rockafellar_convex_1970}. Because $\cG$ may contain cycles, $Y$ can be unbounded, and $H^*(v) = +\infty$ if cycling earns positive perturbed utility. Section~\ref{sec:recursive} gives a condition on the link utilities that rules this out.

\subsection{Markovian formulation}
\label{sec:recursive}

The network-level formulation models aggregate flows simultaneously. The Markovian formulation instead follows a single traveler making sequential next-link choices until reaching $d$. The choice at each node is a perturbed utility problem. At node $i$, 
% given outgoing link utilities 
for any payoff vector $u_i \in \R^{|\cL(i)|}$ on outgoing links, the maximum perturbed 
% utility attainable in one step 
attainable payoff 
is
\begin{equation}\label{eq:Lambda}
\Omega_i^*(u_i) = \max_{x_i \in \Delta_i} \left\{u_i^\top x_i - \Omega_i(x_i)\right\},
\end{equation}
the convex conjugate of the node perturbation $\Omega_i$, which we call the \emph{node surplus}. 

In a sequential route choice problem, traversing link $(i,j)$ yields immediate utility $v_{(i,j)}$ and transitions the traveler to node $j$. 
For any vector of non-destination node values $V \in \R^{|\cN|-1}$, with the convention $V_d := 0$,
% node values $V \in \R^{|\cN|}$ with $V_d = 0$, 
the \emph{full utility} of outgoing link $(i,j)$ is $U_{(i,j)}(V; v) = v_{(i,j)} + V_j$, the link utility plus the value of continuing from $j$. Collect these into $U_i(V;v) = (U_{(i,j)}(V;v))_{j \in \cL(i)}$, and write $U(V;v)$ for the stacked vector across all links, suppressing $v$ when it is fixed. Evaluating Eq.~\eqref{eq:Lambda} at $u_i = U_i(V)$, the optimal expected perturbed utility from each node to $d$ is a vector $V^*$ that solves the Bellman equation
\begin{equation}\label{eq:bellman}
  V_i = \Omega_i^*\bigl(U_i(V)\bigr) = \max_{x_i \in \Delta_i}\left\{\sum_{j \in \cL(i)} (v_{(i,j)} + V_j)\,x_{(i,j)} - \Omega_i(x_i)\right\}, \qquad \forall\, i \neq d, \quad V_d = 0.
\end{equation}
Equation~\eqref{eq:bellman} is the Bellman equation of the perturbed utility Markovian choice model of \citet{yao_PUME_2026}. For the entropy perturbation, Eq.~\eqref{eq:bellman} is the value function of the (nested) recursive logit models~\citep{fosgerau_link_2013, mai2015nested, oyama_markovian_2022}.

On a network with cycles, the Bellman equations need not have a finite solution. If a traveler can earn positive perturbed utility by cycling, the values can grow without bound, and the surplus function $H^*$ of Section~\ref{sec:primal} is infinite. Write $w_i = (w_{(i,j)})_{j \in \cL(i)}$ for the sub-vector of utilities on links out of node $i$, and let
\[
  W := \bigl\{w \in \R^{|\cL|} : \Omega_i^*(w_i) < 0 \ \ \forall\, i \neq d \bigr\}.
\]
%Membership in $W$ says that, when $V = 0$, every choice at every node earns strictly negative perturbed utility. Consequently, cycling is costly and optimizing behavior rules out infinite loops.
%Since $U_i(0; v) = v_i$, 
Thus, $v \in W$ means that at every node, the maximum one-step perturbed utility is strictly negative before continuation values are added. Cycling is therefore costly, and optimizing behavior rules out infinite loops.
\begin{assumption}[Dominant perturbation]\label{ass:dominant}
$v \in W$.
\end{assumption}

For the entropy, Assumption~\ref{ass:dominant} requires that $\sum_{j \in \cL(i)} \exp({v_{(i,j)}/l_i}) < 1$ at every node, which reduces to the conditions in \citet{mai_undiscounted_2022}. 
For a general node perturbation, Assumption~\ref{ass:dominant} holds whenever $\max_{j \in \cL(i)} v_{(i,j)} < \underline\Omega_i$ at every node, where $\underline\Omega_i := \min_{x_i \in \Delta_i}\Omega_i(x_i)$ is finite  by Assumption~\ref{ass:omega}. Assumptions~\ref{ass:reach}--\ref{ass:dominant} are maintained throughout the paper unless otherwise noted. 

To characterize the routing behavior induced by Eq.~\eqref{eq:bellman}, call a collection $x = (x_i)_{i \neq d}$ of next-link choice distributions a \emph{policy}. A policy induces the substochastic transition matrix $P_x \in \R_+^{(|\cN|-1) \times (|\cN|-1)}$ on $\cN \setminus \{d\}$ with entries $(P_x)_{ij} = x_{(i,j)}$ for $j \in \cL(i) \setminus \{d\}$ and $0$ otherwise. 
Following \cite{bertesekas1995dynamic}, a policy $x$ is \emph{proper} if a traveler following it reaches $d$ with probability 1 from every node. Equivalently, the spectral radius of the transition matrix satisfies $\rho(P_x) < 1$, so that $I - P_x$ is invertible.
Assumption~\ref{ass:reach} guarantees that a proper policy exists. For example, at each non-destination node, fix a shortest directed path to \(d\), measured by the number of links, and always take its first link. The remaining distance decreases by one link at each step, so the traveler reaches \(d\) in finitely many steps.
%for instance the deterministic policy that moves one hop closer to $d$ at each node. 

\begin{remark}[Node surplus]
    \label{rem:convex-conjugate}
    For any $\Omega_i$ satisfying Assumption~\ref{ass:omega}, $\Omega^*_i(U_i+a\textbf{1})=\Omega^*_i(U_i)+a, \forall a\in\mathbb R$, since $1^\top x_i = 1, \forall x_i\in\Delta_i$. Also, by \citet[Theorems~25.1 and 25.5]{rockafellar_convex_1970}, $\Omega^*_i$ is finite, convex, and $C^1$ with $\nabla \Omega^*_i(U_i) \in \Delta_i$.
\end{remark}

Together, Remark~\ref{rem:convex-conjugate} and Assumptions~\ref{ass:reach}--\ref{ass:dominant} verify the standing assumptions of \citet[][ Propositions~1-2]{yao_PUME_2026}\footnote{\citet{yao_PUME_2026} formulate the model as an absorbing Markov decision process with the node surplus $\Omega_i^*$ as primitive, whereas we take the node perturbation $\Omega_i$ as primitive.}, and yield the following well-posedness result.

\begin{proposition}[Well-posedness of the Bellman equation]\label{prop:wellposed}
Under Assumptions~\ref{ass:reach}--\ref{ass:dominant}, the Bellman equation~\eqref{eq:bellman} has a unique solution $V^*$, and the induced policy
\begin{equation}\label{eq:optimal_policy}
  x_i^* = \nabla \Omega_i^*\bigl(U_i(V^*)\bigr), \qquad i \neq d,
\end{equation}
is proper, i.e., $\rho(P_{x^*}) < 1$.
\end{proposition}

By \eqref{eq:optimal_policy}, the next-link choice probabilities at node $i$ depend only on $i$ (and on the destination $d$), not on the origin or on the path taken to reach $i$; the policy $x^*$ is thus Markovian. 

\subsection{Optimal link flows and network surplus}
\label{sec:equivalence}

Let $V^*$ and $x^*$ be the Bellman solution and its proper policy from
Proposition~\ref{prop:wellposed}. The expected node outflows and link
flows induced by $x^*$ are
\[
  \mu^* := (I-P_{x^*}^\top)^{-1}q \geq 0,
  \qquad y^*_{(i,j)} := \mu_i^* x^*_{(i,j)}.
\]
We write $y^* = \mu^*\odot x^*$, with $\mu_i^*$ multiplying the choice
probabilities on links out of node $i$. This is the link demand of
\citet[Proposition~3]{yao_PUME_2026}, who show that it equals the
gradient of the demand-weighted value $q^\top V^*$. The following
result shows that $y^*$ uniquely solves the forward M-PURC problem~\eqref{eq:primal} and identifies that value with the convex conjugate of the explicit
network perturbation $H$ in~\eqref{eq:entropy}. Write $H^*(v;q)$ and
$y^*(v;q)$ when we wish to make the dependence on demand explicit.

\begin{theorem}[Optimal flow and network surplus]
\label{thm:equivalence}
For any $v\in W$ and $q\geq 0$,  the flow $y^*$ is the unique solution
of~\eqref{eq:primal}. Moreover,
\[
  H^*(v;q)=q^\top V^*,
  \qquad H(y^*)+H^*(v;q)=v^\top y^*.
\]
% The value $V^*$ also minimizes the Bellman-inequality dual
% \eqref{eq:dual-global}. 
For fixed $q$, $W$ is contained in the
interior of the domain of $H^*(\cdot;q)$, and $H^*(\cdot;q)$ is
continuously differentiable on $W$ with $\nabla_v H^*(v;q)=y^*(v;q)$.
\end{theorem}

\begin{proof}
See Appendix~\ref{app:properness-gradient-proof}.
\end{proof}

\begin{remark}[Multiple origins]\label{rem:multiple-origins}
For fixed link utilities $v$, the Bellman solution and policy depend
on the destination but are independent of demand. Thus one Bellman
solve serves all origins sharing a destination. Both $y^*(v;q)$ and
$H^*(v;q)$ are linear in $q$. In particular, for
$q=\sum_o q_o e_o$, we have $y^*(v;q)=\sum_o q_o y^*(v;e_o)$.
When congestion makes utilities depend on aggregate flow, the
single-origin problems are coupled through those utilities.
\end{remark}

We solve~\eqref{eq:bellman} by modified policy iteration. With
initialization from a proper policy, modified policy iteration
converges globally under the maintained assumptions
\citep[Theorem~4]{yao_PUME_2026}. Appendix~\ref{app:mpi} gives the
implementation details.

\subsection{Smoothness of the forward solution}
\label{sec:smoothness}

We study how the forward solution depends on $v\in W$ when the optimal
policy can assign zero probability to some links. The following lemma
localizes the Bellman smoothness argument of
\citet[Proposition~3 and Appendix~A.5]{yao_PUME_2026}.
The subsequent proposition shows that locally constant support and
positive curvature along the active simplex at visited nodes suffice
for $C^1$ link flows and a $C^2$ network surplus.

Write $V^*(v)$ for the unique solution of Bellman equation~\eqref{eq:bellman} at $v \in W$ and $x^*(v) = \nabla\Omega^*(U(V^*(v); v))$ for the induced policy, where $\nabla\Omega^*$ acts node-wise.

\begin{lemma}[Smoothness and continuity of the Bellman solution]
\label{lem:bellman-smooth-continuity}
Let $V^*(v)$ solve the Bellman equation~\eqref{eq:bellman} at $v \in W$ and let $k \geq 1$ be an integer. If each $\Omega_i^*$ is $C^k$ in a neighborhood of $U_i(V^*(v))$, then $v \mapsto V^*(v)$ is $C^k$ in a neighborhood of $v$. In particular, the case $k = 1$ holds automatically and $v \mapsto x^*(v)$ is continuous on $W$.
\end{lemma}
\begin{proof}
    The proof is provided in Appendix~\ref{app:bellman-smooth-continuity}.
\end{proof}

When $\Omega_i$ admits corner solutions, $\Omega_i^*$ need not be globally $C^2$. For example, under sparsemax, it fails to be twice differentiable along boundaries where links enter or leave the support. 
We therefore give local conditions ensuring smoothness of $x^*$ and $H^*$. We say a link $(i,j)$ is \emph{active} at $v$ if $x^*_{(i,j)}(v) > 0$, and the \emph{active set} at node $i$ is $\cS^*_i(v) = \{j \in \cL(i) : x^*_{(i,j)}(v) > 0\}$, and for demand $q \in \R_+^{|\cN|-1}$ and $\tilde v \in W$, let $\cN^*_q = \{i \neq d : \mu^*_i(\tilde v; q) > 0\}$ be the set of visited nodes.

\begin{proposition}[Differentiability of $x^*_i$ and $H^*$]
    \label{prop:x-differentiable}
    Fix demand $q \in \R_+^{|\cN|-1}$ and $\tilde v \in W$. For each $i \in \mathcal{N}_q^*$, write $\bar x^*_i$ as the subvector of $x^*_i$ restricted to the active links $\cS^*_i(\tilde v)$, and $\bar\Omega_i$ as the corresponding restriction of $\Omega_i$ with inactive coordinates fixed at zero, such that $\bar\Omega_i(\bar x^*_i) = \Omega_i(x^*_i)$. Suppose that
    \begin{enumerate}[noitemsep, label=(\roman*)]
        \item the active sets $\mathcal{S}_i^*(v)$, $i \in \mathcal{N}_q^*$, are constant on a neighborhood $\mathcal{V}_0 \subseteq W$ of $\tilde v$; and
        \item[(ii)] for each $i \in \mathcal{N}_q^*$, $\bar\Omega_i$ admits a local $C^2$ extension from its domain around $\bar x_i^*(\tilde v)$ in $\R^{|\mathcal{S}_i^*(\tilde v)|}$, still denoted $\bar\Omega_i$, whose Hessian $\nabla^2\bar\Omega_i(\bar x_i^*(\tilde v))$ is positive definite on $\{a : \mathbf 1^\top a = 0\}$.
        % \item $\bar\Omega_i$ coincides on its domain with a function that is $C^2$ on a neighborhood of $\bar x_i^*(\tilde v)$ in $\R^{|\cS_i^*(\tilde v)|}$, still denoted $\bar\Omega_i$, whose Hessian $\nabla^2\bar\Omega_i(\bar x_i^*(\tilde v))$ is positive definite on $\{a : \mathbf 1^\top a = 0\}$.
    \end{enumerate}
    Then there exists a neighborhood of $\tilde v$ on which $v \mapsto x_i^*(v)$ is continuously differentiable in $v$ for every $i \in \mathcal{N}_q^*$, $v \mapsto y^*(v; q)$ is continuously differentiable, and $v \mapsto H^*(v;q)$ is twice continuously differentiable.
\end{proposition}

\begin{proof}
    The proof is provided in Appendix~\ref{app:x-differentiable}.
\end{proof}
Condition~(i) concerns links whose activity status is stable under small
changes in utilities. If, at each visited node, $\Omega_i$ admits a local
$C^1$ extension around $x_i^*(\tilde v)$, strict complementarity ensures
that every inactive link remains inactive in a neighborhood of $\tilde v$.
Active links remain active by continuity of $x^*$, so the active sets are
locally constant (Lemma~\ref{lem:constant-active-set} in Appendix~\ref{app:constant-active-set-proof}). For separable
perturbations, Section~\ref{sec:policy-regularity} gives a different
sufficient condition for smoothness at an entry threshold.
% Condition~(i) holds whenever strict complementarity holds at $\tilde v$, which implies no inactive link leaving a visited node is on the margin of becoming active (Lemma~\ref{lem:constant-active-set} in Appendix~\ref{app:constant-active-set-proof}). Section~\ref{sec:policy-regularity} gives explicit conditions under the separable specification, including cases where $\Omega_i^*$ remains $C^2$ even across active-set boundaries.

\section{Inverse M-PURC Problem} 
\label{sec:estimation}
In this section, we formulate and solve the inverse M-PURC problem and analyze the properties of the proposed estimator. In what follows, after setting the  problem (Section \ref{sec:param}),  we propose the Fenchel--Young loss as a suitable metric for estimation in Section \ref{sec:fy-loss}.  Sections \ref{sec:est-obj} and \ref{sec:algorithm} then present, respectively, the formulation of the inverse problem and the solution algorithm.  Section \ref{sec:asymptotic} closes with the analysis of asymptotic properties.

\subsection{Settings}
\label{sec:param}
To relate observed route choices to link characteristics, we parameterize link utilities as a linear function of link attributes, i.e., 
\begin{equation}\label{eq:param}
  v_{(i,j)} = \beta^\top z_{(i,j)},
\end{equation}
where $z_{(i,j)} \in \R^p$ is a vector of observable link attributes and $\beta \in \R^p$ is a vector of behavioral parameters to be estimated.  

We write $\beta_0$ for the true parameter. Quantities evaluated at $v = Z^\top\beta$ are indexed by $\beta$: for destination $d$ and demand $q$, $y_d^*(q,\beta) := y_d^*(Z^\top\beta; q)$, and similarly $V^*(\beta)$, $x^*(\beta)$, $\mu^*(\beta)$, and $U^*(\beta) := U\bigl(V^*(\beta); Z^\top\beta\bigr)$, the full utilities at the Bellman solution.

The data consist of observed link traversals grouped by destination. For each destination $d$, let $N_d$ denote the number of observed travelers and  $y_d^{\mathrm{obs}} \in \R_+^{|\cL|}$ the vector of aggregate observed link flows, constructed by summing the individual link traversals across all travelers sharing destination $d$. The demand vector is $q_d \in \R_+^{|\cN|-1}$, where $(q_d)_i$ is the number of travelers originating at node $i$ with destination $d$.

Given $q_d$ and the link utilities specified
by $\beta$, the forward M-PURC problem predicts
a link-flow vector $y_d^*(\beta)$.
The inverse M-PURC problem seeks to estimate
$\beta$ by minimizing a suitable loss function
that measures the discrepancy between the
predicted flows $y_d^*(\beta)$ and their
observed counterparts $y_d^{\mathrm{obs}}$
across destinations.
\subsection{The Fenchel--Young loss}
\label{sec:fy-loss}

For perturbations that generate sparsity, the standard Maximum likelihood estimation method does not fit well, since the log-likelihood function is undefined whenever an observed traversal falls on a link with zero model probability. The conjugate pair $(H, H^*)$ provides a loss function that remains finite and convex at such corner solutions. For destination $d$, the \emph{Fenchel--Young loss} is
\begin{equation}\label{eq:fy-loss-est}
  \ell_d(v) = H_d(y_d^{\mathrm{obs}}) + H_d^*(v) - (y_d^{\mathrm{obs}})^\top v,
\end{equation}
where $H_d^*$ is the surplus function for destination $d$ with demand $q_d$. The following properties are standard for Fenchel--Young losses \citep{blondel_learning_2020}; we state them here to highlight their implications for estimation of models that allow corner solutions.

\begin{proposition}[Properties of the Fenchel--Young loss]\label{prop:fy}
For any feasible observed flow $y_d^{\mathrm{obs}}$, the loss $\ell_d$
satisfies:
\begin{enumerate}[noitemsep, label=(\roman*)]
  \item \emph{Non-negativity:} $\ell_d(v) \geq 0$ for all $v$.
  \item \emph{Zero at optimum:} For $v \in W_d$, $\ell_d(v) = 0$
  if and only if $y_d^{\mathrm{obs}} = y_d^*(v)$.
  \item \emph{Convexity:} $\ell_d$ is convex in $v$.
  \item \emph{Finiteness:} $\ell_d(v)$ is finite for all
  $v \in \mathrm{int}(\mathrm{dom}\, H_d^*)$.
  \item \emph{Gradient:} For $v \in W_d$,
  \begin{equation}\label{eq:fy-grad-v}
    \nabla_v \ell_d(v) = y_d^*(v) - y_d^{\mathrm{obs}}.
  \end{equation}
\end{enumerate}
\end{proposition}

\begin{proof}
The Fenchel--Young inequality gives (i), with equality if and only if
$y_d^{\mathrm{obs}} \in \partial H_d^*(v)$.
For $v \in W_d$, Theorem~\ref{thm:equivalence} gives
$\partial H_d^*(v)=\{\nabla_v H_d^*(v)\}=\{y_d^*(v)\}$,
which proves (ii). Property (iii) follows because $H_d^*$ is convex
and the remaining terms in~\eqref{eq:fy-loss-est} are affine in $v$.
For (iv), $H_d(y_d^{\mathrm{obs}})$ is finite on the feasible flow set
and $H_d^*(v)$ is finite on the interior of its domain.
Finally, differentiating~\eqref{eq:fy-loss-est} on $W_d$ and using
$\nabla_v H_d^*(v)=y_d^*(v)$ gives (v).
\end{proof}

% \begin{proposition}[Properties of the Fenchel--Young loss]\label{prop:fy}
% The loss $\ell_d$ satisfies:
% \begin{enumerate}[noitemsep, label=(\roman*)]
%   \item \emph{Non-negativity:} $\ell_d(v) \geq 0$ for all $v$ and feasible $y_d^{\mathrm{obs}}$.
%   \item \emph{Zero at optimum:} For $v \in \mathrm{int}(\mathrm{dom}\, H_d^*)$, $\ell_d(v) = 0$ if and only if $y_d^{\mathrm{obs}} = y_d^*(v)$.
%   \item \emph{Convexity:} $\ell_d$ is convex in $v$.
%   \item \emph{Finiteness:} $\ell_d(v)$ is finite for all $v \in \mathrm{int}(\mathrm{dom}\, H_d^*)$.
%   \item \emph{Gradient:} For $v \in \mathrm{int}(\mathrm{dom}\, H_d^*)$, \begin{equation}\label{eq:fy-grad-v}
%   \nabla_v \ell_d(v) = y_d^*(v) - y_d^{\mathrm{obs}}.
% \end{equation}
% \end{enumerate}
% \end{proposition}

% \begin{proof}
% Properties (i) and (ii) are the Fenchel--Young inequality: $H(y) + H^*(v) \geq y^\top v$, with equality if and only if $y = \nabla H^*(v)$, for any $v \in \mathrm{int}(\mathrm{dom}\, H_d^*)$. Property (iii) holds because $H^*$ is convex and $(y_d^{\mathrm{obs}})^\top v$ is linear. Property (iv) holds by definition of  $\mathrm{int}(\mathrm{dom}\, H_d^*)$. Property (v) follows from Theorem~\ref{thm:equivalence}.
% \end{proof}

Since $H(y_d^{\mathrm{obs}})$ does not depend on $v$, minimizing
$\ell_d$ is equivalent to minimizing
\begin{equation}\label{eq:fy-working-est}
  H_d^*(v) - (y_d^{\mathrm{obs}})^\top v,
\end{equation}
with gradient being the difference between predicted and observed aggregate link flows (Equation \eqref{eq:fy-grad-v}).

\begin{proposition}[Equivalence to MLE for the recursive logit]\label{prop:fy-mle}
Let \[\Omega_i(x_i) = l \sum_{j \in \cL(i)} x_{(i,j)} \ln x_{(i,j)} + \delta_{\Delta_i}(x_i)\] with a common scale $l > 0$. Then, for every destination $d$,
\[
  -\mathrm{LL}_d(v) \;=\; \frac{1}{l}\bigl[H_d^*(v) - (y_d^{\mathrm{obs}})^\top v\bigr]
  \;=\; \frac{1}{l}\bigl[\ell_d(v) - H(y_d^{\mathrm{obs}})\bigr],
\]
so the Fenchel--Young estimator and the maximum likelihood estimator of the recursive logit coincide.
\end{proposition}

\begin{proof}
Under the entropy perturbation the node surplus is the log-sum-exp, and the recovery formula~\eqref{eq:optimal_policy} gives the recursive logit probabilities of \citet{fosgerau_link_2013},
\[
  \ln x^*_{(i,j)} = \bigl(v_{(i,j)} + V^*_j - V^*_i\bigr)/l .
\]
Substituting into the aggregate log-likelihood,
\[
  -\mathrm{LL}_d(v)
  = -\sum_{(i,j) \in \cL} y^{\mathrm{obs}}_{d,(i,j)} \ln x^*_{(i,j)}(v)
  = -\frac{1}{l}\Bigl[(y_d^{\mathrm{obs}})^\top v
    + \sum_{(i,j) \in \cL} y^{\mathrm{obs}}_{d,(i,j)}\bigl(V^*_j - V^*_i\bigr)\Bigr].
\]
Collecting the second sum by node and using flow conservation $A y_d^{\mathrm{obs}} = q_d$ with $V^*_d = 0$ telescopes it to $-q_d^\top V^*$. Since $q_d^\top V^* = H_d^*(v)$ by Theorem~\ref{thm:equivalence}, the first equality follows; the second is the definition~\eqref{eq:fy-loss-est} of $\ell_d$. As $H(y_d^{\mathrm{obs}})$ does not depend on $v$ and $l > 0$, the two objectives have the same minimizers.
\end{proof}

The two estimators coincide only in the entropy case, since the telescoping in the proof requires the node-level probabilities to be multinomial logit in the full utilities. For sparsity-generating perturbations, the log-likelihood is undefined whenever an observed traversal falls on a link outside the active set, so maximum likelihood is unavailable, while the Fenchel--Young loss remains finite and convex there.

\subsection{Network-level Fenchel--Young loss}\label{sec:est-obj}

With link utilities parameterized as $v_{(i,j)} = \beta^\top z_{(i,j)}$, the total estimation objective across all destinations is
\begin{equation}\label{eq:obj-total}
  J(\beta) = \sum_d \bigl[H_d^*(Z^\top \beta) - (y_d^{\mathrm{obs}})^\top Z^\top \beta\bigr] = \sum_d \ell_d(Z^\top\beta) - \sum_d H_d(y_d^{\mathrm{obs}}),
\end{equation}
where $Z$ is the matrix of link attributes. The last sum does not depend on $\beta$, so minimizing $J$ is equivalent to minimizing the total Fenchel--Young loss. 
The gradient is
\begin{equation}\label{eq:grad-beta}
  \nabla_\beta J(\beta) = \sum_d \sum_{(i,j) \in \cL} \bigl(y_{d,(i,j)}^*(Z^\top \beta) - y_{d,(i,j)}^{\mathrm{obs}}\bigr)\, z_{(i,j)}.
\end{equation}
This is the moment condition requiring predicted aggregate link flows to match observed aggregate link flows across all destinations, weighted by link attributes.

%\paragraph{Feasible parameter set.} 
The feasible parameter set is
\[ B := \bigl\{\beta \in \R^p : Z^\top\beta \in \textstyle\bigcap_{d} W_d\bigr\}, \] 
where $W_d$ is the set $W$ for destination $d$.
Set $B$ is open as the preimage of a finite intersection of open sets under a linear map, and contains the true parameter $\beta_0$ by Assumption~\ref{ass:dominant}. 
Since $B$ is open, we may fix a compact convex set 
\begin{equation}\label{eq:feas-set} 
    K \subset B \quad \text{with} \quad \beta_0 \in \mathrm{int}(K), 
\end{equation} 
and pose the estimation problem as 
\begin{equation}\label{eq:est-problem} 
    \hat\beta \in \arg\min_{\beta \in K} J(\beta). 
\end{equation} 
Since $J$ is finite and convex on the open set $B \supset K$, it is continuous on $K$ and a minimizer exists. 
Interiority makes the constraint asymptotically inactive: the unconstrained minimizer lies in $K$ with probability tending to one, so $\hat\beta$ coincides with it and the constraint does not affect the limiting distribution (Appendix~\ref{app:asymptotic-proof}).

\begin{proposition}[Convexity and identification]\label{prop:convex-J}
The objective $J: B \to \R$ defined in \eqref{eq:obj-total} is convex on $B$. 
Assuming $\mathrm{rank}(Z) = p$, $J$ is strictly convex if and only if for every $\beta_1 \ne \beta_2$ there exists a destination $d$ with $y_d^*(Z^\top\beta_1) \ne y_d^*(Z^\top\beta_2)$; that is different parameters produce different predicted flows for at least one destination.
\end{proposition}

\begin{proof}
 The proof is provided in Appendix~\ref{app:convex-J-proof}.
\end{proof}

\begin{remark}[Identification]\label{rem:identification}
We note the translational  invariance: \[H_d^*(v+A_d^\top\lambda)
=H_d^*(v)+\lambda^\top q_d,
\qquad
y_d^*(v+A_d^\top\lambda)=y_d^*(v).
\]
Thus adding the potential difference $\lambda_i-\lambda_j$ to the utility
of every link $(i,j)$ changes the level of the surplus but not the predicted
flows. 

Thus link attributes must contain variation beyond such node-potential differences to identify $\beta$. Full column rank of $Z$ alone is not sufficient for identification: a linear combination of
attributes that can be written as $\lambda_i-\lambda_j$ on every link has
no effect on route choice, such as signed changes in a node-level
quantity.

For perturbations that admit corner solutions, the flow-difference
condition in Proposition~\ref{prop:convex-J} has an additional practical
interpretation. A change in parameters must affect a behaviorally active
margin for at least one destination: it must either change utilities on
links that are active in the predicted policy, or move an inactive link
across its activation boundary. A utility change confined to links that
remain inactive leaves the predicted flows unchanged locally. Thus, in
sparse specifications, identification depends not only on variation in link attributes, but on whether that variation reaches the part of the network that is relevant for predicted choice.\end{remark}

\begin{lemma}[Twice differentiability of $J(\beta)$]
    \label{lem:twice-diff-J}
    Suppose the conditions in Proposition~\ref{prop:x-differentiable} hold at $\tilde v = Z^\top\tilde\beta \in \bigcap_d W_d$ with $q=e_o$ for every origin–destination pair $(o,d)$ that occurs in the data. Then each per-traveler loss $\ell_n$ and the objective $J$ are twice continuously differentiable on a neighborhood of $\tilde\beta$.
\end{lemma}

\begin{proof}
    The proof is provided in Appendix~\ref{app:twice-diff-J-proof}.
\end{proof}

\subsection{Solution algorithm}
\label{sec:algorithm}

By Theorem~\ref{thm:equivalence}, one Bellman solution per destination suffices to evaluate both $J$ and $\nabla J$ for multiple origins: the solution simultaneously yields the optimal policy $x^*$ and the node outflows $\mu^* = (I - P_{x^*}^\top)^{-1} q$.
Hence the predicted link flows are $y^*(\beta)=\mu^*(\beta)\odot x^*(\beta)$ and
\begin{equation}\label{eq:reduced-gradient}
  \nabla J(\beta)=Z\bigl(y^*(\beta)-y^{\mathrm{obs}}\bigr),
\end{equation}
with contributions summed across destinations.  Estimation is therefore a convex program in the $p$ coefficients, with all network-sized calculations confined to a nested fixed-point (NFXP) oracle for $J$ and $\nabla J$. This motivates the use of a Newton-type estimation procedure~\citep{lee_proximal_2014}. 

Given a current parameter $\beta^{(t)}$ in the compact convex set $K$ of \eqref{eq:feas-set}, let $g_t:=\nabla J(\beta^{(t)})$ be the current gradient and let $Q_t$ be a model matrix, intended as an approximation of the current (generalized) Hessian of $J(\beta^{(t)})$. The convergence result below requires only that $Q_t$ is a symmetric matrix that satisfies 
% \begin{equation}\label{eq:model-bounds} \underline{b}I\preceq Q_t, \end{equation}
% for some fixed $\underline{b} > 0$.
\begin{equation}\label{eq:model-bounds}
  \underline b I \preceq Q_t \preceq \overline b I
  \qquad\text{for all }t,
\end{equation}
for fixed constants $0<\underline b\leq \overline b<\infty$.

Define $\bar{\beta}^{(t+1)}\in K$ as the candidate parameter vector that minimizes a quadratic approximation of the objective:
\begin{align}
  &\bar{\beta}^{(t+1)}:=\arg\min_{\beta\in K}
  \left\{g_t^\top(\beta-\beta^{(t)})
  +\frac12(\beta-\beta^{(t)})^\top Q_t(\beta-\beta^{(t)})\right\}\label{eq:prox-model} 
\end{align}
and let $u_t := \bar{\beta}^{(t+1)} - \beta^{(t)}$ be the updating direction. 
The subproblem~\eqref{eq:prox-model} is a convex quadratic program in only $p$ variables. Convexity of $K$ ensures that $\beta^{(t)}+\eta u_t=(1-\eta)\beta^{(t)}+\eta \bar{\beta}^{(t+1)}\in K$ for every $\eta\in[0,1]$. A line search over $\eta$ therefore remains feasible without projection, and $J$ is finite at every trial point since $K\subset B$.

We measure convergence by the natural residual of the first order condition for $\beta$,
\begin{equation}\label{eq:natural-residual}
r(\beta)
:=
\left\|
\beta-\mathrm{Proj}_K
\left(
\beta-\frac{1}{M}\nabla J(\beta)
\right)
\right\|_\infty,
\qquad
M:=\sum_d \mathbf 1^\top q_d .
\end{equation}
Since $J$ is summed over travelers, $\nabla J/M$ is the corresponding
average gradient. This normalization makes the convergence tolerance
comparable across sample sizes. Moreover, $r(\beta)=0$ is equivalent to the
first-order optimality condition for \eqref{eq:est-problem}, since
multiplication of the gradient by the positive scalar $1/M$ does not change
that condition.
The computation consists of the line-search procedure in Algorithm~\ref{alg:prox-newton}, followed optionally by a short generalized-Newton polishing phase.

\begin{algorithm}[H]
\caption{Newton-type estimation algorithm for M-PURC}\label{alg:prox-newton}
\begin{algorithmic}[1]
\Require Compact convex set $K$; initial $\beta^{(0)}\in K$; model matrices $Q_t$ satisfying Eq.~\eqref{eq:model-bounds}; line search parameters $\sigma\in(0,\tfrac12)$, $\tau\in(0,1)$; tolerance $\varepsilon \geq 0$
\For{$t=0,1,2,\ldots$}
  \State Solve the Bellman equation at $\beta^{(t)}$ with MPI (Algorithm~\ref{alg:mpi})
  \State $J_t \gets J(\beta^{(t)})$, $\; g_t \gets \nabla J(\beta^{(t)})$ 
  \State \textbf{stop} if $r(\beta^{(t)}) \leq \varepsilon$ \Comment{Convergence check}
  \State Solve subproblem~\eqref{eq:prox-model} with updated $Q_t$, and set \Comment{Newton-type step}
  \[
  u_t\gets \bar{\beta}^{(t+1)}-\beta^{(t)}
  \]
  \State Choose the first $\eta_t\in\{1,\tau,\tau^2,\ldots\}$ such that \Comment{Line search} \[J(\beta^{(t)}+\eta_t u_t)\le J_t+\sigma\eta_t g_t^\top u_t\] 
  \State $\beta^{(t+1)}\gets\beta^{(t)}+\eta_t u_t$ \Comment{Parameter update}
\EndFor
% \State Optionally polish \Comment{Polishing phase}
\end{algorithmic}
\end{algorithm}

The convergence analysis below requires a regularity strengthening of Assumption~\ref{ass:omega}.

\begin{assumption}[Locally Lipschitz policy]\label{ass:lip-policy}
For each $i \in \cN \setminus \{d\}$, $\nabla \Omega_i^*$ is locally Lipschitz on $\mathrm{int}(\mathrm{dom}\,\Omega_i^*)$.
\end{assumption}

Assumption~\ref{ass:lip-policy} holds for the specifications used in this paper. For the entropy perturbation, $\nabla\Omega_i^*$ is the softmax, which is smooth. For the sparsity-generating perturbations of Section~\ref{sec:separable}, the choice map $\nabla\Omega_i^*$ is Lipschitz, see Section~\ref{sec:policy-regularity}.

% \begin{theorem}[Convergence]\label{thm:prox-newton-conv}
% Let Assumption~\ref{ass:lip-policy} and condition~\eqref{eq:model-bounds} hold. Then the sequence generated by Algorithm~\ref{alg:prox-newton} converges to a solution of \eqref{eq:est-problem}. If $J$ is strictly convex, the solution is unique.
% \end{theorem}
\begin{theorem}[Convergence]\label{thm:prox-newton-conv}
Suppose Assumption~\ref{ass:lip-policy} and
condition~\eqref{eq:model-bounds} hold, 
% Consider the line-search
% iteration of 
Algorithm~\ref{alg:prox-newton} with $\varepsilon = 0$ either stops at a solution of~\eqref{eq:est-problem} or generates iterates with  $J(\beta^{(t)}) \downarrow J(\hat \beta)$ whose 
% with exact subproblem
% solutions and without the positive-tolerance stopping rule or the
% optional polishing phase. If the iteration reaches a point with
% $r(\beta^{(t)})=0$, that point solves~\eqref{eq:est-problem}.
% Otherwise, 
 accumulation points all solve
\eqref{eq:est-problem}.
% , and $J(\beta^{(t)})$ converges to the optimal
% value. 
If the minimizer is unique, as when $J$ is strictly convex on
$K$, the iterates converge to it.
\end{theorem}
\begin{proof}
The proof is provided in Appendix~\ref{app:prox-newton-conv-proof}.
\end{proof}

Each accepted iteration requires one Bellman solve per destination, which can be parallelized.
Rejected line-search trials require additional objective evaluations, that involve extra Bellman solves; these are fast in practice when warm started.
Although the algorithm requires solving a quadratic program, it involves only $p$-dimensional variables and can be solved efficiently~\citep{schwan2023piqp}. 

\medskip

%\paragraph{Choosing the model matrix $Q_t$.}
Different choices of $Q_t$ give first-order, quasi-Newton, and generalized-Newton versions of the same procedure. Taking $Q_t=I$ gives
\[
\bar{\beta}^{(t+1)}
=
\mathrm{Proj}_K
\bigl(\beta^{(t)}-\nabla J(\beta^{(t)})\bigr),
\]
and hence the projected-gradient direction. 

Another option is BFGS \citep[Chapter~6]{nocedal_numerical_2006}.
For $\overline b>\underline b$, choose $\tilde Q_0\succ 0$ such that
$\tilde Q_0+\underline b I\preceq\overline b I$, and set
$Q_0=\tilde Q_0+\underline b I$. For $t\geq 1$, let
\[
  \Delta\beta_{t-1}:=\beta^{(t)}-\beta^{(t-1)},
  \qquad
  \Delta g_{t-1}:=g_t-g_{t-1}.
\]
If the curvature condition
$\Delta\beta_{t-1}^\top\Delta g_{t-1}>0$ holds, form the BFGS
candidate
\begin{equation}\label{eq:bfgs-update}
  \widehat Q_t
  =\tilde Q_{t-1}
  -\frac{
    \tilde Q_{t-1}\Delta\beta_{t-1}\Delta\beta_{t-1}^\top\tilde Q_{t-1}
  }{
    \Delta\beta_{t-1}^\top\tilde Q_{t-1}\Delta\beta_{t-1}
  }
  +\frac{
    \Delta g_{t-1}\Delta g_{t-1}^\top
  }{
    \Delta\beta_{t-1}^\top\Delta g_{t-1}
  }.
\end{equation}
Set $\tilde Q_t=\widehat Q_t$ if the curvature condition holds and
$\widehat Q_t+\underline b I\preceq\overline b I$.
Otherwise, retain $\tilde Q_t=\tilde Q_{t-1}$.
In either case, set $Q_t=\tilde Q_t+\underline b I$.
The BFGS update preserves positive definiteness under the curvature
condition, so the shifted model matrices satisfy
$\underline b I\preceq Q_t\preceq\overline b I$ for all $t$.

% Another option is BFGS \citep[Chapter~6]{nocedal_numerical_2006}. Let $\tilde Q_0\succ0$, and for $t\ge1$ define
% \[
%   \Delta \beta_{t-1}:=\beta^{(t)}-\beta^{(t-1)},
%   \qquad \Delta g_{t-1}:=g_t-g_{t-1}.
% \]
% Here $\Delta \beta_{t-1}$ is the parameter displacement and $\Delta g_{t-1}$ is the corresponding change in the gradient. Whenever the curvature condition $\Delta \beta_{t-1}^\top \Delta g_{t-1}>0$ holds, update
% \begin{equation}\label{eq:bfgs-update}
%   \tilde Q_t
%   =\tilde Q_{t-1}
%   -\frac{\tilde Q_{t-1}\Delta \beta_{t-1}\Delta \beta_{t-1}^\top \tilde Q_{t-1}}
%   {\Delta \beta_{t-1}^\top \tilde Q_{t-1}\Delta \beta_{t-1}}
%   +\frac{\Delta g_{t-1}\Delta g_{t-1}^\top}{\Delta \beta_{t-1}^\top \Delta g_{t-1}},
%   \qquad Q_t:=\tilde Q_t+\underline{b} I,
% \end{equation}
% and otherwise set $\tilde Q_t=\tilde Q_{t-1}$. Combined with the quadratic subproblem and line search, this gives the proximal full-BFGS method studied by \citet{lee_proximal_2014}.

If a generalized Hessian $G_t\in\partial\nabla J(\beta^{(t)})$ is available, convexity makes $G_t$ positive semidefinite and one may take $Q_t=G_t+ \underline{b} I$ so that the boundedness condition~\eqref{eq:model-bounds} is satisfied.
This then makes the algorithm a regularized (generalized) Newton method; see, e.g., \citet{qi_convergence_1993}. 

%\paragraph{Polishing.}
\medskip

Polishing may be applied near the solution, where further progress of Algorithm~\ref{alg:prox-newton} can be limited by numerical precision of the objective. The line search compares values of $J$, which is evaluated as a difference of potentially large and nearly cancelling sums. Once the attainable decrease becomes comparable to this numerical error, the line search may fail to certify further descent even though the natural residual can still be reduced. 

Under the conditions of Proposition~\ref{prop:sparsity}(ii), $V_d^*$ is twice continuously differentiable in a neighborhood of the utility vector under consideration, providing the local smoothness needed for Newton refinement. 
We therefore append an optional polishing phase: starting from the final iterate of Algorithm~\ref{alg:prox-newton}, we take a small fixed number of generalized-Newton steps. At each step, we solve \eqref{eq:prox-model} with 
\[
Q=G+\underline b I,
\qquad
G\in\partial\nabla J(\beta),
\]
take the resulting full step $\beta\gets\bar\beta$, and retain the polishing iterate with the smallest natural residual. The phase stops at a target for the natural residual or at a fixed number of steps, whichever occurs first.
The polishing phase requires only evaluations of $\nabla J$ and $G$ and is therefore not limited by the numerical accuracy of the objective. Moreover, the final $G$ is the sample analogue of $\mathcal H$ in \eqref{eq:bread}, which is also used to construct the asymptotic variance estimator.

\subsection{Asymptotic properties}
\label{sec:asymptotic}

The Fenchel--Young estimator is a convex M-estimator with an i.i.d.\ loss defined at the per-traveler level. We derive its  asymptotic properties using \citet{hjort_asymptotics_2011}. For the M-PURC, the observed object is a vector of link traversal counts rather than a single choice indicator. The curvature of the criterion is therefore determined by the expected Jacobian of the predicted link flow, which in turn follows from implicit differentiation of the Bellman equation under mild conditions.

Let $\tilde y_n \in \mathbb{Z}_+^{|\cL|}$ record the number of times traveler $n$ traverses each link on the observed trip from $o_n$ to $d_n$, so that $\tilde y_n$ is a feasible flow for the single-traveler demand $e_{o_n}$. 
On a network with cycles, an observed trip need not form a simple path, so $\tilde y_n$ is a vector of traversal counts rather than an indicator; properness (Theorem~\ref{thm:equivalence}) makes it almost surely finite when observations are generated by the model.

Aggregate observed flows decompose as $y_d^{\mathrm{obs}} = \sum_{n:\, d_n = d} \tilde y_n$, and since $H_d^*(v;q) = q^\top V_d^*(v)$ is linear in the demand (Step~2 of the proof of Theorem~\ref{thm:equivalence} in Appendix~\ref{app:properness-gradient-proof}), the objective~\eqref{eq:obj-total} is the sum of per-traveler losses $J(\beta) = \sum_{n=1}^N \ell_n(\beta)$ with
\[
  \ell_n(\beta)
  = H_{d_n}^*(Z^\top\beta;\, e_{o_n})
    - \tilde y_n^\top Z^\top\beta .
\]
The per-traveler score is
\begin{equation}\label{eq:score-n}
  s_n(\beta)
  := \nabla_\beta \ell_n(\beta)
  = Z\bigl(y_{d_n}^*(e_{o_n}, \beta) - \tilde y_n\bigr),
\end{equation}
the attribute-weighted gap between predicted and realized link usage. Each $\ell_n$ is convex in $\beta$, as the composition of the convex $H_{d_n}^*$ with the linear map $\beta \mapsto Z^\top\beta$ less a linear term.

\begin{assumption}[Regularity]\label{ass:regularity} \leavevmode
\begin{enumerate}[noitemsep, label=(\roman*)]
    \item The observations $(\tilde y_n, o_n, d_n)$ are i.i.d.\ draws from a population distribution $P^\star$ supported on finitely many origin-destination pairs.
    \item The model is correctly specified in mean: $\E[\tilde y_n \mid o_n, d_n] = y_{d_n}^*(e_{o_n}, \beta_0)$.
    \item The observed flow has a finite second moment: $\E\|\tilde y_n\|_1^2 < \infty$.
    \item For every origin--destination pair $(o,d)$ that occurs with positive probability, the map $\beta\mapsto H_d^*(Z^\top\beta;e_o)$ is twice continuously differentiable in a neighborhood of $\beta_0$, and the matrix $\mathcal{H}:=\mathbb{E}[\nabla_\beta^2\ell_n(\beta_0)]$ is positive definite.
\end{enumerate}
\end{assumption}

Conditions (i) and (ii) are standard sampling and specification conditions. Condition (ii) restricts only the conditional mean of the observed traversal counts, not their full path distribution. 
 
Condition (iii) imposes a finite second moment on the observed traversal counts, allowing for repeated link traversals on networks with cycles.
Condition (iv) is a \emph{local} smoothness condition imposed only at the true parameter $\beta_0$. Twice differentiability there provides the quadratic expansion of the population criterion needed for asymptotic normality, thus extending it to the cases with sparsity-generating perturbations. Positive definiteness of $\mathcal H$ ensures that this local quadratic approximation is nondegenerate. Lemma~\ref{lem:twice-diff-J} provides a sufficient condition for twice continuous differentiability of $H^*_d(Z^\top\beta;e_o)$ in condition (iv) to hold.

\begin{theorem}[Consistency and asymptotic normality]
\label{thm:asymptotic}
Under Assumption~\ref{ass:regularity}, the Fenchel--Young estimator $\hat\beta$ satisfies $\hat\beta \xrightarrow{p} \beta_0$ and
\begin{equation}\label{eq:asymptotic}
  \sqrt{N}(\hat\beta - \beta_0)
  \xrightarrow{d}
  \mathcal{N}\bigl(0,\; \mathcal{H}^{-1}\,\mathcal{I}\,\mathcal{H}^{-1}\bigr),
\end{equation}
with $\mathcal{H}$ as in Assumption~\ref{ass:regularity}(iv) and $\mathcal{I} := \E\bigl[s_n(\beta_0)\,s_n(\beta_0)^\top\bigr]$. 
Since the observed traversal counts do not depend on $\beta$,
differentiating the score in~\eqref{eq:score-n} gives the bread matrix
\begin{equation}\label{eq:bread}
  \mathcal H
  =
  \E\!\left[
    \left.
    \frac{\partial}{\partial\beta}
    \bigl[Z\,y_{d_n}^*(e_{o_n},\beta)\bigr]
    \right|_{\beta=\beta_0}
  \right].
\end{equation}
The derivative exists under Assumption~\ref{ass:regularity}(iv)
because $Z\,y_{d_n}^*(e_{o_n},\beta)$ is the gradient of
$H_{d_n}^*(Z^\top\beta;e_{o_n})$ with respect to $\beta$.
When the full predicted flow vector is differentiable in $\beta$,
the derivative in~\eqref{eq:bread} can be evaluated by multiplying
its Jacobian by $Z$.
Under Assumption~\ref{ass:regularity}(ii), the meat matrix is
\[
  \mathcal I
  = Z\,\mathrm{Var}\bigl(
    \tilde y_n-y_{d_n}^*(e_{o_n},\beta_0)
  \bigr)\,Z^\top.
\]
% The bread matrix admits the Bellman representation
% \begin{equation}\label{eq:bread}
%   \mathcal{H} = Z\,\E\!\left[\frac{\partial y_{d_n}^*(e_{o_n}, \beta_0)}{\partial \beta}\right],
% \end{equation}
% and under Assumption~\ref{ass:regularity}(ii) the meat matrix equals $\mathcal{I} = Z\,\mathrm{Var}\bigl(\tilde y_n - y_{d_n}^*(e_{o_n},\beta_0)\bigr)\,Z^\top$.
\end{theorem}

The proof is given in Appendix~\ref{app:asymptotic-proof}, where we verify the hypotheses of \citet[Theorem~2.1]{hjort_asymptotics_2011}. 
The matrix $\mathcal H$ is obtained from the expected Jacobian of the predicted link flows, while $\mathcal I$ is the covariance matrix of the score. 
The sample analogues are evaluated at $\hat\beta$.
The bread estimator $\hat{\mathcal H}$ is the average of the
per-traveler Hessians $\nabla_\beta^2\ell_n(\hat\beta)$, and the
meat estimator $\hat{\mathcal I}$ is the average of the outer
products $s_n(\hat\beta)s_n(\hat\beta)^\top$.
%Their sample analogues are evaluated at $\hat\beta$: $\hat{\mathcal H}$ uses the empirical flow Jacobian, and $\hat{\mathcal I}$ uses the empirical outer product of the scores in \eqref{eq:score-n}.

%============================================================================
\section{Separable node perturbations and endogenous sparsity}
\label{sec:separable}

The Markov decomposition of Section~\ref{sec:recursive} holds for general node perturbations $\Omega_i$. This section specializes to a separable class in which each $\Omega_i$ is a sum of link perturbations. 
This specialization is useful for two reasons. First, the node-level problem becomes a PURC problem to which the convex-duality results of \citet{fosgerau_convex_2026} apply directly. This yields a link-by-link recovery formula for the choice probabilities. 
Second, the same formula makes it clear when links receive exactly zero probability, giving rise to endogenous sparsity without needing a prespecified choice set.

\begin{definition}[Link perturbation]\label{def:h}
A \emph{link perturbation} is a convex function $h : \R \to (-\infty, +\infty]$ satisfying:
\begin{enumerate}[noitemsep, label=(\roman*), leftmargin=2em]
  \item $\mathrm{dom}\,h = \R_+$, and $h$ is continuous relative to $\R_+$;
  \item $h(0) = 0$;
  \item $h$ is twice continuously differentiable on $(0,\infty)$ with $h'' > 0$;
  \item $\lim_{\xi \to \infty} h(\xi)/\xi = +\infty$.
\end{enumerate}
\end{definition}

Conditions (i), (iii), and (iv) are those of \citet{fosgerau_convex_2026}, with strict convexity strengthened to positive curvature in (iii). Condition (ii) normalizes the level of $h$, which would be without loss of generality in a static choice model, but in the Markov model the level of $h$ affects continuation values and thus potentially route choice. We therefore treat $h(0)=0$ as part of the model specification.
 
A \emph{separable node perturbation} is the sum of link perturbations.

\begin{equation}\label{eq:separable}
  \Omega_i(x_i) = \sum_{j \in \cL(i)} h_{(i,j)}(x_{(i,j)}) + \delta_{\Delta_i}(x_i),
\end{equation}
where $\delta_{\Delta_i}$ is the convex indicator of the probability simplex. This satisfies Assumption~\ref{ass:omega}: each $h_{(i,j)}$ is closed by (i), so $\Omega_i$ is proper and closed with $\mathrm{dom}\,\Omega_i = \Delta_i$, and it is strictly convex on $\Delta_i$ by (iii).

The conditions in Definition~\ref{def:h} are chosen so that the node-level problem falls within the convex-duality framework of~\citet{fosgerau_convex_2026}. 
Indeed, under the separable specification, the node-level problem \eqref{eq:Lambda} is the PURC problem of \citet{fosgerau_convex_2026} on a two-node network with the outgoing links in $\cL(i)$  as parallel links. 
There is one unit of demand, the link cost vector is $-U_i$, and flow conservation reduces to $\mathbf{1}^\top x_i = 1$, while non-negativity is already ensured by $\mathrm{dom}\,h_{(i,j)} = \R_+$. 

The duality theorem of \citet[Theorem~3]{fosgerau_convex_2026} therefore applies directly.
Since the two-node representation has a single flow-conservation constraint, its dual multiplier is a scalar, which we denote by the \emph{node potential} $\lambda_i$.
The theorem then gives the following \emph{probability-recovery formula}
\begin{equation}\label{eq:recovery}
  x_{(i,j)}^* = \nabla h_{(i,j)}^*(U_{(i,j)} - \lambda_i^*),
\end{equation}
in which $\lambda_i^*$ is chosen so that the recovered
probabilities sum to one:
\begin{equation}\label{eq:flowcons}
  \psi_i(\lambda_i) := \sum_{j \in \cL(i)} \nabla h_{(i,j)}^*(U_{(i,j)} - \lambda_i) = 1.
\end{equation}
The map $\psi_i$ in Eq.~\eqref{eq:flowcons} is continuous and decreasing in $\lambda_i$, and is strictly decreasing wherever it is positive.
It therefore has a unique solution $\lambda_i^*$, which can be found by a one-dimensional root search using bisection or Newton's method. 

Once $\lambda_i^*$ is known, the node value function is
\begin{equation}\label{eq:value-dual}
  V_i = \Omega_i^*(U_i) = \lambda_i^* + \sum_{j \in \cL(i)} h_{(i,j)}^*(U_{(i,j)} - \lambda_i^*).
\end{equation}

The recovery formula also characterizes sparsity.
Let \[h'_{(i,j)}(0^+) := \lim_{\xi \downarrow 0} h'_{(i,j)}(\xi) \in [-\infty,+\infty)\] 
denote \textit{entry threshold}, which is the marginal cost of the first unit of probability placed on the link.
Following~\citet[Lemma~1]{fosgerau_convex_2026}, we can use it to identify the activation condition
\[
x_{(i,j)}^*>0
\Leftrightarrow
U_{(i,j)} - \lambda_i^*
>
h'_{(i,j)}(0^+),
\]
under which the marginal benefit of activating link $(i,j)$ exceeds the corresponding marginal cost $h'_{(i,j)}(0^+)$.
Hence, the \emph{active set} at node $i$ is
\begin{equation}\label{eq:active-set}
  \cS_i^* := \bigl\{j \in \cL(i) : U_{(i,j)} - \lambda_i^*>  h'_{(i,j)}(0^+)\bigr\} .
\end{equation}

Thus, if $h'_{(i,j)}(0^+)=-\infty$, the link is always active, whereas a finite entry threshold $h'_{(i,j)}(0^+) > -\infty$ permits the link to receive exactly zero probability. 
The activation condition~\eqref{eq:active-set} depends on the common node potential $\lambda_i^*$ and therefore on the utilities of the other outgoing links. 
Consequently, sparsity emerges endogenously when $U_{(i,j)} - \lambda_i^* \le h'_{(i,j)}(0^+)$ rather than through a prespecified choice set.

\subsection{Regularity of the policy map}
\label{sec:policy-regularity}

The convergence analysis of Section~\ref{sec:algorithm} requires a Lipschitz policy map (Assumption~\ref{ass:lip-policy}), and the asymptotic theory of Section~\ref{sec:asymptotic} requires twice differentiability of $\beta\mapsto H^*_d(Z^\top \beta;e_o)$ at the true parameter $\beta_0$ (Assumption~\ref{ass:regularity}(iv)). 
Under the separable specification, both properties can be characterized in terms of the curvature of the link perturbations.

The only potential loss of smoothness occurs when a link enters or
leaves the active set. To see this, consider a link with finite entry
threshold
\[
\tau_{(i,j)}:=h'_{(i,j)}(0^+).
\]
By \citet[Lemma~1]{fosgerau_convex_2026},
\[
\nabla h_{(i,j)}^*(s)
=
\begin{cases}
0,
    & s\leq \tau_{(i,j)},\\[2mm]
(h'_{(i,j)})^{-1}(s),
    & s>\tau_{(i,j)}.
\end{cases}
\]
Above the entry threshold, the derivative of the recovery map is
\[
  \frac{d}{ds}\nabla h_{(i,j)}^*(s)
  =
  \frac{1}{
    h''_{(i,j)}\bigl((h'_{(i,j)})^{-1}(s)\bigr)
  },
  \qquad s>\tau_{(i,j)}.
\]
As $s\downarrow\tau_{(i,j)}$, we have
$(h'_{(i,j)})^{-1}(s)\downarrow 0$. Thus, under the condition
\begin{equation}\label{eq:smooth-paste}
  \lim_{\xi\downarrow 0} h''_{(i,j)}(\xi)=+\infty,
\end{equation}
the derivative on the active branch tends to zero. Since
$\nabla h_{(i,j)}^*$ is continuous at the threshold, the mean value
theorem gives a right derivative of zero there. This agrees with the
left derivative of the inactive branch, which is identically zero.
We refer to~\eqref{eq:smooth-paste} as the \emph{smooth-paste
condition}. Under this condition, the recovery map is $C^1$ across
the entry threshold. The following proposition shows how this
link-level condition yields smoothness of the Bellman solution when
the active set changes.
% Above the threshold,
% \[
% \frac{d}{ds}\nabla h_{(i,j)}^*(s) = \frac{1}{h''_{(i,j)}\!\left((h'_{(i,j)})^{-1}(s)\right)} ,
% \]
% and $(h'_{(i,j)})^{-1}(s) \downarrow 0$ as $s \downarrow h'_{(i,j)}(0^+)$, so the right derivative of $\nabla h^*_{(i,j)}$ at the threshold is $\lim_{\xi\downarrow0} 1/h''_{(i,j)}(\xi)$. It therefore matches the zero derivative of the inactive branch when
% \begin{equation}\label{eq:smooth-paste}
% \lim_{\xi\downarrow0}h''_{(i,j)}(\xi)=+\infty.
% \end{equation}
% Under Eq.~\eqref{eq:smooth-paste}, the probability on a link rises from zero with zero slope as its marginal benefit crosses the entry threshold. The next proposition establishes the regularity of the policy map under the separable specification. It complements Proposition~\ref{prop:x-differentiable}, which covers general $\Omega_i$ but excludes ties at visited nodes, by also admitting ties at links that satisfy smooth paste.

\begin{proposition}[Regularity of the policy and the value function]\label{prop:sparsity}
Let $\Omega_i$ be given by \eqref{eq:separable} with each $h_{(i,j)}$ satisfying Definition~\ref{def:h} and suppose that
\begin{align}\label{eq:curvature_hypothesis}
    \inf_{0 < \xi \leq 1} h''_{(i,j)}(\xi) > 0 \qquad \forall (i,j) \in \cL.
\end{align} Then:
\begin{enumerate}[noitemsep, label=(\roman*), leftmargin=2em]
  \item $\nabla\Omega_i^*$ is Lipschitz on $\R^{|\cL(i)|}$, so Assumption~\ref{ass:lip-policy} holds;
  \item Let $v\in W$, and let $V^*$ solve the Bellman
equation~\eqref{eq:bellman} at $v$. Suppose that, at every node
$i\neq d$, the smooth-paste condition~\eqref{eq:smooth-paste}
holds for each link $(i,j)$ that is exactly at its entry threshold,
that is, for each link satisfying
\[
  U_{(i,j)}(V^*)-\lambda_i^*=h'_{(i,j)}(0^+).
\]
Then $V^*$ is twice continuously differentiable in a neighborhood
of $v$. In particular, if $v=Z^\top\beta_0$, then
$H_d^*(v;e_o)=V_d^*(o)$ implies that
$\beta\mapsto H_d^*(Z^\top\beta;e_o)$ is twice continuously
differentiable near $\beta_0$. If the condition holds for every
destination in the support of the data, the smoothness requirement
of Assumption~\ref{ass:regularity}(iv) follows.
  % \item Let $V^*$ solve the Bellman equation~\eqref{eq:bellman} at $v$. Suppose that at every node $i \neq d$, either no link is exactly at its entry threshold, \[U_{(i,j)}(V^*) - \lambda_i^* \neq  h'_{(i,j)}(0^+), \qquad \forall j \in \cL(i)\] or the smooth-paste condition~\eqref{eq:smooth-paste}  holds at every $j \in \cL(i)$.  Then $V^*$ is twice continuously differentiable in a neighborhood of $v$. In particular, if $v=Z^\top\beta_0$, then since $H_d^*(v;e_o)=V_d^*(o)$ and $\beta\mapsto Z^\top\beta$ is linear, the map $\beta\mapsto H_d^*(Z^\top\beta;e_o)$ is twice continuously differentiable near $\beta_0$, so the smoothness requirement of Assumption~\ref{ass:regularity}(iv) holds at $\beta_0$.
\end{enumerate}
\end{proposition}

\begin{proof}
The proof is provided in Appendix~\ref{app:prop:sparsity}.
\end{proof}

\subsection{Link perturbation specifications}
\label{sec:link-perturbations}

The preceding results highlight that the entry threshold $h'(0^+)$ determines whether a link can receive zero probability, while the curvature of $h$ near zero determines the smoothness of the policy when a link enters or leaves the active set.

Table~\ref{tab:perturbations} collects some facts about two alternative specifications of the link perturbation. Let $m_i:=|\cL(i)|$ denote the number of outgoing links at node $i$, and write $[a]_+:=\max\{a,0\}$.

\begin{table}[ht]
\centering
\caption{Link perturbation specifications satisfying Definition~\ref{def:h}.}
\label{tab:perturbations}
\small
\setlength{\tabcolsep}{10pt}
\begin{tabular}{@{}lccccc@{}}
\toprule
& $h(\xi)$
& $\nabla h^*(s)$
& $h'(0^+)$
& $h''(\xi)$
& $\underline\Omega_i$ \\
\midrule

Entropy
&
$\xi\ln\xi$
&
$\exp(s-1)$
&
$-\infty$
&
$\xi^{-1}$
&
$-\ln m_i$
\\[6pt]

\makecell[l]{$\alpha$-entmax\\[-1pt]$1<\alpha\leq2$}
&
\makecell[c]{
$\displaystyle\frac{\xi^\alpha-\xi}{\alpha(\alpha-1)}$
}
&
\makecell[c]{
$\displaystyle
\left[(\alpha-1)s+\frac{1}{\alpha}\right]_+^{1/(\alpha-1)}$
}
&
\makecell[c]{
$\displaystyle-\frac{1}{\alpha(\alpha-1)}$
}
&
$\xi^{\alpha-2}$
&
\makecell[c]{
$\displaystyle
\frac{m_i^{1-\alpha}-1}{\alpha(\alpha-1)}$
}
\\

\bottomrule
\end{tabular}
\end{table}

The entropy perturbation has $h'(0^+)=-\infty$, so every link is active at every finite utility vector. Its node policy is the softmax, corresponding to the recursive logit model of \citet{fosgerau_link_2013}. 
Since $h''(\xi)=1/\xi$, it also satisfies the curvature condition of Proposition~\ref{prop:sparsity}(i).
 
For $1<\alpha\leq2$, we use the $\alpha$-entmax perturbation
\begin{equation}\label{eq:entmax-h}
h_\alpha(\xi)
=
\frac{\xi^\alpha-\xi}{\alpha(\alpha-1)},
\end{equation}
following the normalization of \citet{peters_sparse_2019}. Its recovery formula is
\begin{equation}\label{eq:entmax-recovery}
x_{(i,j)}^*
=
\left[
(\alpha-1)\bigl(U_{(i,j)}-\lambda_i^*\bigr)
+\frac1\alpha
\right]_+^{1/(\alpha-1)}.
\end{equation}
Hence a link is active if and only if
\[
U_{(i,j)}-\lambda_i^*
>
-\frac{1}{\alpha(\alpha-1)},
\]
so every $\alpha>1$ permits endogenous sparsity.
Since $h_\alpha''(\xi)=\xi^{\alpha-2}$ and $\inf_{0<\xi\leq1}h_\alpha''(\xi)=1$,
Proposition~\ref{prop:sparsity}(i) gives a Lipschitz policy for all
$1<\alpha\leq2$. Further, for $1<\alpha<2$, $h_\alpha''(\xi)\to\infty$ as
$\xi\downarrow0$, so the smooth-paste condition~\eqref{eq:smooth-paste}
holds and links enter the active set with zero slope.

As $\alpha\downarrow1$, $h_\alpha$ converges to the entropy perturbation.
At $\alpha=2$, $h_2(\xi)=\tfrac12\xi^2-\tfrac12\xi$,
which yields the quadratic sparsemax policy~\citep{martins2016softmaxsparsemaxsparsemodel}.
The policy remains Lipschitz at $\alpha=2$, but has a kink at the entry
threshold.

%==========================================================================

\section{Simulation experiments}
\label{sec:example}

We use simulation experiments to illustrate the behavior of M-PURC and to examine the finite-sample and computational properties of the Fenchel--Young estimator. We first illustrate predicted link flows and the activation boundary under alternative perturbations. We then study the finite-sample behavior of the estimator under entropy, $\alpha$-entmax $\alpha=1.5$, and the quadratic specification. Finally, we compare the Newton-type algorithm with projected gradient, and examine computational scalability. 

%paragraph{Network and attributes.}

\begin{figure}[H]
\centering
\includegraphics[width=0.55\linewidth]{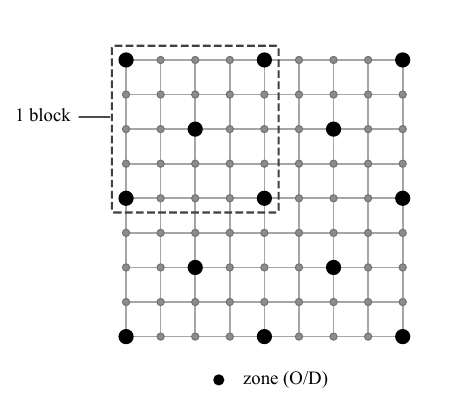}
\caption{Grid and zone layout for $k=2$.}
\label{fig:network-design}
\end{figure}

All experiments use the same family of bidirectional grid networks. As illustrated in Figure~\ref{fig:network-design}, the network is constructed from a $k\times k$ array of square blocks, each containing a $4\times4$ grid of unit cells. Thus there are $n=4k+1$ nodes along each side. Zones are located at block corners and centers, giving $(k+1)^2+k^2$ zones. Each zone serves as both an origin and a destination, and demand is distributed equally across all ordered pairs of distinct zones. Our baseline network uses $k=7$, and hence contains 841 nodes, 3,248 directed links, and 113 zones. All horizontal and vertical connections are available in both directions, so the network contains cycles. The physical length of every link is normalized to one.

Each link has three observed attributes. We draw them independently from the same unit-mean log-normal distribution,
\[
z_{r,(i,j)}
=
\exp(\varepsilon_{r,(i,j)}),
\qquad
\varepsilon_{r,(i,j)}
\sim
N(-\sigma^2/2,\sigma^2),
\qquad
\sigma=0.5,
\quad r=1,2,3.
\]
The attribute draws are fixed across sample sizes, Monte Carlo replications, and perturbation specifications. Link utilities are
\[
v_{(i,j)}=\beta^\top z_{(i,j)},
\]
with true parameter
\[
\beta_0=(-1,-1,-1)^\top.
\]
The three attributes are drawn from one distribution with the same coefficient, so their relative scales are compatible.
At $\beta_0$, all link utilities are negative. For each perturbation considered below, the resulting utility vector satisfies Assumption~\ref{ass:dominant}.

%\paragraph{Perturbations.}
\medskip

For the node perturbations, we use the two specifications of Table~\ref{tab:perturbations}: the entropy $h(\xi)=\xi\ln\xi$, and the $\alpha$-entmax perturbation of Section~\ref{sec:link-perturbations},
\begin{equation}\label{eq:sim-entmax}
h_\alpha(\xi)
=
\frac{\xi^\alpha-\xi}{\alpha(\alpha-1)},
\qquad
\alpha\in\{1.5,2\},
\end{equation}
whose entry threshold is $h'(0^+)=-1/(\alpha(\alpha-1))$ and whose recovery formula is~\eqref{eq:entmax-recovery}. The case $\alpha=2$ is the quadratic specification.

The entropy and $\alpha$-entmax specifications satisfy the regularity conditions developed in Section~\ref{sec:policy-regularity}. Entropy has full support, whereas the $\alpha$-entmax specifications admit corner solutions. For $\alpha=1.5$, the smooth-paste condition in Eq.~\eqref{eq:smooth-paste} holds; for $\alpha=2$, the node policy is the quadratic sparsemax specification.

%\paragraph{Simulated trips.}

\medskip

To simulate trips, we solve the Bellman equation at $\beta_0$ and recover the destination-specific node policy for each destination. A simulated trip is generated by drawing an origin--destination pair from the demand distribution defined above, starting at its origin, and successively drawing outgoing links from the corresponding policy until the destination is reached.

Because the grid is bidirectional, a realized trip need not be a simple path. We therefore record $\tilde y_n$ as a vector of link traversal counts as discussed in Section~\ref{sec:asymptotic}. For estimation, trips with the same destination are aggregated into the observed link flow $y_d^{\mathrm{obs}}$ and demand vector $q_d$. The individual traversal counts are retained to construct the sandwich variance estimator.

\subsection{Predicted link flows}
\label{sec:example-forward}

\begin{figure}[H]
    \centering

    \begin{subfigure}{0.48\linewidth}
        \centering
        \includegraphics[width=\linewidth]{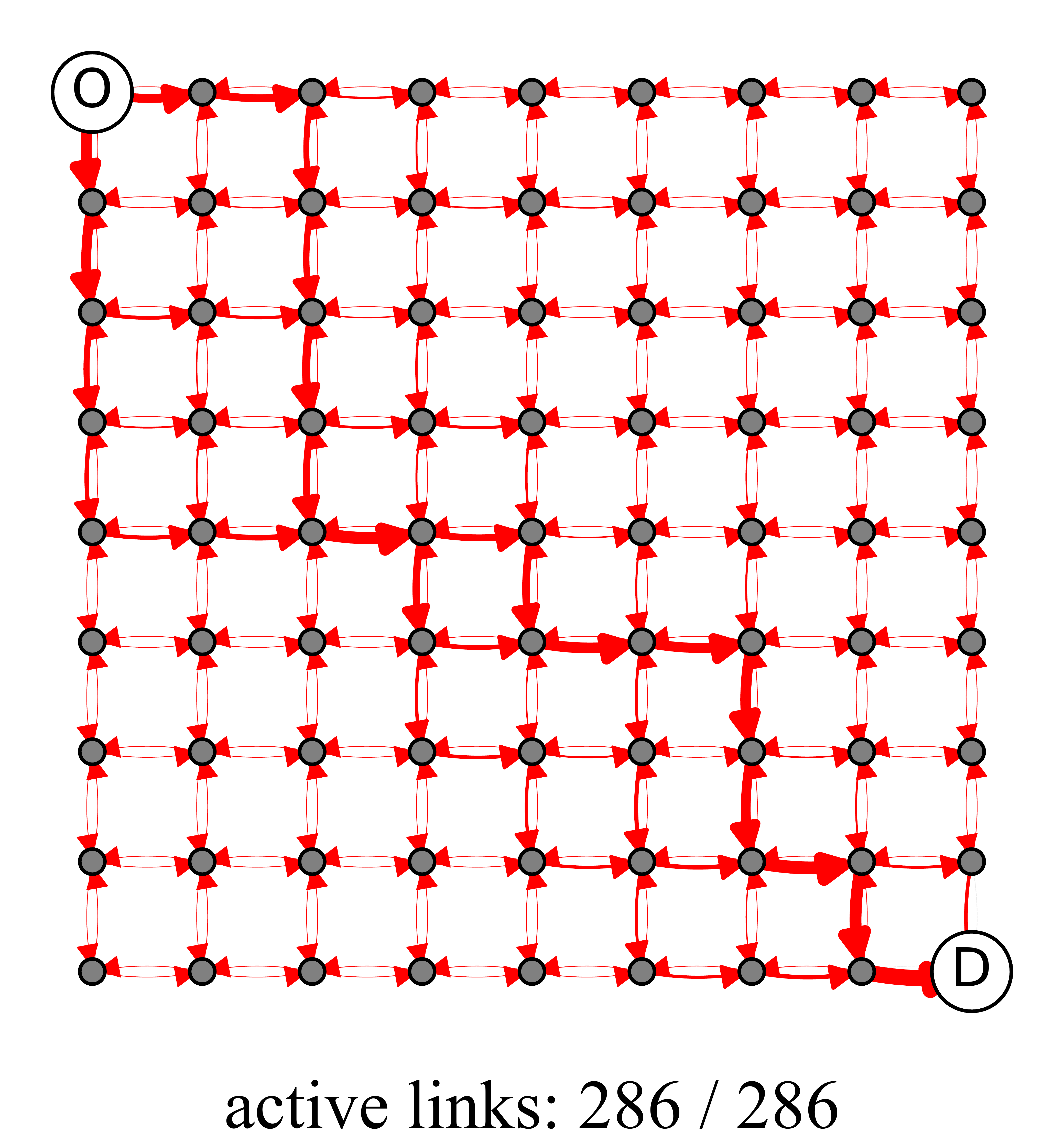}
        \caption{Entropy M-PURC}
        \label{fig:forward-entropy}
    \end{subfigure}\hfill
    \begin{subfigure}{0.48\linewidth}
        \centering
        \includegraphics[width=\linewidth]{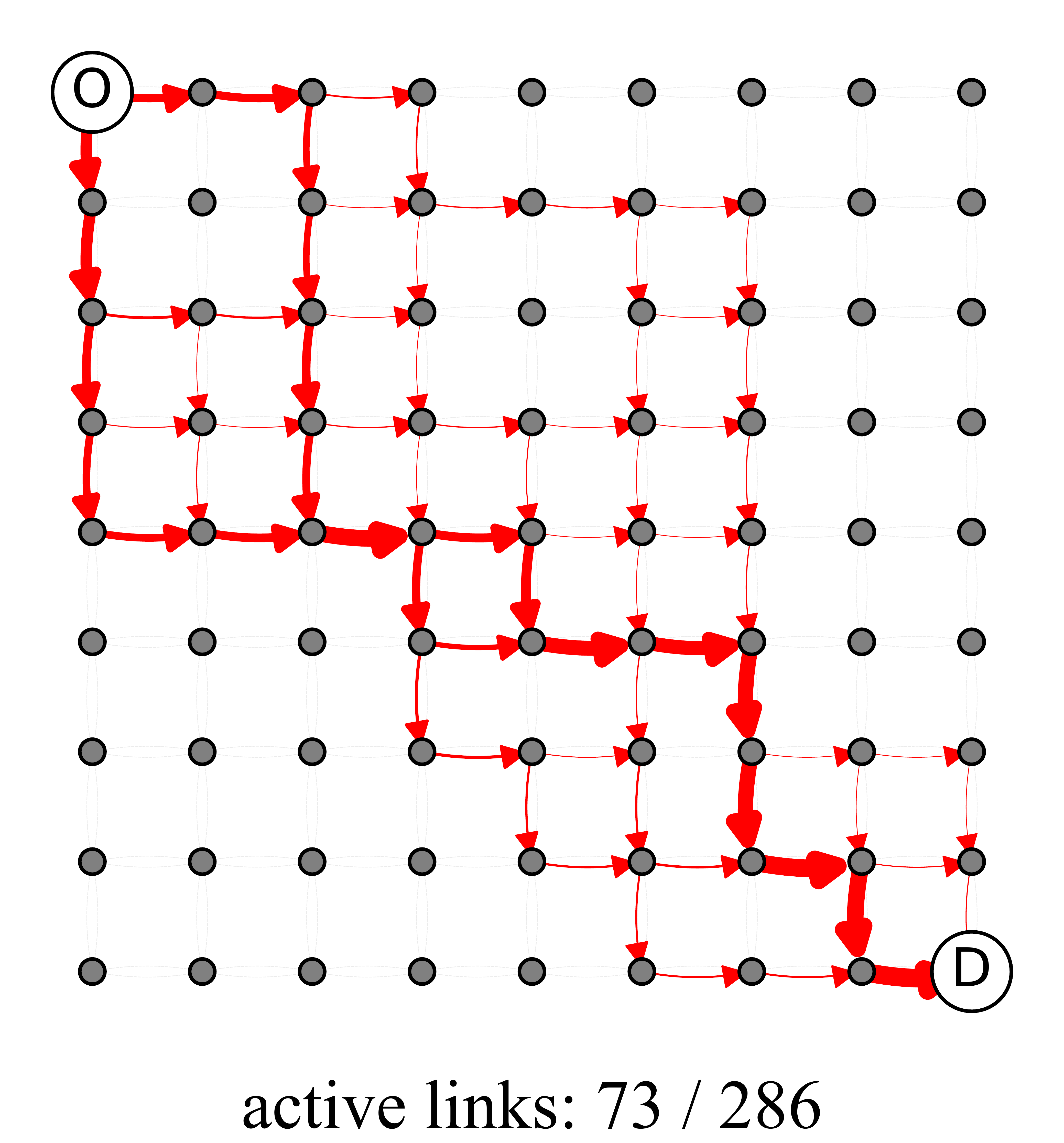}
        \caption{$\alpha$-entmax M-PURC, $\alpha=1.5$}
        \label{fig:forward-entmax15}
    \end{subfigure}

    \vspace{0.5em}

    \begin{subfigure}{0.48\linewidth}
        \centering
        \includegraphics[width=\linewidth]{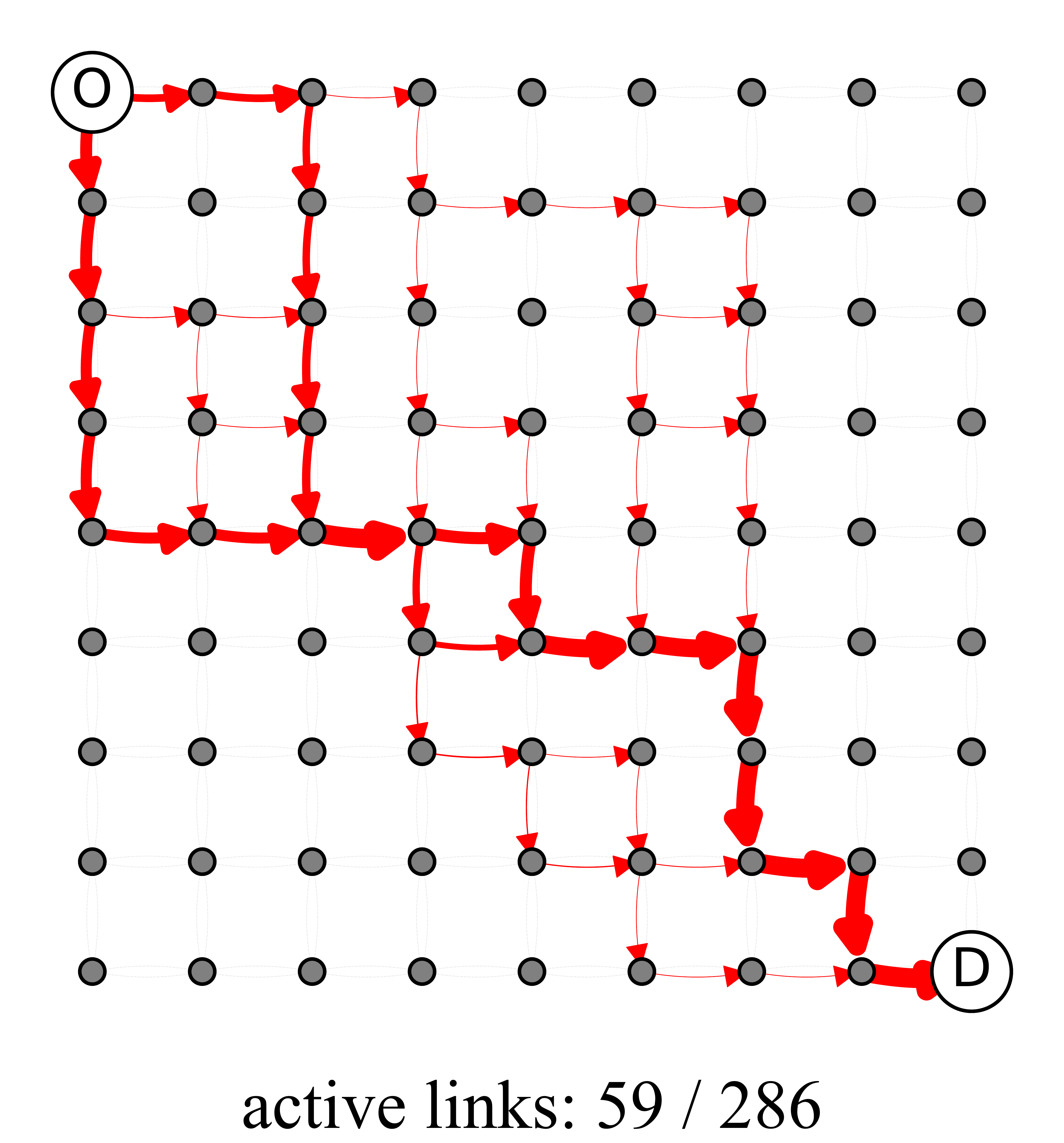}
        \caption{Quadratic M-PURC, $\alpha=2$}
        \label{fig:forward-quadratic}
    \end{subfigure}\hfill
    \begin{subfigure}{0.48\linewidth}
        \centering
        \includegraphics[width=\linewidth]{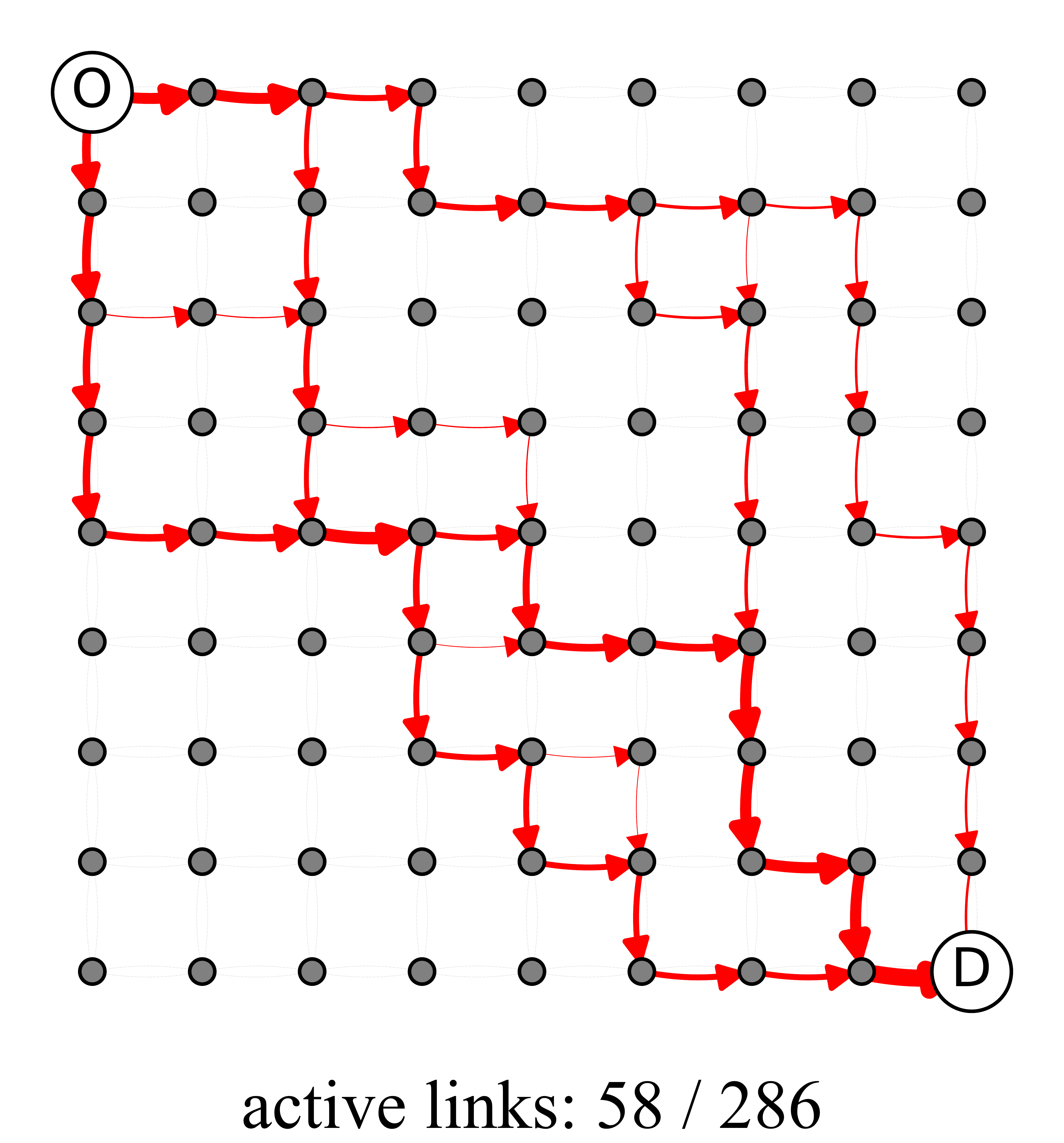}
        \caption{Static quadratic PURC, $\alpha=2$}
        \label{fig:forward-purc}
    \end{subfigure}

    \caption{Predicted link flows under M-PURC and static PURC.}
    \label{fig:forward-compare}
\end{figure}

We first examine how the perturbation structure affects predicted network
flows. We use the $k=2$ network shown in Figure~\ref{fig:network-design},
with the upper-left zone as the origin and the lower-right zone as the
destination. Figure~\ref{fig:forward-compare} compares entropy,
$\alpha$-entmax with $\alpha=1.5$, and quadratic ($\alpha=2$) M-PURC.
All specifications use the same network, link attributes, origin--destination
pair, and parameter vector $\beta_0$.

To distinguish the Markov construction from sparsity itself, we also report
static quadratic PURC~\citep{fosgerau_perturbed_2022, fosgerau_estimating_2026},
using the same link perturbation as quadratic M-PURC,
\[
h_2(\xi)=\frac12(\xi^2-\xi).
\]
The static PURC perturbation is therefore
\[
F_2(y)
=
\sum_{(i,j)\in\cL} h_2(y_{(i,j)})
=
\frac12
\sum_{(i,j)\in\cL}
\left(y_{(i,j)}^2-y_{(i,j)}\right).
\]
In contrast, substituting the same $h_2$ into the generalized entropy
\eqref{eq:entropy} gives the M-PURC perturbation
\[
\widetilde H_2(y)
=
\frac12
\sum_{i\neq d}
\left(
\frac{\sum_{j\in\cL(i)}y_{(i,j)}^2}{\mu_i}
-\mu_i
\right),
\qquad
\mu_i=\sum_{j\in\cL(i)}y_{(i,j)},
\]
with the perspective convention at $\mu_i=0$. Thus the M-PURC perturbation acts on conditional next-link probabilities
and is weighted by node visitation, while PURC acts on absolute link flows.

With the corner destination made absorbing, 286 of the 288 directed links remain available. Of these 286 links, entropy
assigns positive flow to all 286, compared with 73 under $\alpha=1.5$,
59 under quadratic M-PURC, and 58 under quadratic PURC. 

For M-PURC, the support of the node policy can be larger than the support of the resulting flow. The policy supports contain 286, 120, and 103 links under entropy, $\alpha=1.5$, and $\alpha=2$, respectively, compared with flow supports of 286, 73, and 59 links. The policy is common to all origins sharing the destination, whereas the flow depends on the origin: a link that is active in the policy carries no flow when the sparse policy at upstream nodes leaves its tail node unvisited.

\subsection{Finite-sample properties of the Fenchel--Young estimator}
\label{sec:example-mc}

We next examine the finite-sample properties of the Fenchel--Young
estimator. For each of the entropy, $\alpha$-entmax with $\alpha=1.5$,
and quadratic ($\alpha=2$) specifications, and each sample size
\[
N\in
\{200,500,1{,}000,5{,}000,10{,}000,25{,}000,50{,}000\},
\]
we generate $R=500$ independent samples. All other elements of the
simulation design are held fixed across replications. We estimate
$\beta$ using Algorithm~\ref{alg:prox-newton}, including the polishing
phase described in Section~\ref{sec:algorithm}. 

For coefficient $r$, we report
\[
\mathrm{Bias}_r(N)
=
\frac{1}{R}\sum_{s=1}^R
(\hat\beta_{r,s}-\beta_{0r}),
\qquad
\mathrm{RMSE}_r(N)
=
\left[
\frac{1}{R}\sum_{s=1}^R
(\hat\beta_{r,s}-\beta_{0r})^2
\right]^{1/2},
\]
together with $\sqrt{N}\,\mathrm{RMSE}_r(N)$. For inference, we compare
the Monte Carlo standard deviation of $\hat\beta_r$ with the average
sandwich standard error from Theorem~\ref{thm:asymptotic} and report the
empirical coverage of nominal $95\%$ Wald intervals.

\begin{table}[ht]
\centering
\caption{Finite-sample parameter recovery\\(over 500 replications).}
\label{tab:mc-recovery}
\small
\setlength{\tabcolsep}{4.5pt}
\begin{tabular}{r rrr rrr rrr}
\toprule
 & \multicolumn{3}{c}{Bias} & \multicolumn{3}{c}{RMSE} & \multicolumn{3}{c}{$\sqrt{N}\,$RMSE} \\
\cmidrule(lr){2-4}\cmidrule(lr){5-7}\cmidrule(lr){8-10}
$N$ & $\beta_1$ & $\beta_2$ & $\beta_3$ & $\beta_1$ & $\beta_2$ & $\beta_3$ & $\beta_1$ & $\beta_2$ & $\beta_3$ \\
\midrule
\multicolumn{10}{l}{\textit{Entropy}} \\
$200$ & $\phantom{-}0.0001$ & $-0.0004$ & $\phantom{-}0.0027$ & $0.0388$ & $0.0396$ & $0.0406$ & $0.549$ & $0.560$ & $0.574$ \\
$500$ & $-0.0011$ & $-0.0003$ & $-0.0025$ & $0.0251$ & $0.0265$ & $0.0262$ & $0.562$ & $0.593$ & $0.585$ \\
$1{,}000$ & $-0.0001$ & $-0.0004$ & $-0.0001$ & $0.0182$ & $0.0175$ & $0.0182$ & $0.575$ & $0.553$ & $0.577$ \\
$5{,}000$ & $-0.0002$ & $\phantom{-}0.0000$ & $\phantom{-}0.0001$ & $0.0079$ & $0.0076$ & $0.0085$ & $0.560$ & $0.538$ & $0.600$ \\
$10{,}000$ & $-0.0001$ & $\phantom{-}0.0001$ & $\phantom{-}0.0004$ & $0.0055$ & $0.0058$ & $0.0057$ & $0.554$ & $0.576$ & $0.571$ \\
$25{,}000$ & $\phantom{-}0.0002$ & $\phantom{-}0.0001$ & $\phantom{-}0.0000$ & $0.0037$ & $0.0035$ & $0.0035$ & $0.592$ & $0.558$ & $0.552$ \\
$50{,}000$ & $\phantom{-}0.0001$ & $-0.0001$ & $\phantom{-}0.0000$ & $0.0024$ & $0.0026$ & $0.0025$ & $0.534$ & $0.577$ & $0.558$ \\
\addlinespace[0.5em]\multicolumn{10}{l}{\textit{$\alpha$-entmax $\alpha=1.5$}} \\
$200$ & $-0.0041$ & $-0.0037$ & $-0.0041$ & $0.0376$ & $0.0369$ & $0.0397$ & $0.532$ & $0.522$ & $0.562$ \\
$500$ & $-0.0009$ & $-0.0019$ & $-0.0004$ & $0.0242$ & $0.0246$ & $0.0241$ & $0.540$ & $0.549$ & $0.540$ \\
$1{,}000$ & $-0.0010$ & $-0.0008$ & $\phantom{-}0.0000$ & $0.0174$ & $0.0172$ & $0.0178$ & $0.549$ & $0.544$ & $0.564$ \\
$5{,}000$ & $-0.0001$ & $\phantom{-}0.0001$ & $\phantom{-}0.0003$ & $0.0075$ & $0.0074$ & $0.0080$ & $0.534$ & $0.522$ & $0.565$ \\
$10{,}000$ & $-0.0002$ & $-0.0001$ & $-0.0005$ & $0.0052$ & $0.0056$ & $0.0056$ & $0.519$ & $0.559$ & $0.558$ \\
$25{,}000$ & $-0.0001$ & $-0.0001$ & $\phantom{-}0.0001$ & $0.0034$ & $0.0035$ & $0.0034$ & $0.535$ & $0.555$ & $0.530$ \\
$50{,}000$ & $-0.0001$ & $-0.0001$ & $\phantom{-}0.0000$ & $0.0024$ & $0.0023$ & $0.0025$ & $0.541$ & $0.516$ & $0.561$ \\
\addlinespace[0.5em]\multicolumn{10}{l}{\textit{Quadratic $\alpha=2$}} \\
$200$ & $-0.0026$ & $-0.0013$ & $-0.0035$ & $0.0397$ & $0.0409$ & $0.0414$ & $0.561$ & $0.578$ & $0.585$ \\
$500$ & $-0.0021$ & $-0.0021$ & $-0.0011$ & $0.0248$ & $0.0259$ & $0.0256$ & $0.555$ & $0.578$ & $0.573$ \\
$1{,}000$ & $-0.0003$ & $\phantom{-}0.0007$ & $\phantom{-}0.0005$ & $0.0176$ & $0.0177$ & $0.0173$ & $0.558$ & $0.561$ & $0.546$ \\
$5{,}000$ & $-0.0003$ & $-0.0005$ & $-0.0005$ & $0.0081$ & $0.0082$ & $0.0082$ & $0.570$ & $0.581$ & $0.580$ \\
$10{,}000$ & $\phantom{-}0.0000$ & $-0.0002$ & $-0.0001$ & $0.0052$ & $0.0052$ & $0.0055$ & $0.521$ & $0.518$ & $0.551$ \\
$25{,}000$ & $\phantom{-}0.0001$ & $\phantom{-}0.0001$ & $\phantom{-}0.0001$ & $0.0034$ & $0.0037$ & $0.0036$ & $0.544$ & $0.586$ & $0.575$ \\
$50{,}000$ & $-0.0001$ & $\phantom{-}0.0000$ & $-0.0001$ & $0.0025$ & $0.0026$ & $0.0027$ & $0.570$ & $0.581$ & $0.605$ \\
\bottomrule
\end{tabular}
\end{table} 

\begin{table}[ht]
\centering
\caption{Estimated standard errors and confidence-interval coverage.}
\label{tab:mc-inference}
\small
\setlength{\tabcolsep}{6.5pt}
\begin{tabular}{r rrr rrr rrr}
\toprule
 & \multicolumn{3}{c}{Monte Carlo SD} & \multicolumn{3}{c}{Mean SE} & \multicolumn{3}{c}{Coverage (\%)} \\
\cmidrule(lr){2-4}\cmidrule(lr){5-7}\cmidrule(lr){8-10}
$N$ & $\beta_1$ & $\beta_2$ & $\beta_3$ & $\beta_1$ & $\beta_2$ & $\beta_3$ & $\beta_1$ & $\beta_2$ & $\beta_3$ \\
\midrule
\multicolumn{10}{l}{\textit{Entropy}} \\
$500$ & $0.0251$ & $0.0265$ & $0.0261$ & $0.0253$ & $0.0256$ & $0.0255$ & $95.8$ & $94.6$ & $94.0$ \\
$5{,}000$ & $0.0079$ & $0.0076$ & $0.0085$ & $0.0080$ & $0.0081$ & $0.0081$ & $95.6$ & $96.0$ & $94.0$ \\
$50{,}000$ & $0.0024$ & $0.0026$ & $0.0025$ & $0.0025$ & $0.0026$ & $0.0025$ & $96.4$ & $96.0$ & $96.0$ \\
\addlinespace[0.5em]\multicolumn{10}{l}{\textit{$\alpha$-entmax $\alpha=1.5$}} \\
$500$ & $0.0242$ & $0.0245$ & $0.0242$ & $0.0237$ & $0.0242$ & $0.0244$ & $94.4$ & $95.0$ & $95.0$ \\
$5{,}000$ & $0.0076$ & $0.0074$ & $0.0080$ & $0.0075$ & $0.0077$ & $0.0077$ & $94.0$ & $95.6$ & $94.6$ \\
$50{,}000$ & $0.0024$ & $0.0023$ & $0.0025$ & $0.0024$ & $0.0024$ & $0.0024$ & $94.8$ & $96.4$ & $93.8$ \\
\addlinespace[0.5em]\multicolumn{10}{l}{\textit{Quadratic $\alpha=2$}} \\
$500$ & $0.0248$ & $0.0258$ & $0.0256$ & $0.0246$ & $0.0250$ & $0.0257$ & $94.2$ & $95.6$ & $95.6$ \\
$5{,}000$ & $0.0081$ & $0.0082$ & $0.0082$ & $0.0077$ & $0.0079$ & $0.0081$ & $94.6$ & $93.4$ & $95.2$ \\
$50{,}000$ & $0.0025$ & $0.0026$ & $0.0027$ & $0.0024$ & $0.0025$ & $0.0026$ & $93.8$ & $94.0$ & $92.0$ \\
\bottomrule
\end{tabular}
\end{table} 

Tables~\ref{tab:mc-recovery}--\ref{tab:mc-inference} show little
finite-sample bias under any of the three perturbations. The largest
absolute bias across coefficients and specifications decreases from
$4.1\times10^{-3}$ at $N=200$ to $1.3\times10^{-4}$ at $N=50{,}000$.
From $N=1{,}000$ onward, $\sqrt{N}\,\mathrm{RMSE}$ is approximately
stable. The fitted log--log slopes of RMSE against $N$ range from
$-0.507$ to $-0.496$ across the nine coefficient--specification
combinations, consistent with the $N^{-1/2}$ rate in
Theorem~\ref{thm:asymptotic}.

The sandwich variance estimator also closely reproduces the Monte Carlo
variation. Across the 63 combinations of Monte Carlo runs, the ratio of the average estimated standard error to the
Monte Carlo standard deviation ranges from $0.945$ to $1.075$, with mean
$0.997$. The corresponding coverage rates range from $92.0\%$ to
$96.8\%$, with mean $95.0\%$. These results are similar across the
full-support entropy model and the two specifications admitting corner
solutions. All $10{,}500$ estimations converged, and none produced a
singular bread matrix, satisfying the conditions of the asymptotic theory.

\subsection{Optimization algorithm}
\label{sec:example-algorithm}

We next compare three choices of the model matrix $Q_t$ in
Algorithm~\ref{alg:prox-newton}. We use \eqref{eq:prox-model} throughout
and take $Q_t=I$ for projected gradient, the BFGS approximation in
\eqref{eq:bfgs-update}, and $Q_t=G_t+\underline b I$ for generalized Newton, where
$G_t\in\partial\nabla J(\beta^{(t)})$. Thus the three methods differ only in
the model matrix while all other algorithm parameters remain the same. 

We use the quadratic M-PURC specification ($\alpha=2$) on the baseline network with $N=50{,}000$, $D=113$, and
$p=3$, and repeat over 20 independently generated samples. For each
sample, the three methods use the same simulated data and starting value.
The line-search stage targets a natural residual of $10^{-6}$ and is followed
by the common generalized-Newton polishing phase of
Section~\ref{sec:algorithm}, with target $10^{-11}$. We count all
destination-level Bellman solves, including those required by rejected
line-search trials.

\begin{table}[ht]
\centering
\caption{Optimization algorithm benchmark.\\ (Medians over twenty simulated samples, interquartile ranges in parentheses).}
\label{tab:algorithm-benchmark}
\small
\setlength{\tabcolsep}{4.5pt}
\begin{tabular}{lccc}
\toprule
Model matrix  & Projected gradient & BFGS & Generalized Newton \\
\midrule
\multicolumn{4}{l}{\textit{First stage: line search}} \\
\quad Wall clock [s] & 2.14 (0.563) & 0.146 (0.00559) & 0.0695 (0.00375) \\
\quad Outer iterations & 33 (8) & 12 (0) & 6 (0) \\
\quad Objective evals. & 514 (127) & 36 (0) & 12 (0) \\
\quad Bellman solves & 58{,}026 (14{,}379) & 3{,}955 (28) & 1{,}808 (0) \\
\quad $r$ at hand-over [$10^{-7}$] & 6.2 (1.6) & 3.3 (4.0) & 2.7 (2.5) \\
\multicolumn{4}{l}{\textit{Common polishing phase}} \\
\quad Steps & 1 (0) & 1 (0) & 1 (0) \\
\quad Bellman solves & 226 (0) & 226 (0) & 226 (0) \\
\quad Wall clock [ms] & 9.36 (0.959) & 9.17 (0.585) & 8.83 (0.575) \\
\quad $r(\hat\beta)$ [$10^{-14}$] & 10 (9.8) & 5.9 (3.9) & 5.5 (2.3) \\
\multicolumn{4}{l}{\textit{Total}} \\
\quad Wall clock [s] & 2.15 (0.552) & 0.155 (0.00605) & 0.0779 (0.00413) \\
\quad Bellman solves & 58{,}252 (14{,}379) & 4{,}181 (28) & 2{,}034 (0) \\
\bottomrule
\end{tabular}
\end{table}

\begin{figure}[ht]
\centering
\includegraphics[width=0.88\linewidth]{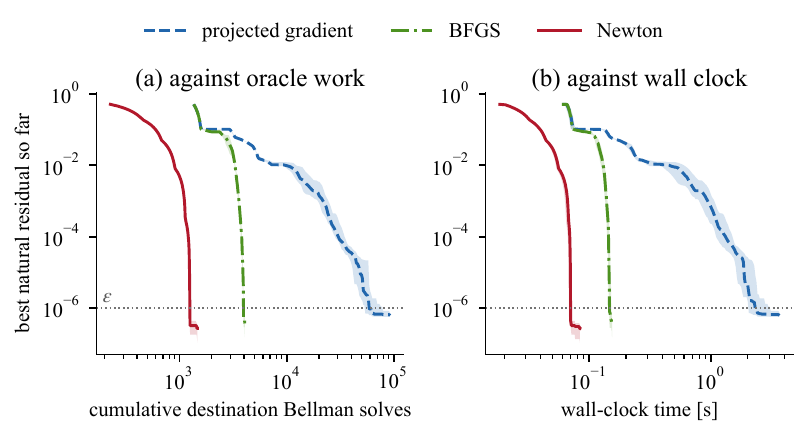}
\caption{Convergence of the three choices of $Q_t$.}
\label{fig:algorithm-convergence}
\end{figure}

The three methods yield parameter estimates that agree within
$1.1\times10^{-11}$. Their computational costs differ substantially.
Generalized Newton requires a median of $2{,}034$ Bellman solves and
$0.078$ seconds, compared with $4{,}181$ solves and $0.155$ seconds for
BFGS and $58{,}252$ solves and $2.15$ seconds for projected gradient.
Generalized Newton therefore uses about half as many Bellman solves and
half as much time as BFGS, while projected gradient is substantially more
expensive than either second-order method. Figure~\ref{fig:algorithm-convergence}
shows the same ordering over the course of the optimization.

The common polishing phase produces final natural residuals of the same order
under all three choices of $Q_t$. The line-search stage reaches residuals
of order $10^{-7}$, and one generalized-Newton polishing step typically
reduces them to order $10^{-14}$. The polishing cost is small relative to
the preceding optimization, requiring 226 Bellman solves and about nine
milliseconds at the median. All 60 estimations converge.

%========================================================================== 
\subsection{Computational scalability}
\label{sec:example-scaling}

We finally examine computational scalability with respect to network size,
parameter dimension, the number of destinations, and the number of
observations. The quadratic M-PURC specification ($\alpha=2$) is used
throughout. 

%\paragraph{Network and parameter dimensions.}

We first compare BFGS and generalized Newton as the dimensions of the
estimation problem increase. Generalized Newton uses a current generalized
Hessian, whereas BFGS updates its model matrix from successive gradients.
The former can require fewer outer iterations but is more costly per
iteration. Within each replication, the two methods use the same data,
starting value, and algorithm parameters. 

For the network-size experiment, we vary
\[
k\in\{2,3,4,5,7,10,15,20,25\},
\]
corresponding to grids with 288 to 40,400 directed links. We hold $p=3$,
$D=10$, and $N=50{,}000$ fixed. At each network size and replication, the
ten destinations are sampled uniformly without replacement from the
available zones and are common to the two methods. 

For the parameter-dimension experiment, we use the baseline $k=7$ network
with $D=113$ and $N=50{,}000$ and vary
\[
p\in\{3,5,8,10,15,20\}.
\]
Additional link attributes are drawn independently from the same
distribution as the baseline attributes and are nested across values of
$p$. Their true coefficients are zero, so that
\[
\beta_0^{(p)}
=
(\beta_{01},\beta_{02},\beta_{03},0,\ldots,0)^\top
\]
and the true link-utility vector is unchanged as $p$ increases. Within each
replication, the same simulated sample is used for all values of $p$. 

We use 50 replications at each design point. We report total estimation
time, outer iterations, destination-level Bellman solves, time spent
constructing or updating the model matrix, and peak memory use. Total
estimation time includes the common polishing phase.

We next use the baseline $k=7$ network with $p=3$ and vary the number of destinations
\[
D\in\{1,2,5,10,20,30,50,75,100,113\}.
\]
For each of 50 replications, we draw a random permutation of the 113 zones
and use the first $D$ elements as destinations. At the fixed parameter
vector $\beta_0$, we measure the time required for one complete Bellman-oracle evaluation. The oracle is timed with both one and eight
threads. The single-threaded experiment isolates scaling with $D$, while
the eight-threaded experiment also reflects parallel solution across
destinations.

Finally, we use the baseline network with $D=113$ and $p=3$ and vary the number of observations
\[
N\in
\{1{,}000,2{,}000,5{,}000,10{,}000,25{,}000,
50{,}000,100{,}000,250{,}000,500{,}000,1{,}000{,}000\}.
\]
For each of 50 replications, we generate a sample of $1{,}000{,}000$
observations and use nested subsamples for the smaller values of $N$. To keep the number of destinations exactly equal to 113, the destinations
of the first 113 observations form a random permutation of the zones; the remaining destinations are drawn according to the baseline sampling
scheme. BFGS and generalized Newton use the same sample at each value of
$N$.

The observations enter estimation through the destination-specific
aggregates $(q_d,y_d^{\mathrm{obs}})$. Once these aggregates have been
formed, increasing $N$ while holding $D$ fixed changes their values but
does not increase either the number or the dimension of the Bellman
problems. We report total estimation time and destination-level Bellman
solves.

\begin{figure}[H]
\centering
\includegraphics[width=0.90\linewidth]{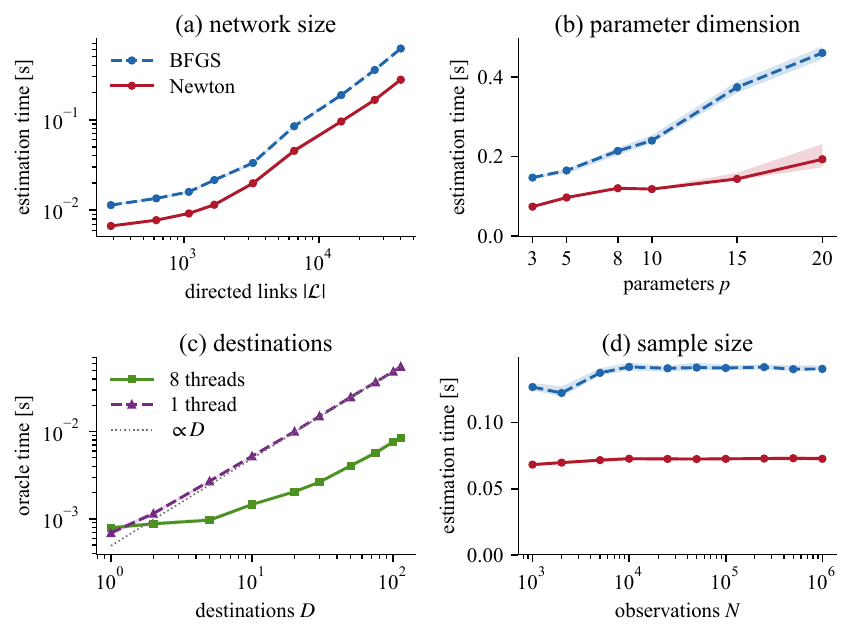}
\caption{Computational scalability of M-PURC estimation.}
\label{fig:scalability}
\end{figure}

As shown in Figure~\ref{fig:scalability}(a), as network size increases, estimation time rises smoothly for both methods. Generalized Newton is faster throughout the range from 288 to 40,400 directed links, and the gap does not narrow on the larger networks. At $k=25$, median estimation time is 278 milliseconds under generalized Newton and 616 milliseconds under BFGS. Iteration counts
change little with network size, indicating that the increase in computation
primarily reflects the greater cost of solving larger network problems. Detailed iteration counts, Bellman solves, model-matrix times, and memory use are reported in Appendix~\ref{app:scaling-details}.

Increasing the parameter dimension produces a different pattern in
Figure~\ref{fig:scalability}(b). Computation rises under both methods, but
more rapidly under BFGS. Generalized Newton remains faster throughout
$p\leq20$; at $p=20$, median estimation times are 193 and 460 milliseconds
under generalized Newton and BFGS, respectively. The generalized-Newton iteration count remains nearly constant, whereas the BFGS count increases
with $p$. Additional comparisons of Bellman solves and generalized-Hessian costs are given in Appendix~\ref{app:scaling-details}.

The dependence on the number of destinations is shown in
Figure~\ref{fig:scalability}(c). With a single thread, Bellman-oracle time is approximately proportional to $D$ once fixed overhead becomes small. With
eight threads, the increase in elapsed time is substantially smaller because destination-specific Bellman problems are solved in parallel. This pattern
reflects the computational benefits of the Markov decomposition: one Bellman problem is required for each
distinct destination and serves all origins sharing that destination. 

By contrast, estimation time is essentially flat when the number of
observations increases while $D=113$ is held fixed
(Figure~\ref{fig:scalability}(d)). Increasing $N$ from $1{,}000$ to
$1{,}000{,}000$ produces little change in computation under either BFGS or generalized Newton. Once the destination-specific aggregates
$(q_d,y_d^{\mathrm{obs}})$ have been formed, additional observations change
their values but neither the number nor the dimension of the Bellman
problems entering estimation.

%==========================================================================
\section{Large network example}
\label{sec:large-example}
%==========================================================================

%==========================================================================
%\section{Empirical application}
%\label{sec:large-example}
%==========================================================================

We apply the Fenchel--Young estimator to trip-level route choices observed in the Copenhagen metropolitan area. We estimate M-PURC under three node perturbations, one of which is a recursive logit model with the entropy weighted by link length. We compare the three specifications in terms of their estimates and their held-out predictions.
%The estimator remains fast on a network of realistic size with more than a million observed trips. The sparse specifications predict held-out route choices better than the (nested) recursive logit.

\subsection{Data}

We use the GPS trajectories of \citet{fosgerau_perturbed_2022}: $1{,}337{,}096$ car trips recorded between June and August 2019 and map-matched to a network $\cG$ of $12{,}876$ nodes and $30{,}772$ directed links. Their PURC estimator requires many trips per origin--destination pair. They therefore trimmed every trajectory so that it started and ended at one of 100 common origin and 100 common destination nodes. M-PURC needs no such trimming and can thus use all information. The estimator aggregates observed traversals by destination, and one Bellman solution serves all origins that share a destination (Remark~\ref{rem:multiple-origins}). We therefore use each trajectory in full, which leaves $11{,}918$ distinct destinations in the sample. We ban U-turns, and therefore drop the single trip that makes one. This leaves $N=1{,}337{,}095$ trips with $76.4$ million link traversals. %To ban U-turns, a state records the road link by which a node was entered \citep{fosgerau_link_2013}. This expands the network on which the Bellman equation is solved from $12{,}876$ nodes and $30{,}772$ links to $34{,}166$ states and $71{,}316$ transitions between them. 
For further details on the data and the network and its attributes, see \citet{fosgerau_perturbed_2022}.

\subsection{Model specification}

The utility of road link $(i,j)$ accounts for intersections, length and road-class-specific travel time:
\begin{equation}\label{eq:emp-utility}
  v_{(i,j)}
  = \beta_{\mathrm{int}}\,\mathrm{int}_{(i,j)}
  + \beta_{\mathrm{len}}\,l_{(i,j)}
  + \sum_{c\in\mathcal C}\beta_{c}\, t_{(i,j)}\,\mathbf 1\{c_{(i,j)}=c\},
\end{equation}
where $l_{(i,j)}$ is the length (km) and $t_{(i,j)}$ the travel time (min) of the road link. $c_{(i,j)}$ is its road class. $\mathcal C$ contains the road types of \citet{fosgerau_perturbed_2022} for which separate travel time preferences are distinguished: motorways, ramps, motor traffic roads, other national roads, urban roads, rural roads and smaller roads, where ramps merges the motorway ramps and other ramps of \citet{fosgerau_perturbed_2022}. The intersection indicator $\mathrm{int}_{(i,j)}$ equals one if the road link ends at a node with at least two outgoing links (U-turns excluded), which holds for 82\% of the link-to-link transitions in the network.
%Travel time equals length times pace. The time terms in~\eqref{eq:emp-utility} are therefore the class-specific pace terms of model~C in \citet{fosgerau_perturbed_2022}, which PURC weights by link length, and $\beta_{\mathrm{len}}$ adds a distance-related cost.

The node perturbations are separable as in~\eqref{eq:separable}, and each link perturbation is the $\alpha$-entmax perturbation of Table~\ref{tab:perturbations} scaled by the length of the link, $h_{(i,j)}=l_{(i,j)}h_\alpha$. We estimate the model for $\alpha=1$, $1.5$ and $2$, where $\alpha=1$ denotes the entropy $h_1(\xi)=\xi\ln\xi$, which yields a recursive logit with length-weighted entropy. The three values cover the range of behavior discussed in Section~\ref{sec:separable}:
\begin{itemize}[noitemsep]
  \item $\alpha=1$ gives a length-weighted entropy and hence a weighted recursive logit model with full support: every link has positive probability.
  \item As $\alpha$ increases, the entry threshold $-l_{(i,j)}/(\alpha(\alpha-1))$ rises from $-\infty$, so unattractive links are cut more readily, and the used network becomes sparser.
  \item At $\alpha=1.5$, the smooth-paste condition~\eqref{eq:smooth-paste} holds. %Thus $V^*$ is twice continuously differentiable even when a link sits exactly at its entry threshold (Proposition~\ref{prop:sparsity}).
  \item $\alpha=2$ is sparsemax. It uses a quadratic form of link perturbation as a function of next-link probabilities. 
\end{itemize}

% Length-weighting paragraph taken out (kept here, fully commented, in case we want it back):
%\paragraph{Length weighting.} \citet{fosgerau_perturbed_2022} weight the PURC perturbation by link length so that the model is invariant to splitting links. M-PURC has this invariance without weighting. A node created by splitting a road link has a single outgoing link, which is chosen with probability one at zero perturbation cost because $h_\alpha(1)=0$, while link utilities add along the split link. We nevertheless weight the perturbations by length. Since $\nabla(l h_\alpha)^*(s)=\nabla h_\alpha^*(s/l)$, the recovery formula~\eqref{eq:recovery} becomes
%\[
%  x^*_{(i,j)}=\nabla h_\alpha^*\!\left(\frac{U_{(i,j)}-\lambda_i^*}{l_{(i,j)}}\right).
%\]
%A link's probability, and under $\alpha>1$ its activation, thus depend on its utility shortfall per kilometre rather than in total. Without weighting, a long rural link and a short urban street with the same total shortfall would receive the same probability, although that shortfall is spread over very different distances. The weighted perturbation satisfies Definition~\ref{def:h}. Since $\inf_{0<\xi\le 1}l\,h_\alpha''(\xi)\geq l>0$, the conclusions of Proposition~\ref{prop:sparsity} are unchanged.

\subsection{Estimation results}
We estimate each specification with Algorithm~\ref{alg:prox-newton}, which takes 42--44 minutes per specification; Appendix~\ref{app:emp-computation} gives the computational details. Table~\ref{tab:emp-estimates} reports the estimates. All coefficients are negative and estimated with high precision. While the scale of utility relative to the perturbation is not comparable across different $h$, ratios of coefficients are, and they are very stable across the three specifications. An intersection is equivalent to $0.23$~km of additional distance under all three perturbations, and travelers are indifferent between one minute of travel time on urban roads, which make up 83\% of the network, and $1.35$--$1.38$~km of additional distance. For motor traffic roads, other national roads, rural roads and smaller roads, the time-to-distance ratios agree within 2\%; only for motorways and ramps do they differ, by about 11\% between $\alpha=1$ and $\alpha=2$. The ranking of the road classes is the same in all three specifications, and, as in model~C of \citet{fosgerau_perturbed_2022}, travel time on motorways carries the smallest penalty. Overall, the estimates are behaviorally reasonable and robust to the choice of perturbation. %ToDo: SE by destination
Re-estimating on the five cross-validation training sets described below changes each coefficient by at most 3.6\% of its value (standard deviation across folds; Table~\ref{tab:emp-folds} in Appendix~\ref{app:emp-folds}).

%We also estimate all three specifications without the U-turn ban, on the original network of $12{,}876$ nodes and $30{,}772$ links (Appendix~\ref{app:emp-uturn}). Without the ban, all specifications predict considerably worse, and the recursive logit loses most. The sparse specifications still predict better than the recursive logit. 

\begin{table}[ht]
\centering
\caption{Parameter estimates.\\(Sandwich standard errors in parentheses.)}
\label{tab:emp-estimates}
\small
\setlength{\tabcolsep}{6pt}
\begin{tabular}{lrrr}
\toprule
 & $\alpha=1$ & $\alpha=1.5$ & $\alpha=2$ \\
\midrule
Intersection        & $-0.1284$   & $-0.0629$   & $-0.0386$ \\
                    & $(0.00014)$ & $(0.00007)$ & $(0.00004)$ \\
Length [km]         & $-0.5587$   & $-0.2732$   & $-0.1676$ \\
                    & $(0.00170)$ & $(0.00084)$ & $(0.00053)$ \\
Travel time[min]:&&& \\
\qquad\textit{Motorways} & $-0.5466$ & $-0.2498$ & $-0.1466$ \\
                    & $(0.00282)$ & $(0.00139)$ & $(0.00087)$ \\
\qquad\textit{Ramps} & $-1.7803$ & $-0.9334$ & $-0.5915$ \\
                    & $(0.00184)$ & $(0.00089)$ & $(0.00054)$ \\
\qquad\textit{Motor traffic roads} & $-0.9420$ & $-0.4672$ & $-0.2866$ \\
                    & $(0.00236)$ & $(0.00112)$ & $(0.00075)$ \\
\qquad\textit{Other national roads} & $-0.6815$ & $-0.3296$ & $-0.2016$ \\
                    & $(0.00166)$ & $(0.00081)$ & $(0.00049)$ \\
\qquad\textit{Urban roads} & $-0.7563$ & $-0.3751$ & $-0.2306$ \\
                    & $(0.00119)$ & $(0.00059)$ & $(0.00037)$ \\
\qquad\textit{Rural roads} & $-1.0345$ & $-0.5101$ & $-0.3118$ \\
                    & $(0.00162)$ & $(0.00079)$ & $(0.00050)$ \\
\qquad\textit{Smaller roads} & $-1.4885$ & $-0.7362$ & $-0.4500$ \\
                    & $(0.00346)$ & $(0.00167)$ & $(0.00098)$ \\
\midrule
Trips $N$           & \multicolumn{3}{c}{$1{,}337{,}095$} \\
Destinations        & \multicolumn{3}{c}{$11{,}918$} \\
Outer iterations    & 10 & 10 & 10 \\
Estimation time [min] & 42.2 & 42.9 & 44.3 \\
\bottomrule
\end{tabular}

\smallskip
\begin{minipage}{0.92\linewidth}\footnotesize
$\alpha=1$ is the length-weighted (nested) recursive logit. Standard errors treat trips as independent. %For $\alpha=2$, one node at one destination lies within numerical tolerance of an entry threshold (margin $3.6\times10^{-10}$). %Assumption~\ref{ass:regularity}(iv) is therefore not numerically certified there, and the bread matrix uses a generalized Hessian at that node. Estimation time is the minimum over three repetitions.
\end{minipage}
\end{table}

\subsection{Prediction quality}

The likelihood is undefined for the sparse specifications whenever an observed traversal falls outside the active set (Section~\ref{sec:fy-loss}). We therefore compare predictions using measures that remain finite at zero probability. For a held-out trip $n$, let $\hat y_n=y^*_{d_n}(e_{o_n},\hat\beta)$ be the predicted expected link counts. We report four measures:
\begin{itemize}[noitemsep]
  \item The \emph{link Brier score} $\|\tilde y_n-\hat y_n\|^2$ \citep{brier_verification_1950}, averaged over trips. It is a strictly proper scoring rule \citep{gneiting_strictly_2007}, so it is minimized in expectation by the true expected counts.
  \item \emph{Traversal coverage}: the share of traversals on links with positive predicted probability.
  \item The \emph{L1 error} of the aggregate link flows, divided by the number of traversals.
  \item The $R^2$ of the aggregate link flows.
\end{itemize}
We use five-fold cross-validation in which whole destinations are held out, so that every trip is scored by a model estimated without any trip to its destination.

\begin{table}[ht]
\centering
\caption{Held-out (five-fold) prediction quality.\\Means over folds (standard deviations in parentheses).}
\label{tab:emp-prediction}
\small
\setlength{\tabcolsep}{6pt}
\begin{tabular}{lrrr}
\toprule
Measure & $\alpha=1$ & $\alpha=1.5$ & $\alpha=2$ \\
\midrule
Link Brier            & $43.39$   & $38.88$   & $37.66$ \\
                      & $(1.15)$  & $(0.60)$  & $(0.49)$  \\
Traversal coverage    & $1$       & $0.975$   & $0.971$ \\
                      & $(0)$     & $(0.0003)$& $(0.0005)$\\
Link-flow L1 error    & $0.428$   & $0.429$   & $0.428$ \\
                      & $(0.006)$ & $(0.005)$ & $(0.005)$ \\
Link-flow $R^2$       & $0.820$   & $0.863$   & $0.874$ \\
                      & $(0.031)$ & $(0.016)$ & $(0.011)$ \\
\bottomrule
\end{tabular}
%Notes: The irreducible part of the link Brier score is $7.22$, common to all models. It is estimated from the spread of observed link counts among held-out trips with the same origin and destination.
\end{table}

Table~\ref{tab:emp-prediction} shows that the sparse specifications predict routes better than $\alpha=1$ on the link Brier score. The improvement holds in all five folds. Relative to $\alpha=1$, the mean difference per trip is $-4.51$ for $\alpha=1.5$ and $-5.74$ for $\alpha=2$. The sparse specifications also reproduce the aggregate link flows better, with $R^2$ of $0.86$ and $0.87$ against $0.82$. The L1 error of the aggregate flows is the same for all three specifications.

We find the fit very satisfactory, especially as we have employed no calibration: the predictions are driven solely by the nine estimated parameters in Table~\ref{tab:emp-estimates}, and they are evaluated on destinations that were not used in estimation. Our general conclusion is that M-PURC can meaningfully predict the observed route choices and link flows.

The sparse specifications assign positive probability to 97.5\% ($\alpha=1.5$) and 97.1\% ($\alpha=2$) of held-out traversals. By construction, $\alpha=1$ covers every traversal.

\begin{figure}[H]
  \centering
  \makebox[\linewidth][c]{%
  \begin{minipage}{1.25\linewidth}
    \begin{subfigure}{0.49\linewidth}
      \centering
      \includegraphics[width=\linewidth]{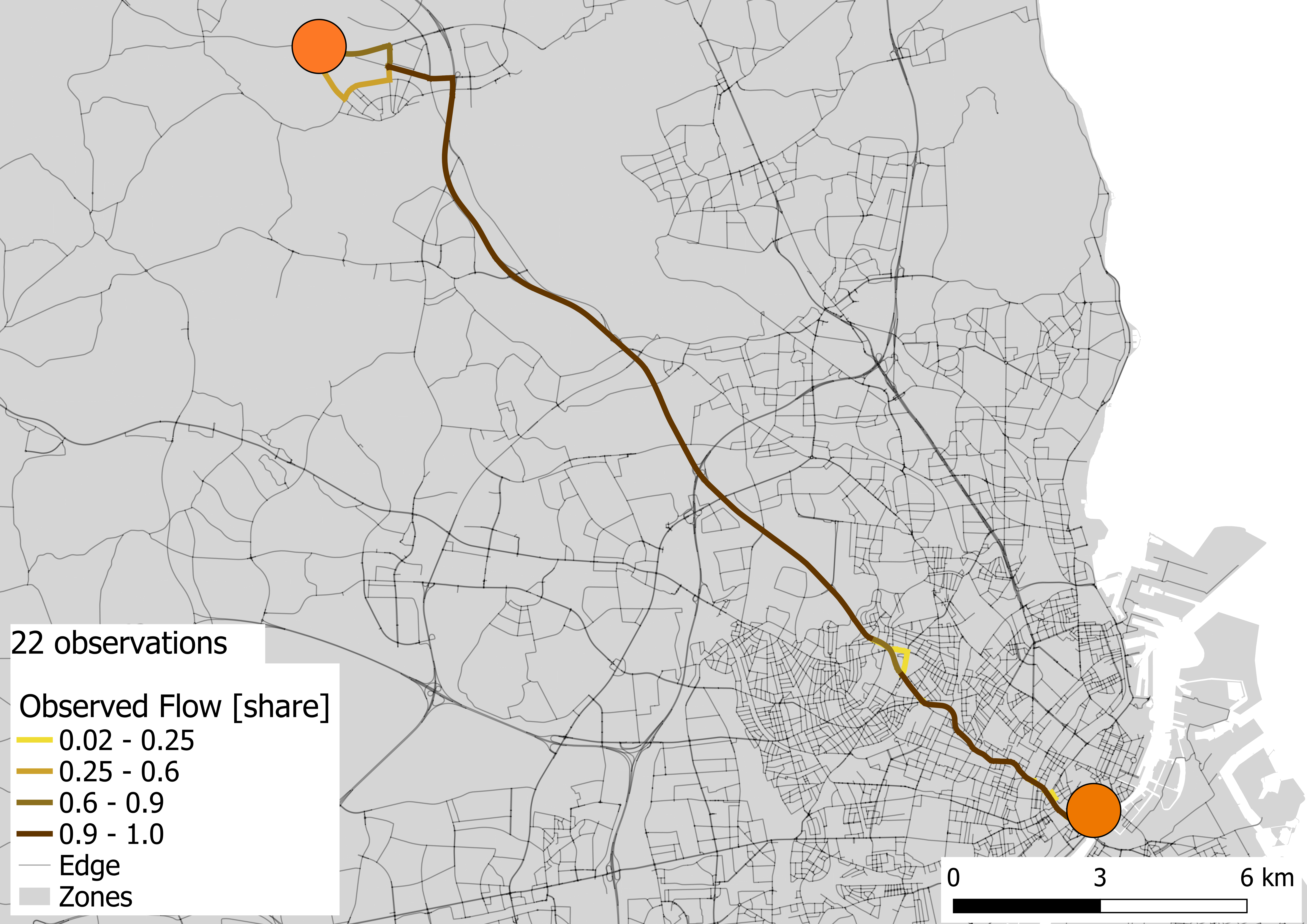}
      \caption{Observed routes}
      \label{fig:emp-od-observed}
    \end{subfigure}\hfill
    \begin{subfigure}{0.49\linewidth}
      \centering
      \includegraphics[width=\linewidth]{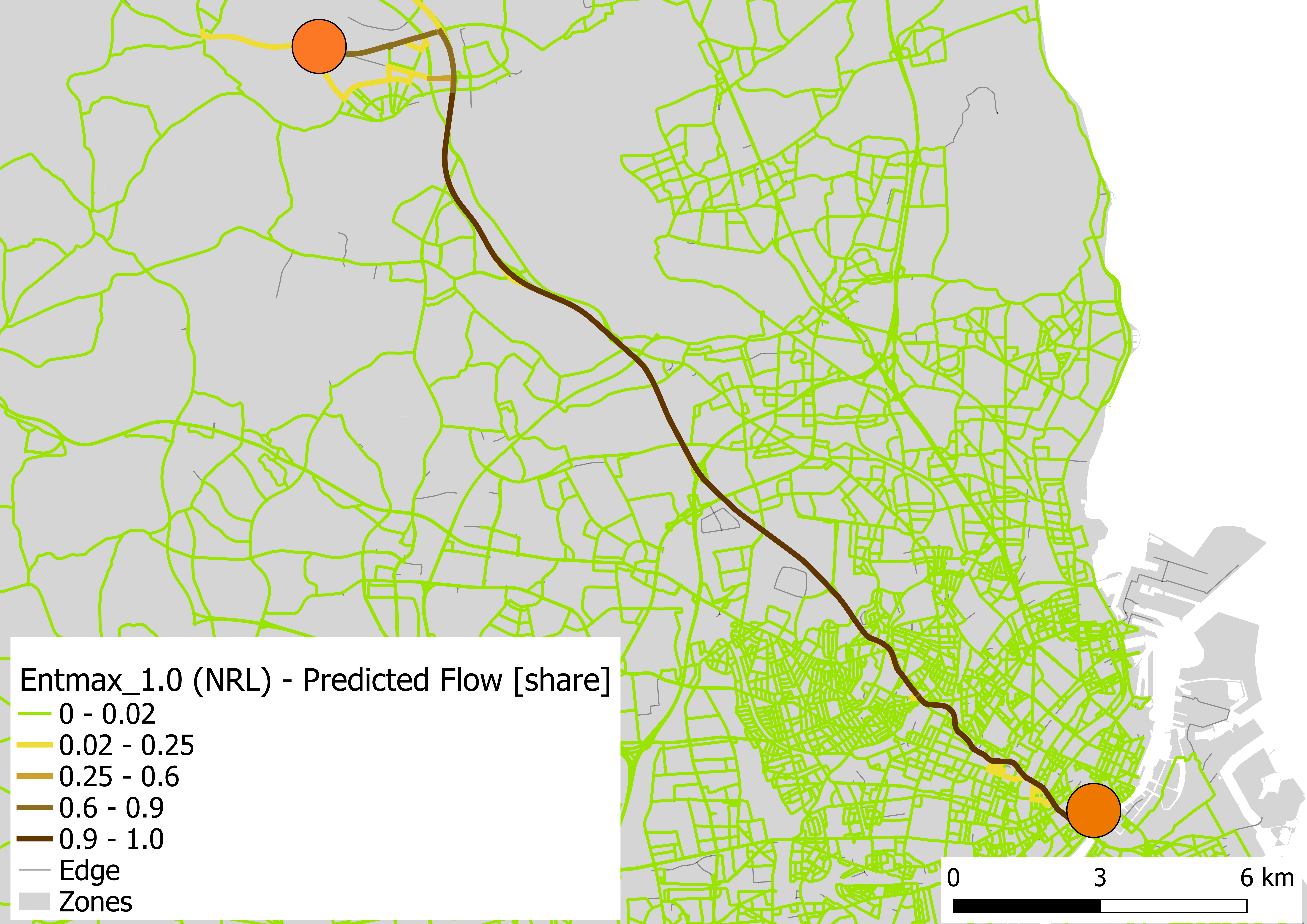}
      \caption{M-PURC, $\alpha=1$}
      \label{fig:emp-od-alpha1}
    \end{subfigure}

    \vspace{0.5em}

    \begin{subfigure}{0.49\linewidth}
      \centering
      \includegraphics[width=\linewidth]{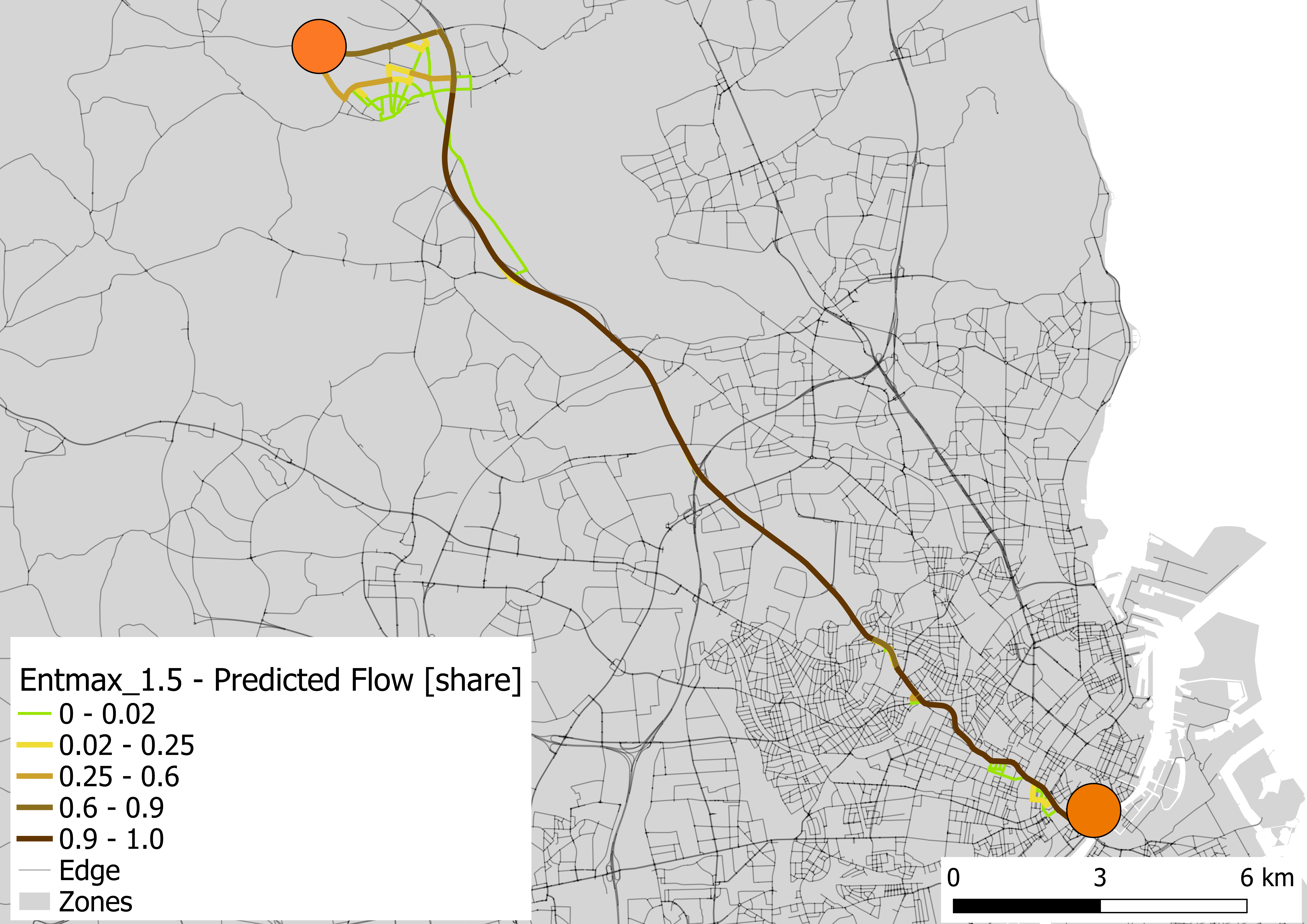}
      \caption{M-PURC, $\alpha=1.5$}
      \label{fig:emp-od-alpha15}
    \end{subfigure}\hfill
    \begin{subfigure}{0.49\linewidth}
      \centering
      \includegraphics[width=\linewidth]{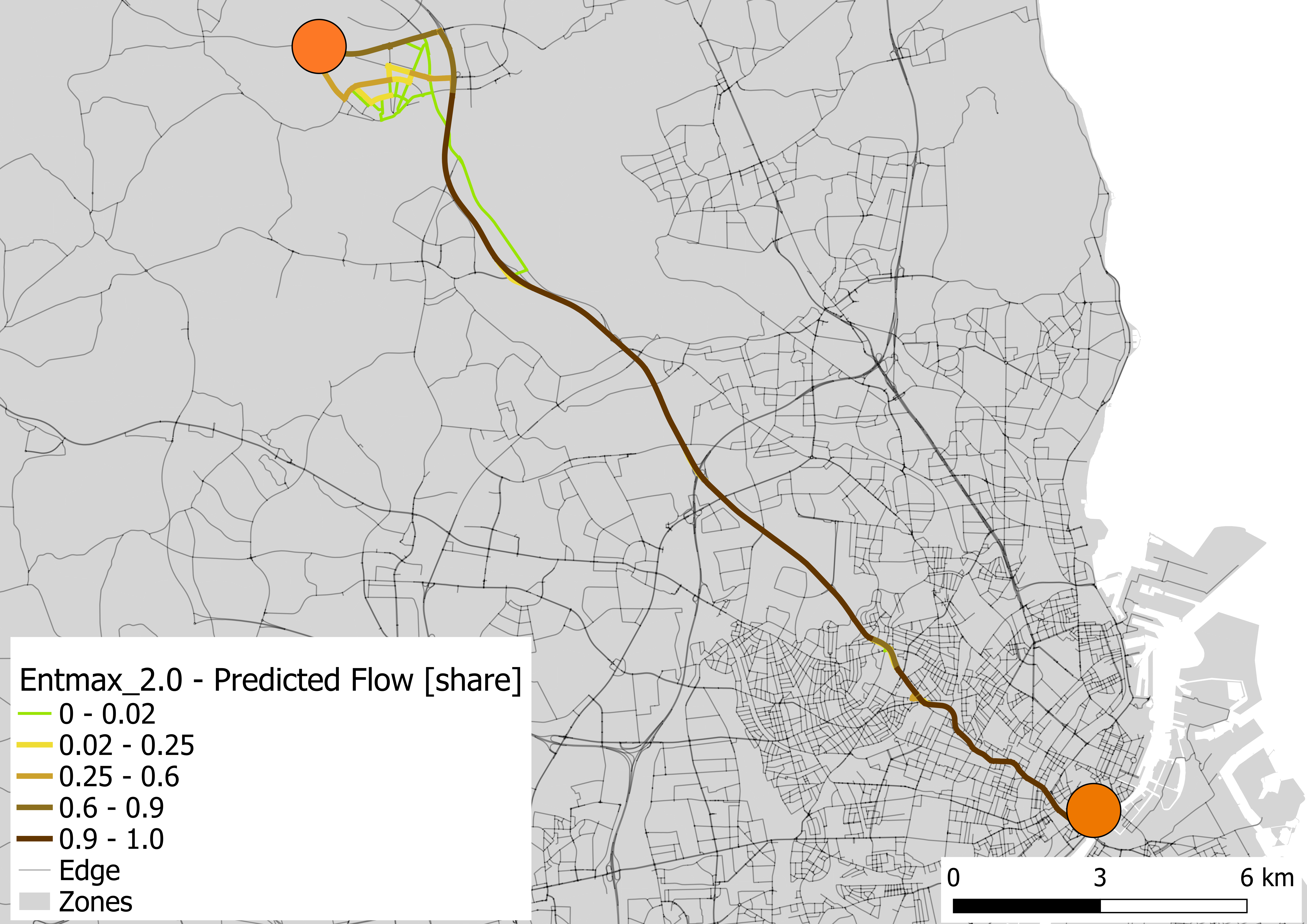}
      \caption{M-PURC, $\alpha=2$}
      \label{fig:emp-od-alpha2}
    \end{subfigure}
  \end{minipage}}

  \caption{Observed routes and predicted link flows for one origin--destination pair. Under $\alpha=1$, all links have positive probability in theory; links whose predicted probability falls below numerical precision ($10^{-15}$) are shown as unused.}
  \label{fig:emp-od-maps}
\end{figure}

Figure~\ref{fig:emp-od-maps} illustrates the predictions for a single origin--destination pair. It shows the observed routes and the predicted link flows at the three estimates.

% TODO: add figure files; name the OD pair (e.g. origin/destination area and number of observed trips) in the caption or text.

\section{Discussion}\label{sec:discussion}

The M-PURC model connects the recursive logit and the PURC framework through a generalized entropy constructed from node-level perspective functions. At the general level, Lagrangian duality yields a Markov decomposition and Bellman equation for any convex node perturbation, encompassing the recursive logit and the NGEV model as special cases. The separable specification adds link-by-link probability recovery and endogenous sparsity via convex conjugate structure. The Fenchel--Young estimator complements the model by providing a loss function that is well-defined at corner solutions and convex in the link utilities, while reducing to standard maximum likelihood for the recursive logit.

Several directions are relevant for future research. On the specification side, non-separable node perturbations with nesting structure could combine the sparsity properties of the separable specification with the richer substitution patterns of the NGEV model. On the computational side, convergence of the modified policy iteration beyond the dominant perturbation condition (Assumption~\ref{ass:dominant}) remains open. On the econometric side, the moment equalities and inequalities derived from the node-level optimality conditions provide a natural basis for GMM or minimum-distance estimation. The linear structure $(I-P)V = r$ resembles a spatial autoregression in $V$, suggesting that instrumental-variables methods may allow estimation without solving the full Bellman system at each parameter evaluation, substantially reducing computational cost on large networks. 

Finally, the present framework extends naturally beyond route choice to general dynamic discrete choice problems in the tradition of \citet{rust_optimal_1987}. That literature relies on entropy regularization (Type I extreme value errors), which assigns positive probability to every alternative and imposes IIA at each decision node. Replacing the entropy with a sparsity-inducing perturbation would allow dominated alternatives to receive exactly zero probability without \emph{ad hoc} restriction of the choice set, while the Fenchel--Young loss provides a well-defined estimation objective at the resulting corner solutions. This connection between perturbed utility models and dynamic discrete choice merits further development.

\bibliography{references}

\appendix

\section{Index of notation}
\label{app:notation}

Symbols are grouped by role. A hat denotes a sample or algorithmic quantity, a star denotes an optimum, a superscript $(t)$ denotes an algorithmic iterate, and a subscript $d$ indexes the destination.

\subsection*{Norms and convex analysis}

\noindent\begin{tabular}{@{}p{0.16\textwidth} p{0.80\textwidth}@{}}
$\|\cdot\|$ & Euclidean norm on parameters and on utility vectors; induced operator norm on matrices. \\
$\|\cdot\|_1$ & $\ell_1$ norm; carried by outflow and link-flow vectors. \\
$\|\cdot\|_\infty$ & Sup norm; used in the stopping rule of Algorithm~\ref{alg:prox-newton}. \\
$f^*$ & Convex conjugate of $f$. \\
$\partial f$, $\nabla f$ & Subdifferential; gradient. \\
$\mathrm{dom}\,f$, $\mathrm{int}$ & Effective domain; interior. \\
$\delta_S$ & Convex indicator of the set $S$: zero on $S$, $+\infty$ off it. \\
$\odot$ & Componentwise (Hadamard) product. \\
$\preceq$ & Loewner order on symmetric matrices. \\
\end{tabular}

\subsection*{Network, flows, and demand}

\noindent\begin{tabular}{@{}p{0.16\textwidth} p{0.80\textwidth}@{}}
$\cG = (\cN,\cL)$ & Directed network with node set $\cN$ and link set $\cL$. \\
$d$ & Destination node; absorbing, with $\cL(d) = \emptyset$ and $V_d = 0$. \\
$\cL(i)$ & Successor nodes of $i$; $(i,j) \in \cL$ for $j \in \cL(i)$. \\

$A$ & Node-link incidence matrix; rows $\cN\setminus\{d\}$, columns $\cL$. \\
$q$, $q_d$ & Demand vector; $q_i$ travelers originating at $i$ with destination $d$. \\
$o$, $o_n$ & Origin node; origin of traveler $n$. \\
$e_j$, $e_o$ & Standard basis (one-hot) vector. \\
$y$, $y_i$ & Link flow vector; sub-vector of flows out of node $i$. \\
$Y$ & Feasible set $\{y \ge 0 : Ay = q\}$. \\
% $y_c$ & Circulation: $y_c \ge 0$ with $Ay_c = 0$ (Proposition~\ref{prop:well-posed-surplus}~(i)). \\
$\mu_i$, $\mu^*$ & Node outflow $\sum_{j} y_{(i,j)}$; at the optimum, expected visits to $i$. \\
$x_{(i,j)}$, $x_i$ & Next-link choice probability; policy at node $i$, an element of $\Delta_i$. \\
$\Delta_i$ & Probability simplex over $\cL(i)$. \\
$P_x$ & Substochastic transition matrix induced by policy $x$. \\
$\rho(\cdot)$ & Spectral radius. \\
\end{tabular}

\subsection*{Utilities, perturbations, and the conjugate pair}

\noindent\begin{tabular}{@{}p{0.16\textwidth} p{0.80\textwidth}@{}}
$v$, $v_{(i,j)}$ & Link utility vector; utility of link $(i,j)$. \\
$U_i$, $U_{(i,j)}$ & Full utility $v_{(i,j)} + V_j$: link utility plus continuation value. \\
$U(V;v)$ & Full utilities $v_{(i,j)} + V_j$, stacked over links; $U^*(\beta) = U(V^*(\beta); Z^\top\beta)$. \\$\Omega_i$ & Node perturbation at $i$, closed and strictly convex with domain $\Delta_i$ (Assumption~\ref{ass:omega}). \\
$\Omega_i^*$ & Node surplus: convex conjugate of $\Omega_i$, \eqref{eq:Lambda}; finite everywhere. \\
$\underline\Omega_i$ & Cheapest attainable perturbation cost $\min_{x_i \in \Delta_i}\Omega_i(x_i)$. \\
$H$ & Generalized entropy on link flows, \eqref{eq:entropy}; $H = \tilde H + \delta_Y$. \\
$\tilde H$ & Perturbation part of $H$; finite on circulations, unlike $H$. \\
$H^*$, $H_d^*$ & Surplus function, the conjugate of $H$, \eqref{eq:surplus}. \\
$W$ & Utility vectors with $\Omega^*_i(w_i) < 0$ at every node (Assumption~\ref{ass:dominant}). \\
\end{tabular}

\subsection*{Value function and duality}

\noindent\begin{tabular}{@{}p{0.16\textwidth} p{0.80\textwidth}@{}}
$V$, $V_i$, $V^*$ & Node value: multiplier on flow conservation; solves the Bellman equation \eqref{eq:bellman}. \\
% $V_d^*$ & Value function for destination $d$, as a function of $v$ (Assumption~\ref{ass:regularity}). \\
$V_d^*$ & Value function for destination $d$, as a function of $v$ (Proposition~\ref{prop:wellposed} and Theorem \ref{thm:equivalence}). \\
$\Lag$ & Lagrangian of the global program, \eqref{eq:Lag-global}. \\
$r_x$, $r_{x,i}$ & Perturbed expected one-step utility under policy $x$, \eqref{eq:rP}. \\
$m$ & Number of inner evaluation sweeps in modified policy iteration. \\
\end{tabular}

\subsection*{Separable specification}

\noindent\begin{tabular}{@{}p{0.16\textwidth} p{0.80\textwidth}@{}}
$h_{(i,j)}$, $h$ & Link perturbation (Definition~\ref{def:h}); common base perturbation. \\
$\xi$ & Argument of the link perturbation: probability on a single link. \\
$h^*_{(i,j)}$, $\nabla h^*_{(i,j)}$ & Conjugate link perturbation and its gradient, evaluated at $U_{(i,j)} - \lambda_i$. \\
$h'_{(i,j)}(0^+)$ & Entry threshold: marginal cost of the first unit of probability on the link. \\
%$l$ & Common perturbation scale, $h_{(i,j)} = l\,h$; normalized to $l = 1$. \\
$\lambda_i$, $\lambda_i^*$ & Node potential: multiplier on the simplex constraint at node $i$. \\
$\psi_i$ & Total recovered probability at potential $\lambda_i$; $\psi_i(\lambda_i^*) = 1$, \eqref{eq:flowcons}. \\
$\cS_i^*$ & Active set at node $i$: links with $U_{(i,j)} > \lambda_i^* + h'_{(i,j)}(0^+)$. \\
$\alpha$ & Curvature parameter of the power perturbation (Table~\ref{tab:perturbations}). \\
\end{tabular}

\subsection*{Estimation}

\noindent\begin{tabular}{@{}p{0.16\textwidth} p{0.80\textwidth}@{}}
$\beta$, $p$ & Parameter vector and its dimension. \\
$\beta_0$, $\hat\beta$ & True parameter; sample minimizer over $K$. \\
$z_{(i,j)}$, $Z$ & Link attribute vector; matrix of link attributes, $v(\beta) = Z^\top\beta$. \\
$N$, $N_d$ & Number of observed travelers; number with destination $d$. \\
$y_d^{\mathrm{obs}}$ & Aggregate observed link flows for destination $d$. \\
$\tilde y_n$ & Link traversal counts of the walk realized by traveler $n$. \\
$\ell_d$, $\ell_n$ & Fenchel--Young loss for destination $d$; per-traveler loss. \\
$J$ & Total estimation objective, \eqref{eq:obj-total}. \\
$\mathrm{LL}_d$ & Aggregate log-likelihood for destination $d$. \\
% $B$ & Feasible parameter set $\{\beta : Z^\top\beta \in \bigcap_d \mathrm{int}(\mathrm{dom}\,H_d^*)\}$, open. \\

$B$ & Feasible parameter set $\{\beta : Z^\top\beta \in \bigcap_d W_d\}$, open. \\

$K$ & Compact convex parameter set with $\beta_0 \in \mathrm{int}(K)$, \eqref{eq:feas-set}. \\
$s_n$ & Per-traveler score $Z(y^*_{d_n} - \tilde y_n)$, \eqref{eq:score-n}. \\
$\mathcal{H}$, $\mathcal{I}$ & Bread (population Hessian) and meat (score covariance) matrices. \\
$R(n,t)$ & Second-order remainder in the loss expansion at $\beta_0$, \eqref{eq:remainder-asymptotic}. \\
$P^\star$ & Population distribution of $(\tilde y_n, o_n, d_n)$. \\
\end{tabular}

\subsection*{Algorithms}

\noindent\begin{tabular}{@{}p{0.16\textwidth} p{0.80\textwidth}@{}}
$x^{(0)}$, $V^{(t)}$ & Initial proper policy; value iterate in modified policy iteration (Algorithm~\ref{alg:mpi}). \\
$\beta^{(t)}$, $\bar\beta^{(t+1)}$ & Parameter iterate; solution of the quadratic subproblem \eqref{eq:prox-model}. \\
$g_t$ & Gradient $\nabla J(\beta^{(t)})$. \\
$Q_t$, $\tilde Q_t$ & Model matrix in \eqref{eq:prox-model}; its BFGS part, \eqref{eq:bfgs-update}. \\
$\underline b$ & Lower curvature bound on $Q_t$, \eqref{eq:model-bounds}. \\
$u_t$ & Updating direction $\bar\beta^{(t+1)} - \beta^{(t)}$. \\
$\Delta\beta_{t-1}$, $\Delta g_{t-1}$ & Parameter displacement and gradient change in the BFGS update. \\
$\eta_t$ & Line-search stepsize. \\
$\sigma$, $\tau$ & Armijo and backtracking parameters. \\
$\varepsilon$ & Stopping tolerance for the natural residual. \\
$\mathrm{Proj}_K$ & Euclidean projection onto $K$. \\
\end{tabular}
\section{Supplementary Proofs}

\subsection{Proof of Theorem~\ref{thm:equivalence}}
\label{app:properness-gradient-proof}

For the proof, let $V_d=0$ and let $V_i$ be the multiplier on the
flow conservation constraint at node $i\neq d$. The Lagrangian of
\eqref{eq:primal} is
\begin{equation}\label{eq:Lag-global}
  \Lag(y;V)=q^\top V+\sum_{(i,j)\in\cL}
  (v_{(i,j)}+V_j-V_i)y_{(i,j)}-\tilde{H}(y).
\end{equation}
Writing $y_i=\mu_i x_i$ and maximizing over $x_i\in\Delta_i$, via~\eqref{eq:Lambda} gives
\begin{equation*}
  q^\top V+\sum_{i\neq d} \mu_i[\Omega_i^*(U_i(V))-V_i].
\end{equation*}
% the coefficient $\Omega_i^*(U_i(V))-V_i$ on $\mu_i$. 
Taking the supremum
over $\mu_i\geq 0$ gives $q^\top V$ if $\Omega_i^*(U_i(V)) \leq V_i$ for all $i \neq d$ and $+\infty$ otherwise.
% is finite exactly when each coefficient is
% nonpositive, in which case the dual function equals $q^\top V$.
The dual problem is therefore
\begin{equation}\label{eq:dual-global}
  \inf_V \; q^\top V \qquad \text{subject to} \qquad
  V_i\geq\Omega_i^*(U_i(V))\quad (i\neq d), \qquad V_d=0.
\end{equation}

\textit{Step 1: Construction and feasibility.}
By Proposition~\ref{prop:wellposed}, $\rho(P_{x^*}) < 1$, so $(I - P_{x^*}^\top)^{-1} = \sum_{k \geq 0} (P_{x^*}^\top)^k$ exists and is nonnegative; hence $\mu^* \geq q \geq 0$ and $y^* \geq 0$. Flow conservation holds by construction: the outflow of $y^*$ at node $i$ is $\mu^*_i$, the inflow is $(P_{x^*}^\top \mu^*)_i$, and $(I - P_{x^*}^\top)\mu^* = q$. Thus $y^* \in Y$.

\textit{Step 2: Optimality.}
Using the Bellman equation~\eqref{eq:bellman} in the form $V^*_i = \sum_{j \in \cL(i)}(v_{(i,j)} + V^*_j)\,x^*_{(i,j)} - \Omega_i(x^*_i)$ with $V^*_d = 0$,
\[
  v^\top y^* - \tilde{H} (y^*)
  = \sum_{i \neq d} \mu^*_i \Bigl[\sum_{j \in \cL(i)} v_{(i,j)}\, x^*_{(i,j)} - \Omega_i(x^*_i)\Bigr]
  = \mu^{*\top}(I - P_{x^*})\,V^*
  = q^\top V^*,
\]
where the last equality uses $(I - P_{x^*}^\top)\mu^* = q$. Since $V^*$ satisfies the Bellman constraints with equality, it is feasible for the dual program~\eqref{eq:dual-global}, so $q^\top V^* \geq H^*(v)$. Conversely, $H^*(v) \geq v^\top y^* - \tilde{H} (y^*)$ by definition of the supremum, since $y^* \in Y$. Combining, $v^\top y^* - \tilde{H} (y^*) = H^*(v)$: the flow $y^*$ is optimal (and $V^*$ is dual optimal).

\textit{Step 3: Uniqueness}
For any optimal solution $y'\in Y$, with $\mu'_i$ being the outflow at node $i\neq d$ and $x'_i = \frac{y'_i}{\mu'_i}$ for $\mu'_i>0$, and $x'_i = x^*_i$ for $\mu'_i=0$. By Step 2, $v^\top y' - \tilde H(y') = q^\top V^*$. LHS gives $\sum_{i\neq d}\mu'_i [\sum_{j\in\mathcal L(i)} v_{(i,j)}x'_{(i,j)} - \Omega_i(x'_i)]$. By flow conservation, $(I - P_{x'}^\top)\mu' = q$ and thus $q^\top = \mu'^\top(I - P_{x'})$. The RHS of the duality is then $q^\top V^* = \sum_{i\neq d}\mu'_i[V^*_i - \sum_{j\in\mathcal L(i)}x'_{(i,j)}V^*_j]$. Subtracting LHS from RHS, and write $U_{(i,j)} = v_{(i,j)} + V^*_j$ gives
\[
    \sum_{i\neq d} \mu'_i \left[V^*_i - \left(\sum_{j\in\mathcal L(i)}U_{(i,j)}x'_{(i,j)} - \Omega_i(x'_i)\right) \right] = 0.
\]
By Bellman equation~\eqref{eq:bellman}, $V^*_i=\Omega^*_i(U_i)$. Also by the definition of conjugate, $\Omega^*_i(U_i) \geq \sum_{j\in\mathcal L(i)}U_{(i,j)}x'_{(i,j)} - \Omega_i(x'_i)$. The term inside the bracket is greater than or equal to 0 for each $i$. Therefore the sum equals zero only if $\Omega^*_i(U_i) = \sum_{j\in\mathcal L(i)}U_{(i,j)}x'_{(i,j)} - \Omega_i(x'_i)$ for nodes $i$ with $\mu'_i>0$. Since $\Omega^*_i(U_i)$ is differentiable, the maximum is attained only at the unique maximizer $\nabla \Omega^*_i(U_i) = x^*_i$, we have $x'_i = x^*_i$, $y'_{(i,j)} = \mu'_i x^*_{(i,j)}$ when $\mu'_i > 0$, and $y'_{(i,j)}=0 = \mu'_i x^*_{(i,j)}$ when $\mu'_i=0$. Therefore the same formula $y'_{(i,j)} = \mu'_i x^*_{(i,j)}$ applies for all nodes $i\neq d$. By flow conservation $(I - P_{x^*}^\top)\mu' = q$, by properness $\mu'=(I - P^\top_{x^*})^{-1}q = \mu^*$ is unique. Therefore, $y'_{(i,j)}=\mu'_{i}x^*_{(i,j)} = \mu^*_ix^*_{(i,j)} = y^*_{(i,j)}$ is unique.

\textit{Step 4: Differentiability.}
By Step~3, $y^*$ is the unique maximizer of $y \mapsto v^\top y - H(y)$. This set of maximizers equals $\partial H^*(v)$ \citep[Theorem~23.5]{rockafellar_convex_1970}, so $\partial H^*(v)=\{y^*\}$. Moreover, for every $w \in W$, Steps~1 and~2 apply with the Bellman solution at $w$ and give $H^*(w)=q^\top V^*(w)<\infty$. Since $W$ is open, $v \in W \subseteq \mathrm{int}(\mathrm{dom}\,H^*)$. Hence $H^*$ is differentiable at $v$ with $\nabla H^*(v) = y^*$ \citep[Theorem~25.1]{rockafellar_convex_1970}. As $v \in W$ was arbitrary, the convex function $H^*$ is differentiable on the open set $W$, and therefore continuously differentiable there \citep[Theorem~25.5]{rockafellar_convex_1970}. The Fenchel--Young equality is the attainment established in Step~2.

\subsection{Proof of Lemma~\ref{lem:bellman-smooth-continuity}}
\label{app:bellman-smooth-continuity}
\paragraph{Smoothness of the Bellman solution}
Write $\Psi(V,v) := V - \Omega^*(U(V;v))$, where $\Omega^*$ is applied node-wise and $U(V;v) \in \R^{|\cL|}$ stacks the full utilities $U_{(i,j)}(V;v) = v_{(i,j)} + V_j$ across links, so that the Bellman equation~\eqref{eq:bellman} reads $\Psi(V,v) = 0$ and $\Psi(V^*,v) = 0$ by hypothesis.
Then $\Psi$ is $C^k$ in a neighborhood of $(V^*,v)$ by hypothesis, and $D_V\Psi(V^*,v) = I - P_{x^*}$ by \eqref{eq:optimal_policy}, which is nonsingular by Proposition~\ref{prop:wellposed}. 
The implicit function theorem gives a $C^k$ map $v \mapsto V^*(v)$ near $v$. For $k = 1$, each $\Omega_i^*$ is finite and differentiable on $\R^{|\cL(i)|}$ by \eqref{eq:optimal_policy}, hence continuously differentiable \citep[Theorem~25.5]{rockafellar_convex_1970}.

\paragraph{Continuity of $x^*(v)$}
% With $k=1$, 
Since $v \mapsto V^*(v)$ is continuously differentiable on $W$, 
% and hence $\beta$ through $v=Z^\top\beta$, 
the full utility $U_{(i,j)} = v_{(i,j)} + V^*_j(v)$ is also continuously differentiable on $W$. Since $\Omega^*_i\in C^1$, Eq.~\eqref{eq:optimal_policy} gives that $x^*_i(v) = \nabla_{U_i} \Omega^*_i(U_i(V^*(v);v))$ is continuous in $v$ on $W$.

\subsection{Proof of Proposition~\ref{prop:x-differentiable}}
\label{app:x-differentiable}
\paragraph{Differentiability of $x^*(v)$ at visited nodes.}
Shrinking $\mathcal V_0$ if necessary, by Lemma~\ref{lem:bellman-smooth-continuity} and continuity of $\nabla^2\bar\Omega_i$, for every $v\in\mathcal V_0$ and $i\in\mathcal N_q^*$, $\bar x_i^*(v)$ lies in the neighborhood of $\bar x_i^*(\tilde v)$ on which $\bar\Omega_i$ is $C^2$, and $\nabla^2\bar\Omega_i(\bar x_i^*(v))$ is positive definite on $\{a : \mathbf 1^\top a = 0\}$. Since the active set is constant over $\mathcal{V}_0$, for inactive links $(i,j), i \in \mathcal{N}^*_q$, $x^*_{(i,j)}(v)=0$, which is trivially continuously differentiable in $v$.

The active links leaving node $i$ must lead to $j\in\mathcal{N}^*_q\cup\{d\}$. Write the set of active links originating from all $i\in\mathcal{N}^*_q$ as $\bar{\mathcal{L}}$. One can construct a network $(\mathcal{N}^*_q\cup\{d\}, \bar{\mathcal{L}})$ that includes only visited and active links. The rest of the proof operates on this reduced network.

Define the incidence matrices $\bar\Lambda,\bar{\mathcal P}\in\{0,1\}^{|\bar{\mathcal L}|\times|\mathcal N^*_q|}$ by $\bar\Lambda_{(i,j),k}=\mathrm 1\{k=i\}$ and $\bar{\mathcal P}_{(i,j),k}=\mathrm 1\{k=j\}$ for $k\in \mathcal{N}^*_q$, so that $\bar\Lambda$ maps each active link to its tail and $\bar{\mathcal P}$ maps it to its head (rows of links entering $d$ are zero, consistent with $V_d=0$), and let $\bar E \in \{0,1\}^{|\bar{\cL}| \times |\cL|}$ select the entries of $v$ on $\bar{\cL}$ so that $\bar v = \bar E v$. Stacking over nodes, we define $\nabla\bar\Omega(\bar x):=\big(\nabla\bar\Omega_i(\bar x_i)\big)_{i\in\mathcal N^*_q}\in\mathbb R^{|\bar{\mathcal L}|}, \bar V^* \coloneqq (V^*_i)_{i\in\mathcal{N}^*_q}$ and $\bar x^* = (\bar x^*_i)_{i\in \mathcal{N}^*_q}$. By the stationarity condition \eqref{eq:KKT_stationarity} with $\eta^*_{(i,j)}=0$ on active links, and since the next-link probabilities sum to one, $(\bar x^*(v),\lambda^*(v))$ solves, for every $v \in\mathcal V_0$, the system $\bar G = 0$, where
\begin{equation*}
    \bar G(\bar x, \lambda, v) \coloneqq
    \begin{pmatrix}
        \nabla \bar\Omega(\bar x) + \bar\Lambda \lambda - \bar E v - \bar{\mathcal{P}}\bar V^*(v) \\
        \bar\Lambda^\top\bar x - 1
    \end{pmatrix},
\end{equation*}
and $\bar G(\bar x^*(v), \lambda^*(v), v) = 0$ for every $v \in \mathcal V_0$.

The Jacobian of $\bar G$ with respect to $(\bar x, \lambda)$ at the solution is
\begin{equation*}
    \bar K \coloneqq \frac{\partial \bar G}{\partial (\bar x,\lambda)} =
    \begin{pmatrix}
        \nabla^2 \bar \Omega(\bar x^*) & \bar \Lambda \\
        \bar \Lambda^\top & 0
    \end{pmatrix}
\end{equation*}
and its Jacobian with respect to $v$ is
\begin{equation*}
    \frac{\partial \bar G}{\partial v} = \begin{pmatrix}
    -\bar E - \bar{\mathcal{P}}\frac{\partial \bar V^*}{\partial v}\\ 0
\end{pmatrix}.
\end{equation*}
Now we show $\bar K$ is a non-singular matrix. Suppose to the contrary that $\bar K$ is singular. Then there exists $\begin{pmatrix}
        a \\ b
    \end{pmatrix} \neq \begin{pmatrix}
        0 \\ 0
    \end{pmatrix}$ such that
\begin{equation*}
    \begin{pmatrix}
        \nabla^2 \bar \Omega(\bar x^*) & \bar \Lambda \\
        \bar \Lambda^\top & 0
    \end{pmatrix}\begin{pmatrix}
        a \\ b
    \end{pmatrix} = \begin{pmatrix}
        0 \\ 0
    \end{pmatrix}.
\end{equation*}
Left-multiplying the first row by $a^\top$ yields
\begin{equation*}
    a^\top\nabla^2\bar\Omega(\bar x^*) a + a^\top\bar\Lambda b = 0.
\end{equation*}
By the second row, $\bar \Lambda^\top a=0$, this eliminates the second term in the LHS, giving $a^\top \nabla^2 \bar\Omega(\bar x^*)a=0$. Since $\bar\Lambda^\top a = 0$ means that the block $a_i$ of $a$ at each node satisfies $\mathbf 1^\top a_i = 0$, and $\nabla^2\bar\Omega_i(\bar x_i^*)$ is positive definite on such directions, we have $a = 0$. Substituting to the first row gives $\bar\Lambda b = 0$. Since each node has at least one active link, $\bar\Lambda$ has full column rank, so $b=0$. Hence, $\bar K$ is nonsingular.

Since $\nabla\bar\Omega$ is $C^1$ near $\bar x^*(\tilde v)$ and $\bar V^*$ is $C^1$ by Lemma~\ref{lem:bellman-smooth-continuity}, $\bar G$ is $C^1$ near $(\bar x^*(\tilde v), \lambda^*(\tilde v), \tilde v)$. The implicit function theorem gives a neighborhood of this point in which the solution of $\bar G = 0$ is a $C^1$ function of $v$. As $\bar x^*$ is continuous by Lemma~\ref{lem:bellman-smooth-continuity}, and so is $\lambda^*$ by the first block of $\bar G = 0$, shrinking $\mathcal V_0$ keeps $(\bar x^*(v), \lambda^*(v))$ in that neighborhood, so it coincides with the implicit solution. Hence $(\bar x^*, \lambda^*)$ is $C^1$ on $\mathcal V_0$, with
\begin{equation*}
    \frac{\partial (\bar x^*, \lambda^*)}{\partial v} = \bar K^{-1}
    \begin{pmatrix}
    \bar E + \bar{\mathcal{P}}\frac{\partial \bar V^*}{\partial v}\\ 0
\end{pmatrix}.
\end{equation*}
Since $x^*_{(i,j)} \equiv 0$ on inactive links, $x_i^*$ is $C^1$ on $\mathcal V_0$ for every $i \in \mathcal N_q^*$.

\paragraph{$C^1$ flows $y^*$ and $C^2$ surplus $H^*$.}
Let $\mathcal{V}_0$ be the neighborhood constructed above. 
If $i \in \mathcal{N}_q^*$ and $j \in \mathcal{S}_i^*(v)$ with $j \neq d$, then $\mu_j^* \ge \mu_i^* x^*_{(i,j)} > 0$, so the head of an active link out of a visited node is either $d$ or a visited node. On $\mathcal{V}_0$ the policy at every $i \in \mathcal{N}_q^*$ is positive exactly on the constant active set $\mathcal{S}_i^*(v)$. Flow from $\operatorname{supp}(q) \subseteq \mathcal{N}_q^*$ therefore moves only along active links out of visited nodes and stays in $\mathcal{N}_q^* \cup \{d\}$. It also reaches every node of $\mathcal{N}_q^*$ along the same active paths with positive probability. Hence the visited set is $\mathcal{N}_q^*$ throughout $\mathcal{V}_0$.

Shrinking $\mathcal V_0$ if necessary, we take $\mathcal V_0\subseteq W$. On $\mathcal{V}_0$, all flow lives on the restricted network $(\mathcal{N}_q^* \cup \{d\}, \bar{\mathcal{L}})$ constructed above. Let $\bar P_{x^*}$ be the transition matrix restricted to rows and columns in $\mathcal{N}_q^*$, and $\bar q$ be $q$ restricted to $\mathcal{N}_q^*$. The matrix $\bar P_{x^*}$ depends only on $x_i^*$ for $i \in \mathcal{N}_q^*$, 
and, for every $v \in \mathcal V_0$, $\rho(\bar P_{x^*}) \le \rho(P_{x^*}) < 1$ by Proposition~\ref{prop:wellposed}, since $\bar P_{x^*}$ is a principal submatrix of a nonnegative matrix. Since no flow enters $\mathcal N_q^*$ from nodes with $\mu_i^* = 0$, Theorem~\ref{thm:equivalence} gives
$\bar\mu^* = (I - \bar P_{x^*}^\top)^{-1}\bar q$. Since $x_i^*$ is $C^1$ in $v$ on $\mathcal{V}_0$ for $i \in \mathcal{N}_q^*$, $\bar\mu^*$ is $C^1$ in $v$ on $\mathcal{V}_0$. Nodes $i \notin \mathcal{N}_q^*$ simply have $\mu_i^* = 0$. Combining gives $\mu^*$ being $C^1$ in $v$ on $\mathcal{V}_0$.

The flows are $y^*_{(i,j)} = \mu_i^* x^*_{(i,j)}$. For $i \in \mathcal{N}_q^*$, both $\mu_i^*$ and $x^*_{(i,j)}$ are $C^1$ as shown, so $y^*_{(i,j)}$ is $C^1$ in $v$ on $\mathcal{V}_0$. For $i \notin \mathcal{N}_q^*$, $y^*_{(i,j)} = 0$. Combining the results gives $y^*$ being $C^1$ in $v$ on $\mathcal{V}_0$. Since $\nabla_v H^*(v;q) = y^*(v;q)$ by Theorem~\ref{thm:equivalence}, $H^*(\cdot\,;q)$ is $C^2$ on $\mathcal V_0$.

\subsection{Constant active sets}
\label{app:constant-active-set-proof}
This appendix gives a pointwise condition under which condition~(i) of Proposition~\ref{prop:x-differentiable} holds. Whenever $\Omega_i$ admits a local $C^1$ extension around $x^*_i(v)$, still denoted as $\Omega_i$, with partial derivatives $\partial\Omega_i/\partial x_{(i,j)}$ taken of that function, the KKT conditions for the node-level problem~\eqref{eq:Lambda} at $U_i(V^*(v))$ are
\begin{align}
    v_{(i,j)} + V^*_j(v) - \frac{\partial\Omega_i(x^*_i(v))}{\partial x_{(i,j)}} + \eta^*_{(i,j)}(v) - \lambda^*_i(v) &= 0 & \forall j\in\mathcal{L}(i),\label{eq:KKT_stationarity}\\
    \eta^*_{(i,j)}(v) &\geq 0 & \forall j\in\mathcal{L}(i),\\
    \eta^*_{(i,j)}(v)x^*_{(i,j)}(v) &= 0 & \forall j\in\mathcal{L}(i),
\end{align}
where $\lambda^*_i(v)$ is the dual variable for $\sum_{j\in \cL(i)}x^*_{(i,j)}=1$ and $\eta^*_{(i,j)}(v)$ is the dual variable for $x_{(i,j)}\geq 0$.

\begin{lemma}[Constant active set]
    \label{lem:constant-active-set}
    Fix a demand $q\geq 0$ and $\tilde v \in W$. 
    Suppose that for every visited node $i \in \mathcal{N}^*_q$, $\Omega_i$ admits a local $C^1$ extension around $x^*_i(\tilde v)$ in $\R^{|\cL(i)|}$, still denoted $\Omega_i$, and strict complementarity holds at $\tilde v$, that is $\eta^*_{(i,j)}(\tilde v) > 0$ for every inactive link $(i, j)$ with $j \notin \cS_i^*(\tilde v)$.
    Then there exists a neighborhood $\mathcal{V}_0 \subseteq W$ of $\tilde v$ on which the active sets $\cS_i^*(v), i \in \mathcal{N}^*_q$ are constant.
\end{lemma}
\begin{proof}

By Lemma~\ref{lem:bellman-smooth-continuity}, $x^*(v)$ is continuous on $W$. 
For each link $(i,j), i \in \mathcal{N}^*_q$ such that $x^*_{(i,j)}(\tilde v)>0$, there is a neighborhood of $\tilde v$ in which $x^*_{(i,j)}(v)>0$. 
The intersection of finitely many of these neighborhoods gives a neighborhood $\mathcal{V}_1 \subseteq W$ such that every link in $\mathcal{S}^*_i(v), i\in \mathcal{N}^*_q$ remains active on $\mathcal{V}_1$. Furthermore, by continuity of $x^*(v)$ one can shrink $\mathcal V_1$ so that, for every $v \in\mathcal V_1$ and $i\in\mathcal N_q^*$, $x_i^*(v)$ lies in the neighborhood of $x_i^*(\tilde v)$ (relative to $\Delta_i$) where $\Omega_i$ is $C^1$.

For each $i \in \cN^*_q$, fix any $j \in \cS^*_i(\tilde v)$. Complementary slackness gives $\eta^*_{(i,j)}(v) = 0$ on $\mathcal{V}_1$, so Eq.~\eqref{eq:KKT_stationarity} yields
\[
  \lambda^*_i(v) = v_{(i,j)} + V^*_j(v) - \frac{\partial \Omega_i(x^*_i(v))}{\partial x_{(i,j)}}.
\]
By Lemma~\ref{lem:bellman-smooth-continuity} and continuity of $\nabla \Omega_i$, $\lambda^*_i(v)$ is continuous on $\mathcal{V}_1$. Consequently, for every $j' \in \cL(i)$,
\[
  \eta^*_{(i,j')}(v) = -v_{(i,j')} - V^*_{j'}(v) + \frac{\partial \Omega_i(x^*_i(v))}{\partial x_{(i,j')}} + \lambda^*_i(v)
\]
is continuous on $\mathcal{V}_1$. 

By strict complementarity, $\eta^*_{(i,j)}(\tilde v)>0$ holds for all inactive links $(i,j),i\in\mathcal{N}^*_q$. By continuity of $\eta^*$, there exists a neighborhood $\mathcal V_0\subseteq\mathcal V_1$ of $\tilde v$ such that $\eta^*_{(i,j)}(v)>0$ for all such links. By complementary slackness, $x^*_{(i,j)}(v)=0$ for all such links on $\mathcal{V}_0$. 
Since every link in $\cS^*_i(\tilde v)$ also remains active on $\mathcal{V}_0 \subseteq \mathcal{V}_1$,
the active set is constant on $\mathcal{V}_0$.
\end{proof}

\subsection{Proof of Proposition~\ref{prop:convex-J}}
\label{app:convex-J-proof}
\emph{Convexity.} For each destination $d$, the surplus function $H_d^*$ is convex in $v$ as the convex conjugate of the convex generalized entropy $H_d$~(Section~\ref{sec:primal}). The composition of a convex function with the linear map $v(\beta) = Z^\top \beta$ is convex in $\beta$, so $\beta \mapsto H_d^*(Z^\top \beta)$ is convex. 
The term $(y_d^{\mathrm{obs}})^\top Z^\top \beta$ is linear in $\beta$. Hence $\ell_d(v(\beta))$ is convex and $J$, a sum of convex functions, is convex. 

\emph{Strict convexity and identification.} Since $J$ is differentiable (Theorem~\ref{thm:equivalence}) with 
\[\nabla_\beta J(\beta) = Z\sum_d(y_d^*(Z^\top\beta) - y_d^{\mathrm{obs}}),\] 
strict convexity is equivalent to strict monotonicity of the gradient: for $\beta_1 \ne \beta_2$,
\[
  (\nabla J(\beta_1) - \nabla J(\beta_2))^\top(\beta_1 - \beta_2) \;=\; \sum_d (y_d^*(v_1) - y_d^*(v_2))^\top(v_1 - v_2) \;>\; 0,
\]
where $v_k = Z^\top\beta_k$. Since $\mathrm{rank}(Z) = p$, the map $\beta \mapsto Z^\top\beta$ is injective, so $\beta_1 \ne \beta_2$ implies $v_1 \ne v_2$. Each summand is non-negative by monotonicity of $y_d^* = \nabla H_d^*$ (gradient of a convex function). The sum is strictly positive iff at least one summand is. 
The gradient of a differentiable convex function $g$ satisfies 
\[
(\nabla g(a) - \nabla g(b))^\top(a - b) = 0 \quad\Longrightarrow\quad \nabla g(a) = \nabla g(b),
\]
using that the two subgradient inequalities at $a$ and $b$ sum to the hypothesis and hence both bind. Consequently, $\nabla g(b)$ is also a subgradient at $a$, where $\partial g(a) = \{\nabla g(a)\}$ is singleton.

The contrapositive gives: $y_d^*(v_1) \ne y_d^*(v_2)$ implies $(y_d^*(v_1) - y_d^*(v_2))^\top(v_1 - v_2) \ne 0$; since monotonicity guarantees $\ge 0$, the inner product is in fact $> 0$. Hence the sum is positive iff at least one destination has $y_d^*(Z^\top\beta_1) \ne y_d^*(Z^\top\beta_2)$.

\subsection{Proof of Lemma~\ref{lem:twice-diff-J}}
\label{app:twice-diff-J-proof}
There are finitely many origin–destination pairs. For each pair $(o,d)$, Proposition~\ref{prop:x-differentiable} with $q=e_o$ gives that $v \mapsto H_d^*(v;e_o)$ is $C^2$ on a neighborhood of $\tilde v = Z^\top\tilde\beta$. 
Composing with the linear map $\beta \mapsto Z^\top\beta$ yields that $\beta \mapsto H_d^*(Z^\top\beta; e_o)$ is $C^2$ on a neighborhood of $\tilde\beta$.
Intersect these neighborhoods. The per-traveler loss is $\ell_n(\beta)=H^*_{d_n}(Z^\top\beta;e_{o_n})-\tilde y_n^\top Z^\top\beta$, and the second term is linear in $\beta$, so each $\ell_n$ is $C^2$. For the aggregate demand $q_d=\sum_oq_{d,o}e_o$, Theorem~\ref{thm:equivalence} gives $H_d^*(v;q)=q^\top V_d^*(v)$, which is linear in $q$, so $H_d^*(Z^\top\beta;q_d)=\sum_oq_{d,o}\,H_d^*(Z^\top\beta;e_o)$ is a finite linear combination of $C^2$ functions. Summing over destinations gives $J\in C^2$.

\subsection{Proof of Theorem~\ref{thm:prox-newton-conv}}
\label{app:prox-newton-conv-proof}
% Define $F(\beta):=J(\beta)+\delta_K(\beta)$. By Proposition~\ref{prop:convex-J}, $J$ is convex and finite, hence continuous, on the open set $B\supset K$. Since $K$ is nonempty, compact, and convex, $F$ is proper, closed, and convex, and it attains its minimum.

% By Proposition~\ref{prop:wellposed}, $V^*(\beta)$ is the unique Bellman solution for every $\beta \in K$, and by Lemma~\ref{lem:bellman-smooth-continuity} with $k = 1$ it is locally continuously differentiable in $v$, hence in $\beta$ through the linear map $v(\beta) = Z^\top\beta$.
% Hence $U^*(\beta)$ is locally Lipschitz, and Assumption~\ref{ass:lip-policy} makes $x^*(\beta)$ locally Lipschitz. 
% Since $P_x$ is linear in $x$ and matrix inversion is smooth on nonsingular matrices, local Lipschitzness propagates to $\mu^*(\beta)=(I-P_{x^*(\beta)}^\top)^{-1}q$ and $y^*(\beta)=\mu^*(\beta)\odot x^*(\beta)$ at any Bellman-induced policy $x^*(\beta)$. 
% Compactness of $K$ makes these bounds uniform, 
% so Eq.~\eqref{eq:reduced-gradient} shows that $\nabla J$ is Lipschitz on $K$.

% The bounds \eqref{eq:model-bounds}, exact solution of \eqref{eq:prox-model}, and the line search are therefore the hypotheses of \citet[Theorem~3.1]{lee_proximal_2014}. Their result gives convergence to an optimum; strict convexity gives uniqueness.
% The optional polishing phase consists of finitely many subsequent refinement steps and does not affect this convergence result.

By Theorem~\ref{thm:equivalence} and
Lemma~\ref{lem:bellman-smooth-continuity}, $V^*$ is $C^1$ and the
optimal policy is proper throughout the parameter region $B$.
Assumption~\ref{ass:lip-policy} therefore makes $x^*(\beta)$ locally
Lipschitz. Since matrix inversion is smooth on nonsingular matrices,
the same holds for $\mu^*(\beta)$ and $y^*(\beta)$. The gradient
formula~\eqref{eq:grad-beta} and compactness and convexity of $K$
then give a Lipschitz constant $L>0$ for $\nabla J$ on $K$.

The first-order condition for~\eqref{eq:prox-model} gives
\[
  (g_t+Q_tu_t)^\top(\beta-\bar\beta^{(t+1)})\geq 0
  \qquad\text{for every }\beta\in K.
\]
Taking $\beta=\beta^{(t)}$ yields
$g_t^\top u_t\leq -u_t^\top Q_tu_t
\leq -\underline b\|u_t\|^2$.
By the descent lemma, the Armijo condition holds for every trial
step $0<\eta\leq\min\{1,2(1-\sigma)\underline b/L\}$.
Thus the accepted step sizes satisfy
$\eta_t\geq\tau\min\{1,2(1-\sigma)\underline b/L\}>0$.
The accepted steps give
\[
  J(\beta^{(t+1)})\leq J(\beta^{(t)})
  -\sigma\eta_t\underline b\|u_t\|^2.
\]
Since $J$ is bounded below on $K$, summing this inequality gives
$u_t\to 0$.

Let $\beta^{(t_k)}\to\beta^\star$ along a convergent subsequence.
The upper bound on $Q_t$ gives $Q_{t_k}u_{t_k}\to 0$, and
$\bar\beta^{(t_k+1)}=\beta^{(t_k)}+u_{t_k}\to\beta^\star$.
Passing to the limit in the subproblem first-order condition gives
\[
  \nabla J(\beta^\star)^\top(\beta-\beta^\star)\geq 0
  \qquad\text{for every }\beta\in K.
\]
By convexity, $\beta^\star$ minimizes $J$ on $K$. The objective
values are nonincreasing and, by continuity along the subsequence,
converge to the minimum. If the minimizer is unique, compactness
implies convergence of the full sequence. Finally, $r(\beta)=0$ is
equivalent to the same first-order condition, so any exact stop
returns a minimizer.
\subsection{Proof of Theorem~\ref{thm:asymptotic}}
\label{app:asymptotic-proof}
% Needs revision

We apply \citet[Theorem~2.1]{hjort_asymptotics_2011}, the asymptotic theorem for i.i.d.\ M-estimation with convex criteria, locally at $\beta_0$. After verifying its conditions, we show that the constraint on $K$ is asymptotically inactive.
Writing the per-traveler expansion of the Fenchel--Young loss at the truth as 
\begin{equation}\label{eq:remainder-asymptotic}
\ell_n(\beta_0+t) - \ell_n(\beta_0) = s_n(\beta_0)^\top t + R(n,t),
\end{equation}
the hypotheses to be verified are:

\begin{enumerate}[noitemsep, label=(\alph*), leftmargin=2em]
\item each $\ell_n$ is convex on $\R^p$ and finite in a neighborhood of $\beta_0$, and the summands are i.i.d.;
\item the score has mean zero: $\E[s_n(\beta_0)] = 0$;
\item the score covariance $\mathcal{I} = \E[s_n(\beta_0) s_n(\beta_0)^\top]$ is finite;
\item the averaged criterion admits the quadratic expansion $\E[\ell_n(\beta_0+t)] - \E[\ell_n(\beta_0)] =  \tfrac{1}{2}\,t^\top \mathcal{H}\,t + o(\|t\|^2)$ as $t \to 0$, with $\mathcal{H}$ positive definite;
\item the remainder has vanishing variance: $\mathrm{Var}\,R(n,t) = o(\|t\|^2)$. \end{enumerate}

\paragraph{(a) Convexity and finiteness.} Convexity of each $\ell_n$ on $\R^p$ is noted in Section~\ref{sec:asymptotic}, and the contributions are i.i.d.\ by Assumption~\ref{ass:regularity}(i). 

For finiteness, if $\beta\in B$, then $Z^\top\beta\in\mathrm{int}(\mathrm{dom}\,H_d^*)$ for every relevant destination $d$, so Theorem~\ref{thm:equivalence} gives $H_d^*(v;q)=q^\top V_d^*(v)$ at every demand $q\geq0$; 
in particular, $H_{d_n}^*(Z^\top\beta;e_{o_n})$ is finite.
Hence every $\ell_n$ is finite and convex on the open set $B \ni \beta_0$.

\paragraph{(b) The score has mean zero.} Correct specification in mean (Assumption~\ref{ass:regularity}(ii)) and the gradient formula~\eqref{eq:score-n} give \[\E[s_n(\beta_0) \mid o_n, d_n] = Z\bigl(y_{d_n}^*(e_{o_n},\beta_0) - \E[\tilde y_n \mid o_n, d_n]\bigr) = 0,\] hence $\E[s_n(\beta_0)] = 0$. 
This identifies $s_n(\beta_0)$ as the M-estimation score.

\paragraph{(c) The score covariance is finite.} By Eq.~\eqref{eq:score-n}, submultiplicativity and the triangle inequality give \[\|s_n(\beta_0)\| \le \|Z\|\bigl(\|y^*_{d_n}(e_{o_n},\beta_0)\|_1 + \|\tilde y_n\|_1\bigr).\]
The predicted flow satisfies \[\|y^*_d(e_o,\beta_0)\|_1 = \|\mu^*\|_1 \le \|(I - P^\top_{x^*})^{-1}\|_1,\] finite by properness (Proposition~\ref{prop:wellposed}) and bounded over the finitely many origin-destination pairs in the support of $P^\star$. Assumption~\ref{ass:regularity}(iii) bounds the second moment of the remaining term, so $\E\|s_n(\beta_0)\|^2 < \infty$ and $\mathcal{I}$ is finite. Under Assumption~\ref{ass:regularity}(ii) the score is centered, so \[\mathcal{I} = Z\,\mathrm{Cov}\bigl(\tilde y_n - y_{d_n}^*(e_{o_n},\beta_0)\bigr)Z^\top,\] the covariance of the attribute-weighted prediction error.

\paragraph{(d) Expected quadratic expansion.}
Assumption~\ref{ass:regularity}(iv) gives that
$\beta\mapsto H_d^*(Z^\top\beta;e_o)$ is twice continuously
differentiable in a neighborhood of $\beta_0$ for every $(o,d)$
in the support. Differentiating~\eqref{eq:score-n} gives
\begin{equation}\label{eq:hessian-perobs}
  \nabla_\beta^2\ell_n(\beta_0)
  =
  \left.
  \frac{\partial}{\partial\beta}
  \bigl[Z\,y_{d_n}^*(e_{o_n},\beta)\bigr]
  \right|_{\beta=\beta_0}.
\end{equation}
The observed traversal counts $\tilde y_n$ enter $\ell_n$ only
through a term linear in $\beta$. Thus the Hessian depends on the
observation only through $(o_n,d_n)$, which takes finitely many
values by Assumption~\ref{ass:regularity}(i). Write
$\mathcal H_{(o,d)}$ for its value at each pair $(o,d)$.
% Assumption~\ref{ass:regularity}(iv) gives $\beta \mapsto H_d^*(Z^\top\beta; e_o)$ twice differentiable at $\beta_0$ at every $(o,d)$ in the support, with per-traveler Hessian
% \begin{equation}\label{eq:hessian-perobs} 
%     \nabla^2_\beta\,\ell_n(\beta_0) = Z\,\frac{\partial y_{d_n}^*(e_{o_n}, \beta_0)}{\partial \beta}. 
% \end{equation} 
% Since $\tilde y_n$ enters $\ell_n$ only through the linear term $\tilde y_n^\top Z^\top\beta$, this Hessian depends on the observation only through the pair $(o_n,d_n)$, which takes finitely many values by Assumption~\ref{ass:regularity}(i). Write $\mathcal{H}_{(o,d)}$ for its value at each pair $(o, d)$. 

Taking expectations in Eq.~\eqref{eq:remainder-asymptotic}, the score term vanishes by (b), so \[\E[\ell_n(\beta_0+t)] - \E[\ell_n(\beta_0)] = \E R(n,t).\] 
Both expectations are finite for sufficiently small $t$, since $\beta_0+t\in B$ and $\E\|\tilde y_n\|_1 < \infty$ under Assumption~\ref{ass:regularity}(iii). 
For each $(o,d)$ in the support,
twice differentiability gives
\[
R(n, t)
=
\frac12 t^\top\mathcal H_{(o,d)}t
+
o_{(o,d)}(\|t\|^2).
\]
Hence,
\[ \E R(n,t) = \sum_{(o,d)} P^\star(o,d)\Bigl[\tfrac{1}{2}\,t^\top \mathcal{H}_{(o,d)}\,t + o_{(o,d)}(\|t\|^2)\Bigr], \] 
in which each remainder is $o(\|t\|^2)$ as $t \to 0$; a finite sum of such terms is again $o(\|t\|^2)$, so no uniformity over the observation is needed and \begin{equation}\label{eq:pop-expansion} \E[\ell_n(\beta_0+t)] - \E[\ell_n(\beta_0)] = \tfrac{1}{2}\,t^\top \mathcal{H}\,t + o(\|t\|^2), \qquad t \to 0, \end{equation} 
with $\mathcal{H} = \E[\mathcal{H}_{(o_n,d_n)}]$ positive definite by Assumption~\ref{ass:regularity}(iv). 
This is the representation~\eqref{eq:bread}. 

By \eqref{eq:pop-expansion} and positive definiteness of $\mathcal{H}$, $\beta_0$ is a strict local minimum of the population criterion. Since the population criterion is convex on $B$ by (a), $\beta_0$ is the unique global minimum on $B$.

\paragraph{(e) The remainder has vanishing variance.} Substituting Eq.~\eqref{eq:score-n} into the definition of $R(n,t)$, the terms in $\tilde y_n$ cancel: \[ R(n,t) = H_{d_n}^*\bigl(v(\beta_0+t);e_{o_n}\bigr) - H_{d_n}^*\bigl(v(\beta_0);e_{o_n}\bigr) - y_{d_n}^*(e_{o_n},\beta_0)^\top Z^\top t , \] which depends on the observation only through $(o_n,d_n)$. That pair takes finitely many values, and at each of them $R(n,t)$ is the second-order Taylor remainder of a function twice differentiable at $\beta_0$ (paragraph (d)). 
Hence, for each $(o,d)$, there exist $C_{(o,d)}<\infty$ and
$\delta_{(o,d)}>0$ such that
\[|R(n,t)| \le C_{(o,d)}\|t\|^2\]  whenever $\|t\|\leq\delta_{(o,d)}$. 
Since the support is finite, we may take $C_R$ to be the largest of these constants and $\delta$ the smallest of the corresponding neighborhoods.
Therefore, for
$\|t\|\leq\delta$, \[\mathrm{Var}\,R(n,t) \le \E R(n,t)^2 \le C_R^2\|t\|^4 = o(\|t\|^2).\]

\paragraph{Consistency and normality.} 
For every fixed $\beta\in B$, $\ell_n(\beta)$ is integrable: the surplus term takes only finitely many finite values over the support of $(o_n,d_n)$, while Assumption~\ref{ass:regularity}(iii) implies $\E\|\tilde y_n\|_1<\infty$. Hence the law of large numbers gives $N^{-1}J(\beta)\to \E[\ell_n(\beta)]$ in probability pointwise on $B$. Since the sample criterion is convex on the open convex set $B$, \citet[Lemma~1]{hjort_asymptotics_2011} implies uniform convergence on the compact set $K$. By paragraph~(d), $\beta_0$ is the unique minimizer of the population criterion on $K$, and therefore $\hat\beta\xrightarrow{p}\beta_0$. Since $\beta_0\in\mathrm{int}(K)$ by~\eqref{eq:feas-set}, it follows that $\hat\beta\in\mathrm{int}(K)$ with probability tending to one. On this event the constraint is inactive, so $\hat\beta$ is a local minimizer of the sample criterion on $B$ and, by convexity, a global minimizer on $B$. The conditions verified in (a)--(e) then allow the convex argmin argument of \citet[Theorem~2.1]{hjort_asymptotics_2011} to be applied locally at $\beta_0$, yielding
\[
\sqrt{N}(\hat\beta-\beta_0)
=
-\mathcal H^{-1}\frac{1}{\sqrt N}\sum_{n=1}^N s_n(\beta_0)
+o_p(1).
\]
Since the scores are i.i.d., centered, and have finite covariance $\mathcal I$, the central limit theorem gives
\[
\sqrt{N}(\hat\beta-\beta_0)
\xrightarrow{d}
\mathcal N\!\left(
0,\,
\mathcal H^{-1}\mathcal I\mathcal H^{-1}
\right).
\]

\subsection{Proof of Proposition \ref{prop:sparsity}}\label{app:prop:sparsity}
\emph{(i)} Since $\Delta_i \subset [0,1]^{|\cL(i)|}$, only the restriction of each $h_{(i,j)}$ to $[0,1]$ enters the node problem, and there the curvature hypothesis~\eqref{eq:curvature_hypothesis} makes $h_{(i,j)}$ strongly convex with modulus $\kappa_{(i,j)} := \inf_{0<\xi\leq1}h''_{(i,j)}(\xi) > 0$. Applying \citet[Theorem~6]{fosgerau_convex_2026} to the node problem at cost vector $-U_i$ gives $\|x_i^*(U_i) - x_i^*(U_i')\| \leq \kappa_{i,\min}^{-1}\|U_i - U_i'\|$ with $\kappa_{i,\min} := \min_{j \in \cL(i)}\kappa_{(i,j)}$, and $x_i^* = \nabla\Omega_i^*$ by \eqref{eq:optimal_policy}. 
% The bound is global, holding across active-set boundaries.
Thus the policy map is globally Lipschitz.

\emph{(ii)} Fix $i\neq d$ and write
$g_{(i,j)}:=\nabla h_{(i,j)}^*$,
$\tau_{(i,j)}:=h'_{(i,j)}(0^+)$, and
$\bar s_{(i,j)}:=U_{(i,j)}(V^*)-\lambda_i^*$.
By \citet[Lemma~1]{fosgerau_convex_2026},
$g_{(i,j)}$ is zero below a finite entry threshold and is $C^1$
above the threshold, with
\[
  g'_{(i,j)}(s)
  =
  \frac{1}{
    h''_{(i,j)}\bigl((h'_{(i,j)})^{-1}(s)\bigr)
  },
  \qquad s>\tau_{(i,j)}.
\]
Thus $g_{(i,j)}$ is $C^1$ near $\bar s_{(i,j)}$ whenever
$\bar s_{(i,j)}\neq\tau_{(i,j)}$. This also covers links with
$\tau_{(i,j)}=-\infty$. If $\bar s_{(i,j)}=\tau_{(i,j)}$, the
smooth-paste condition makes $g'_{(i,j)}(s)$ tend to zero as $s$
approaches the threshold from above. Since $g_{(i,j)}$ is
continuous at the threshold and constant below it, the mean
value theorem gives $g'_{(i,j)}(\tau_{(i,j)})=0$. Hence
$g_{(i,j)}$ is $C^1$ near $\bar s_{(i,j)}$ in this case as well.

By \eqref{eq:recovery}--\eqref{eq:flowcons}, $\lambda_i^*$ solves
\[
  F_i(\lambda,U_i)
  :=\sum_{j\in\cL(i)}g_{(i,j)}(U_{(i,j)}-\lambda)-1=0.
\]
The preceding argument shows that $F_i$ is $C^1$ near
$(\lambda_i^*,U_i(V^*))$. Since the recovered probabilities sum
to one, at least one link is active. Its derivative
$g'_{(i,j)}(\bar s_{(i,j)})$ is strictly positive, while the
remaining derivatives are nonnegative. Therefore
$\partial_\lambda F_i=-\sum_{j\in\cL(i)}
g'_{(i,j)}(\bar s_{(i,j)})<0$ at the solution.
The implicit function theorem gives a $C^1$ map
$U_i\mapsto\lambda_i^*(U_i)$ near $U_i(V^*)$.
By \eqref{eq:recovery}, the choice map
$x_i^*=\nabla\Omega_i^*$ is $C^1$ there, so $\Omega_i^*$ is $C^2$
near $U_i(V^*)$. Applying
Lemma~\ref{lem:bellman-smooth-continuity} with $k=2$ gives the
claim for $V^*$. The claim for the surplus follows from
Theorem~\ref{thm:equivalence} with $q=e_o$ and the linearity of
$\beta\mapsto Z^\top\beta$.
% \emph{(ii)} Fix $i \neq d$ and write $g_{(i,j)} := \nabla h^*_{(i,j)}$ and $\tau_{(i,j)} := h'_{(i,j)}(0^+) \in [-\infty,\infty)$. By \citet[Lemma~1]{fosgerau_convex_2026} and Definition~\ref{def:h}(iii), $g_{(i,j)}$ vanishes on $(-\infty,\tau_{(i,j)}]$ and is $C^1$ on $(\tau_{(i,j)},\infty)$ with $g'_{(i,j)}(s) = 1/h''_{(i,j)}\bigl((h'_{(i,j)})^{-1}(s)\bigr) > 0$. Hence $g_{(i,j)}$ is $C^1$ near every $s \neq \tau_{(i,j)}$, and, under \eqref{eq:smooth-paste}, also near $s = \tau_{(i,j)}$, with $g'_{(i,j)}(\tau_{(i,j)}) = 0$. Under either hypothesis, every $g_{(i,j)}$, $j \in \cL(i)$, is therefore $C^1$ near $\bar s_{(i,j)} := U_{(i,j)}(V^*) - \lambda_i^*$.

% By \eqref{eq:recovery}--\eqref{eq:flowcons}, $\lambda_i^*$ solves $F_i(\lambda, U_i) := \sum_{j \in \cL(i)} g_{(i,j)}(U_{(i,j)} - \lambda) - 1 = 0$, and $F_i$ is $C^1$ near $(\lambda_i^*, U_i(V^*))$. Since $x_i^* \in \Delta_i$, some link has $x^*_{(i,j)} > 0$, so $\bar s_{(i,j)} > \tau_{(i,j)}$ and $g'_{(i,j)}(\bar s_{(i,j)}) > 0$ for that link. Hence $\partial_\lambda F_i = -\sum_{j} g'_{(i,j)}(\bar s_{(i,j)}) < 0$, and the implicit function theorem gives a $C^1$ map $U_i \mapsto \lambda_i^*(U_i)$ near $U_i(V^*)$. By \eqref{eq:recovery}, $\nabla\Omega_i^* = x_i^*$ is $C^1$ there, so $\Omega_i^*$ is $C^2$ near $U_i(V^*)$. Lemma~\ref{lem:bellman-smooth-continuity} with $k = 2$ then gives the claim.

\section{Modified policy iteration}
\label{app:mpi}

This appendix summarizes the modified policy iteration (MPI) algorithm used to solve the Bellman equation~\eqref{eq:bellman} \citep{Puterman_mpi_1978, yao_PUME_2026}. For any proper policy $x$, define the perturbed expected one-step utility $r_x \in \R^{|\cN|-1}$ by
\begin{equation}\label{eq:rP}
  r_{x,i} = \sum_{j \in \cL(i)} v_{(i,j)}\, x_{(i,j)} - \Omega_i(x_i), \qquad i \neq d.
\end{equation}
Policy evaluation solves the linear system
\begin{equation}\label{eq:linsys}
  (I - P_x)\, V = r_x,
\end{equation}
which has the unique solution $V_x = (I - P_x)^{-1} r_x$ since $\rho(P_x) < 1$. Because the optimal policy $x^* = \nabla\Omega^*(U(V^*))$ depends on $V^*$, MPI (Algorithm~\ref{alg:mpi}) alternates policy improvement with $m$ sparse matrix--vector evaluation sweeps ($m = 1$ gives value iteration; $m = \infty$ solves~\eqref{eq:linsys} exactly, giving policy iteration).

\begin{algorithm}[h]
\caption{Modified policy iteration (MPI)}\label{alg:mpi}
\begin{algorithmic}[1]
\State Choose a proper policy $x^{(0)}$
\State Form $P_{x^{(0)}}$ and $r_{x^{(0)}}$, and set $V \gets (I-P_{x^{(0)}})^{-1}r_{x^{(0)}}$
\Repeat
  \State $x \gets \nabla\Omega^*\!\bigl(U(V)\bigr)$, form $P_x$ \Comment{Policy improvement}
  \State $r_{x,i} \gets \sum_{j \in \cL(i)} v_{(i,j)}\, x_{(i,j)} - \Omega_i(x_i)$ for each $i \neq d$ \Comment{Stage reward}
  \For{$k = 1, \ldots, m$} \Comment{Policy evaluation}
    \State $V \gets r_x + P_x\, V$
  \EndFor
\Until{$V$ converges}
\end{algorithmic}
\end{algorithm}

\section{Details of the scalability experiments}
\label{app:scaling-details}

\begin{table}[H]
\centering
\caption{Scalability with the number of destinations and observations.\\
(Medians over 50 replications; interquartile ranges in parentheses.)}
\label{tab:markov-scaling}
\small
\setlength{\tabcolsep}{6pt}

\begin{tabular}{rcc}
\toprule
$D$ & Oracle time [ms] & Time per destination [$\mu$s] \\
\midrule
$1$ & 0.789 (0.0822) & 789 (82.2) \\
$2$ & 0.878 (0.0915) & 439 (45.8) \\
$5$ & 0.964 (0.0962) & 193 (19.2) \\
$10$ & 1.46 (0.0903) & 146 (9.03) \\
$20$ & 2.05 (0.117) & 102 (5.84) \\
$30$ & 2.63 (0.171) & 87.7 (5.69) \\
$50$ & 4.06 (0.265) & 81.3 (5.31) \\
$75$ & 5.68 (0.683) & 75.8 (9.11) \\
$100$ & 7.61 (0.807) & 76.1 (8.07) \\
$113$ & 8.43 (0.847) & 74.6 (7.50) \\
\bottomrule
\end{tabular}

\bigskip

\begin{tabular}{r l rr}
\toprule
$N$ & Method & Time [ms] & Bellman solves \\
\midrule
$1{,}000$ & BFGS & 127 (5.66) & 3{,}955 (198) \\
 & Generalized Newton & 68.2 (2.62) & 2{,}034 (0) \\
$2{,}000$ & BFGS & 122 (7.76) & 3{,}955 (226) \\
 & Generalized Newton & 69.7 (2.18) & 2{,}034 (0) \\
$5{,}000$ & BFGS & 138 (5.54) & 4{,}181 (113) \\
 & Generalized Newton & 71.6 (2.73) & 2{,}034 (0) \\
$10{,}000$ & BFGS & 142 (5.89) & 4{,}294 (226) \\
 & Generalized Newton & 72.7 (2.73) & 2{,}034 (0) \\
$25{,}000$ & BFGS & 141 (4.38) & 4{,}181 (113) \\
 & Generalized Newton & 72.5 (3.10) & 2{,}034 (0) \\
$50{,}000$ & BFGS & 142 (5.80) & 4{,}181 (113) \\
 & Generalized Newton & 72.5 (2.26) & 2{,}034 (0) \\
$100{,}000$ & BFGS & 141 (3.78) & 4{,}181 (113) \\
 & Generalized Newton & 72.6 (2.26) & 2{,}034 (0) \\
$250{,}000$ & BFGS & 142 (3.89) & 4{,}181 (85) \\
 & Generalized Newton & 72.8 (2.56) & 2{,}034 (0) \\
$500{,}000$ & BFGS & 140 (4.51) & 4{,}181 (0) \\
 & Generalized Newton & 73.0 (2.88) & 2{,}034 (0) \\
$1{,}000{,}000$ & BFGS & 141 (3.63) & 4{,}181 (0) \\
 & Generalized Newton & 72.7 (3.00) & 2{,}034 (0) \\
\bottomrule
\end{tabular}
\end{table}

\begin{table}[ht]
\centering
\caption{BFGS and generalized Newton across network and parameter
dimensions. (Medians over 50 replications; interquartile ranges in
parentheses.)}
\label{tab}
\small
\setlength{\tabcolsep}{2.5pt}
\begin{tabular}{llrrrrr}
\toprule
Design & Method & \makecell{Time\\{}[ms]} & \makecell{Outer\\iters.} & \makecell{Bellman\\solves} & \makecell{Model\\matrix [ms]} & \makecell{Memory\\{}[MB]} \\
\midrule
\multicolumn{7}{l}{\textit{Network size}} \\
$k=2$ & BFGS & 11.40 (0.63) & 11 (1) & 350 (18) & 0.62 (0.05) & 16.50 (8.47) \\
 & Gen.\ Newton & 6.68 (0.39) & 6 (0) & 180 (0) & 2.53 (0.19) & 19.90 (4.10) \\
$k=3$ & BFGS & 13.50 (0.88) & 12 (1) & 350 (20) & 0.71 (0.06) & 26.00 (9.68) \\
 & Gen.\ Newton & 7.74 (0.46) & 6 (0) & 180 (0) & 2.99 (0.22) & 27.40 (6.34) \\
$k=4$ & BFGS & 15.90 (0.88) & 11 (2) & 360 (30) & 0.80 (0.07) & 32.90 (7.41) \\
 & Gen.\ Newton & 9.19 (0.32) & 6 (0) & 180 (0) & 3.56 (0.17) & 35.20 (10.40) \\
$k=5$ & BFGS & 21.50 (1.84) & 12 (1) & 370 (28) & 0.91 (0.08) & 42.00 (5.94) \\
 & Gen.\ Newton & 11.50 (0.92) & 6 (0) & 180 (0) & 4.38 (0.68) & 42.20 (11.80) \\
$k=7$ & BFGS & 33.30 (2.60) & 12 (0) & 370 (10) & 1.81 (0.23) & 54.40 (19.30) \\
 & Gen.\ Newton & 19.80 (1.69) & 6 (0) & 180 (0) & 9.37 (1.12) & 55.70 (21.40) \\
$k=10$ & BFGS & 84.80 (7.37) & 12 (1) & 370 (20) & 3.25 (0.87) & 43.20 (4.00) \\
 & Gen.\ Newton & 45.30 (5.50) & 6 (1) & 180 (10) & 17.80 (2.46) & 49.10 (6.53) \\
$k=15$ & BFGS & 188 (10.10) & 12 (1) & 370 (20) & 5.93 (0.63) & 79.80 (6.69) \\
 & Gen.\ Newton & 95.90 (4.17) & 6 (1) & 180 (10) & 34.80 (2.96) & 98.70 (14.90) \\
$k=20$ & BFGS & 357 (22.40) & 12 (2) & 380 (20) & 8.54 (0.48) & 145 (10.50) \\
 & Gen.\ Newton & 166 (7.32) & 7 (1) & 190 (10) & 51.70 (1.69) & 175 (21.10) \\
$k=25$ & BFGS & 616 (29.00) & 12 (1) & 380 (20) & 12.80 (0.85) & 210 (13.70) \\
 & Gen.\ Newton & 278 (9.74) & 7 (0) & 190 (0) & 78.60 (2.56) & 260 (28.00) \\
\addlinespace[0.5em]\multicolumn{7}{l}{\textit{Parameter dimension}} \\
$p=3$ & BFGS & 147 (3.94) & 12 (1) & 4{,}181 (113) & 5.29 (0.53) & 68.90 (20.70) \\
 & Gen.\ Newton & 74.00 (2.11) & 6 (0) & 2{,}034 (0) & 30.30 (1.33) & 67.10 (8.12) \\
$p=5$ & BFGS & 165 (11.10) & 16 (2) & 5{,}198 (452) & 6.85 (0.49) & 71.60 (12.40) \\
 & Gen.\ Newton & 97.00 (2.43) & 7 (0) & 2{,}373 (0) & 44.40 (1.63) & 75.90 (8.28) \\
$p=8$ & BFGS & 214 (18.30) & 22 (2) & 6{,}780 (678) & 9.80 (0.76) & 74.30 (18.40) \\
 & Gen.\ Newton & 120 (3.76) & 7 (0) & 2{,}373 (0) & 64.50 (2.70) & 77.80 (21.30) \\
$p=10$ & BFGS & 240 (20.00) & 26 (2) & 7{,}684 (848) & 12.00 (0.65) & 76.40 (12.80) \\
 & Gen.\ Newton & 118 (2.44) & 6 (1) & 2{,}034 (113) & 68.20 (1.40) & 78.40 (16.90) \\
$p=15$ & BFGS & 374 (28.80) & 33 (3) & 10{,}904 (876) & 16.10 (0.65) & 80.10 (11.50) \\
 & Gen.\ Newton & 144 (18.80) & 6 (0) & 2{,}034 (226) & 91.90 (17.20) & 94.80 (13.70) \\
$p=20$ & BFGS & 460 (31.20) & 38 (2) & 13{,}278 (960) & 21.40 (0.87) & 77.90 (13.50) \\
 & Gen.\ Newton & 193 (58.20) & 6 (0) & 2{,}260 (622) & 140 (55.10) & 111 (21.80) \\
\bottomrule
\end{tabular}
\end{table}

%==========================================================================
% Appendix material for Section~\ref{sec:large-example}.
% Place after \appendix in the main file.
%==========================================================================
\section{Empirical application: additional results}
\label{app:emp}

\subsection{Computational details}
\label{app:emp-computation}

We use the generalized-Newton model matrix $Q_t=G_t+\underline b I$ in Algorithm~\ref{alg:prox-newton}. The tolerance on the natural residual is $10^{-6}$, followed by five polishing steps (Section~\ref{sec:algorithm}). The Bellman equation is solved by policy iteration, which is modified policy iteration with $m=\infty$ \citep[Appendix~\ref{app:mpi};][]{Puterman_mpi_1978}. Each evaluation of $J$ and $\nabla J$ requires one Bellman solve for each of the $11{,}918$ destinations, which we distribute over 60 threads. All three specifications converge in 10 outer iterations, after which polishing reduces the natural residual below $10^{-11}$. Each specification takes 42--44 minutes in total on a 64-core workstation with 512~GB memory.

\subsection{Coefficients across cross-validation folds}
\label{app:emp-folds}

Table~\ref{tab:emp-folds} compares the full-sample estimates with the estimates from the five cross-validation training sets of Section~\ref{sec:large-example}, each of which leaves out the trips to one fifth of the destinations.

\begin{table}[ht]
\centering
\caption{Full-sample estimates and estimates across the five cross-validation training sets.}
\label{tab:emp-folds}
\footnotesize
\setlength{\tabcolsep}{3.5pt}
\begin{tabular}{lrrrrrrrrr}
\toprule
 & \multicolumn{3}{c}{$\alpha=1$} & \multicolumn{3}{c}{$\alpha=1.5$} & \multicolumn{3}{c}{$\alpha=2$} \\
\cmidrule(lr){2-4}\cmidrule(lr){5-7}\cmidrule(lr){8-10}
 & Full & Fold mean & Fold sd & Full & Fold mean & Fold sd & Full & Fold mean & Fold sd \\
\midrule
Intersection & $-0.1284$ & $-0.1284$ & $0.0008$ & $-0.0629$ & $-0.0629$ & $0.0003$ & $-0.0386$ & $-0.0386$ & $0.0002$ \\
Length & $-0.5587$ & $-0.5587$ & $0.0119$ & $-0.2732$ & $-0.2732$ & $0.0055$ & $-0.1676$ & $-0.1676$ & $0.0034$ \\
Time, motorways & $-0.5466$ & $-0.5467$ & $0.0193$ & $-0.2498$ & $-0.2498$ & $0.0086$ & $-0.1466$ & $-0.1467$ & $0.0052$ \\
Time, ramps & $-1.7803$ & $-1.7804$ & $0.0097$ & $-0.9334$ & $-0.9334$ & $0.0043$ & $-0.5915$ & $-0.5915$ & $0.0025$ \\
Time, motor traffic roads & $-0.9420$ & $-0.9421$ & $0.0143$ & $-0.4672$ & $-0.4672$ & $0.0066$ & $-0.2866$ & $-0.2866$ & $0.0042$ \\
Time, other national roads & $-0.6815$ & $-0.6815$ & $0.0088$ & $-0.3296$ & $-0.3296$ & $0.0040$ & $-0.2016$ & $-0.2016$ & $0.0024$ \\
Time, urban roads & $-0.7563$ & $-0.7563$ & $0.0078$ & $-0.3751$ & $-0.3751$ & $0.0037$ & $-0.2306$ & $-0.2307$ & $0.0023$ \\
Time, rural roads & $-1.0345$ & $-1.0345$ & $0.0102$ & $-0.5101$ & $-0.5101$ & $0.0047$ & $-0.3118$ & $-0.3118$ & $0.0029$ \\
Time, smaller roads & $-1.4885$ & $-1.4886$ & $0.0177$ & $-0.7362$ & $-0.7363$ & $0.0089$ & $-0.4500$ & $-0.4500$ & $0.0052$ \\
\bottomrule
\end{tabular}

\smallskip
\begin{minipage}{0.95\linewidth}\footnotesize
Notes: Time is travel time in minutes; length is in km.
\end{minipage}
\end{table}

\end{document}